%% file: main.tex
\documentclass[screen,acmsmall,nonacm]{acmart} %

\input{article_details/packages}

\input{defines}

\begin{document}

\newcommand{\PaperTitle}{Threat Protection Configuration for AI-Assisted Programming}

\newcommand{\ShortPaperTitle}{\PaperTitle{}}
\title[\ShortPaperTitle{}]{\texorpdfstring{\fontsize{14}{17}\selectfont}{}\PaperTitle{}}

\input{article_details/authors}
\input{sections/00-abstract}
\input{article_details/acmccs}
\input{figures/teaser/teaser}
\maketitle

\input{sections/01-intro-v2}
\input{sections/02-relatedwork}
\input{sections/03-designprocess}
\input{sections/04-system}

\input{sections/05-evaluation}
\input{sections/06-discussion}
\input{sections/07-conclusion}

\bibliographystyle{ACM-Reference-Format}
\bibliography{bibliography}

\clearpage
\input{sections/appendix/appendix}

\end{document}

%% file: article_details/packages.tex
\usepackage[commandnameprefix=always]{changes}
\usepackage{color}
\usepackage{bm}
\usepackage{soul}
\usepackage{caption}
\usepackage{subcaption}
\usepackage{tikz}
\usepackage{enumitem}
\usepackage{multirow}

\soulregister{\cite}7 %
\soulregister{\citep}7
\soulregister{\citet}7
\soulregister{\ref}7
\soulregister{\pageref}7
\usepackage{xspace} %

\usepackage{array}
\usepackage{float}     %
\usepackage{longtable} %
\newcolumntype{L}[1]{>{\raggedright\arraybackslash}p{#1}}

%% file: defines.tex
\newif\ifsubmit
\submitfalse

\ifdefined\NoteMode\else\def\NoteMode{off}\fi
\ifdefined\EditMode\else\ifsubmit\def\EditMode{final}\else\def\EditMode{draft}\fi\fi
\input{macros/markupmacros}
\definecolor{cutcolor}{RGB}{230,120,0}

\input{macros/changes}

\input{macros/NotesAndEditsMacros}

\input{macros/Commands}

%% file: macros/changes.tex
\usepackage{changes}

\usepackage{todonotes}

\newif\ifshowchanges
\showchangesfalse %

\definecolor{forestgreen}{RGB}{0, 140, 0}
\definecolor{cerulean}{RGB}{42, 82, 190}
\definecolor{blue}{RGB}{0, 0, 220}

\definecolor{changecolor}{RGB}{20, 50, 200}
\definecolor{hchangecolor}{RGB}{231, 76, 60}

\definecolor{abecolor}{RGB}{0, 140, 0}
\definecolor{abe_addcolor}{rgb}{0,0.3,0.8}
\definecolor{abe_removecolor}{rgb}{0.9,0.2,0.1}

\ifshowchanges
    \newenvironment{revised}{
        \color{changecolor}
    }{
        \color{black}
    }
\else
    
\fi

\ifshowchanges

    \newcommand{\adelete}[1]{{\leavevmode\textcolor{abe_removecolor}{{\sout{DeletedPart}}}}}
    
    \newcommand{\acomment}[1]{\comment[id={\AbeD}]{#1}}
    \newcommand{\changenote}[2][]{\added[comment={#2}]{}}
    
\else

    \newcommand{\adelete}[1]{}
    
    \newcommand{\acomment}[1]{}
    \newcommand{\changenote}[2][]{}
    
\fi

%% file: macros/NotesAndEditsMacros.tex
\ifsubmit
\definecolor{author_colorA}{rgb}{0,0.5,1}
\definecolor{author_colorB}{rgb}{0.2,.64,0}
\definecolor{author_colorC}{rgb}{1,0,1}
\definecolor{author_colorD}{rgb}{0,1,1}
\definecolor{changes_color}{rgb}{0.05,0.5,0.3}
\definecolor{mathbrace_color}{rgb}{0.2,0.5,1.0}
\fi

\ifsubmit
    \newcommand{\abe}[1]{}
    \newcommand{\authorB}[1]{}
    \newcommand{\authorC}[1]{}
    \newcommand{\authorC}[1]{}
    
    \newcommand{\URGENT}[1]{}
\else
    \newcommand{\abe}[1]{\textbf{\textcolor{blue}{AD: #1}}}
    \newcommand{\authorB}[1]{\textbf{\textcolor{author_colorB}{CS: #1}}}
    \newcommand{\authorC}[1]{\textsf{\textcolor{author_colorC}{[{\bf AUTHORB}: #1]}}}

    \newcommand{\URGENT}[1]{{\textcolor{red}{URGENT:[#1]}}}
\fi

%% file: macros/Commands.tex
\newcommand{\beq}{\begin{equation}}
\newcommand{\eeq}{\end{equation}}

\newcommand{\formatcaption}[2]{\textit{#1} \textmd{#2}}

\newcommand{\Fig}[1]{Figure {#1}}

\newcommand{\FigRef}[1]{\Fig{\ref{#1}}}
\newcommand{\Tab}[1]{Table {#1}}

\newcommand{\TabRef}[1]{\Tab{\ref{#1}}}
\newcommand{\Sec}[1]{Section {#1}}
\newcommand{\SecRef}[1]{\Sec{\ref{#1}}}

\definecolor{alizarin}{RGB}{231, 76, 60}

\newcommand{\eg}{e.g.,\ }

\newcommand{\ie}{i.e.,\ }

\newcommand{\itemhead}[1]{\textbf{#1}}

\AtBeginDocument{\ifdefined\pdfstringdefDisableCommands
  \pdfstringdefDisableCommands{}\fi}

%% file: article_details/authors.tex
\author{Chao Zhang}
\email{cz468@cornell.edu}
\orcid{0000-0003-4286-8468}

\author{Abe Davis}
\email{abedavis@cornell.edu}
\orcid{0000-0003-1469-2696}
\affiliation{ %
 \institution{Cornell University}
 \city{Ithaca, NY}
 \country{USA}}

\renewcommand{\shortauthors}{Zhang and Davis}

%% file: sections/00-abstract.tex
\begin{abstract}

    AI coding assistants reduce programming effort, but over-reliance on them can bypass the attention, understanding, and judgment that programmers would otherwise exercise when writing code themselves. A programmer prompting an AI may reasonably want to finish the task at hand with little effort, even when longer-term goals, such as learning and software quality, call for more. Other stakeholders, such as instructors, mentors, and team leads, often share these goals but have little direct control over how the AI is used. We investigate how stakeholders can articulate their concerns as \emph{threat models} and use them to configure AI coding assistants with protections for those longer-term goals. Through a three-stage design process involving a survey, co-design sessions, and expert interviews, we developed Threat Protection Configurations (TPCs), a framework in which stakeholders define threat models and connect them with interventions and responses. Our design process identified two classes of threats: knowledge threats, which concern what programmers should retain or understand, and implementation threats, which concern software properties that demand human judgment. We operationalized these findings in a toolkit for authoring and testing TPCs. 
    In a first-use study, 12 participants built threat models from their goals, prior problems, workflow boundaries, and ways programmers might circumvent protections. 
    The results suggest that stakeholders can use TPCs to express context-dependent protections, while also revealing deployment challenges around circumvention and privacy.

\looseness=-1
\end{abstract}

%% file: article_details/acmccs.tex
\ccsdesc[500]{Human-centered computing~Interactive systems and tools}
\ccsdesc[500]{Human-centered computing~Empirical studies in HCI}

\keywords{AI-Assisted Programming, Over-Reliance, Cognitive Engagement, Threat Modeling, Configurable Protections, Toolkits}

%% file: figures/teaser/teaser.tex
\begin{teaserfigure}
\includegraphics[width=\textwidth]{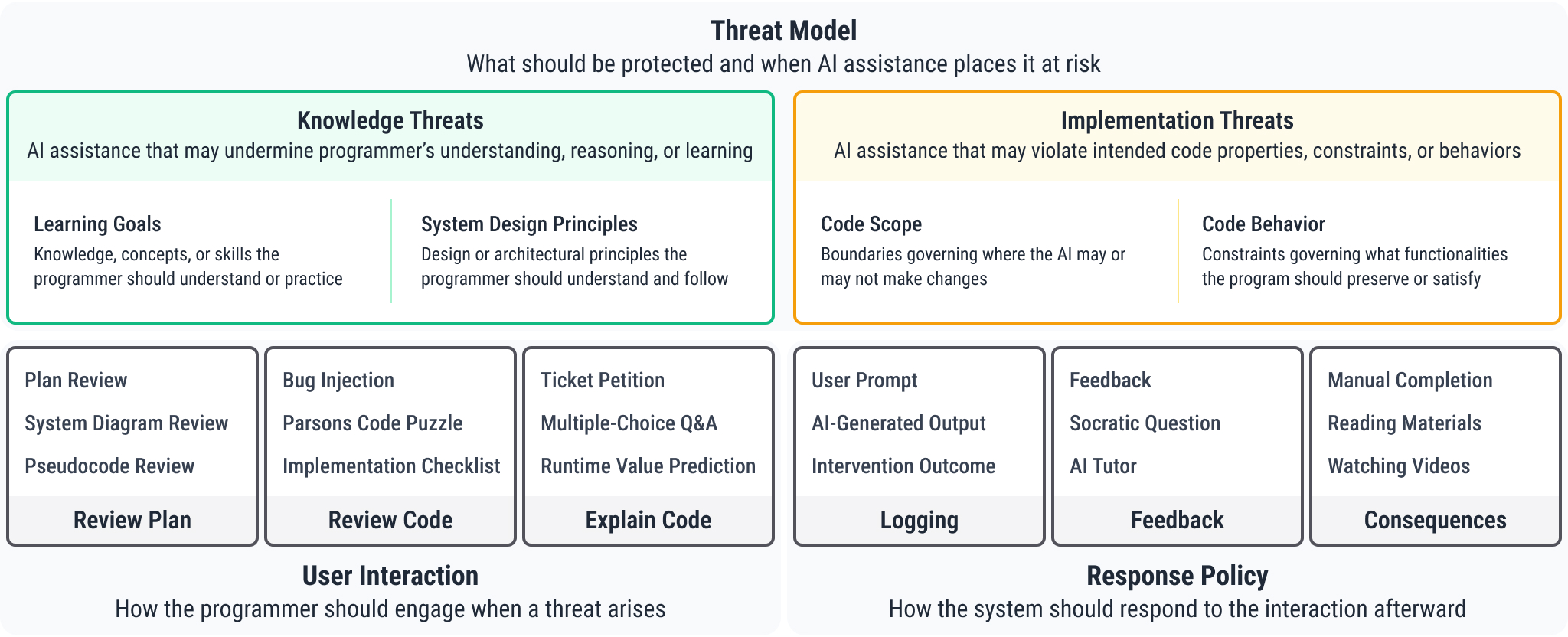}
\caption{\formatcaption{Threat protection configuration for AI-assisted programming.}{Our framework separates protection into three components: a \emph{Threat Model}, which describes what should be protected and when AI assistance places it at risk; a \textit{User Interaction}, which specifies how the programmer should engage when a threat arises, and a \textit{Response Policy}, which specifies how the system should respond to that interaction afterward.}}
\Description{Overview of the Threat Protection Configuration framework. The top section shows knowledge threats and implementation threats. The bottom sections show configurable user interactions, including reviewing plans, reviewing code, and explaining code, and response policies for logging, feedback, and consequences.}
\label{fig:teaser}
\end{teaserfigure}

%% file: sections/01-intro-v2.tex
\section{Introduction}
AI assistance is shifting programmers' work from directly producing code toward specifying tasks and evaluating generated plans and implementations~\cite{huangProfessionalSoftwareDevelopers2026,fanWhenHelpHurts2026}.
This shift can substantially reduce effort, but it also creates a challenge common to human-automation systems: automation increasingly leaves people responsible for exceptions, the infrequent but critical decisions that still require human judgment, while removing the friction that once kept them practiced in the attention, understanding, and judgment those decisions demand~\cite{BAINBRIDGE1983775,mosierAutomationBiasDecision1998}.
As a result, risks can arise even when neither the automation nor its user is independently ``wrong.''
An AI system can correctly solve a problem, and a programmer can accept that solution while still leaving relevant knowledge unpracticed or consequential decisions insufficiently reviewed.
Whether such outcomes are a problem depends on whose goals are at stake, and short-term and long-term goals can pull in different directions.
A programmer prompting an AI may reasonably want to finish the task at hand with as little effort as possible, a desire that may conflict with longer-term goals they also hold, such as learning, software quality, or accountability, that can require certain forms of human effort. Other stakeholders often share these goals but have less direct control over the programmer's interactions with AI.
For example, an instructor may want students to practice the concepts an assignment targets, a team lead may want developers to review changes to payment logic before delivering them, and a programmer may want to understand code they will later have to maintain.
Supervisors in our survey (\SecRef{sec:stage_1}) described this tension between the productivity AI offers and the understanding it can bypass.
Without direct control over each interaction, these stakeholders rely mainly on blanket policies that permit or prohibit AI use, and review after the fact.\looseness=-1

Cognitive engagement strategies, such as identifying injected bugs~\cite{padureanWhenAIWrong2026}, solving code puzzles~\cite{kazemitabaarExploringDesignSpace2025}, and explaining code changes~\cite{bucincaTrustThinkCognitive2021}, offer a finer-grained way to encourage programmers to stay engaged within the interaction itself. 
However, their effectiveness depends on context in two ways.
First, the situations that warrant intervention depend on stakeholders' goals, and applying these strategies uniformly to every interaction can introduce unnecessary friction when an interaction does not threaten those goals.
Second, even when intervention is warranted, different strategies impose different levels of friction, and the appropriate amount and form of friction may vary across programmers, tasks, and use cases. 
Given this dependence, our work focuses on how to help stakeholders articulate what threatens their goals and configure protections for their specific contexts.
We ask:\looseness=-1

\begin{quote}
    \textit{How can stakeholders define threats in their own contexts and configure protections against these threats for their programmers?}
\end{quote}

To investigate this question, we first conducted a three-stage design process. 
We surveyed 77 stakeholders with experience using or overseeing the use of AI in programming to understand their concerns about programmers' over-reliance on AI. 
Initially inspired by Threat Image Projection in airport baggage screening~\cite{rizaportaEvaluatingArtifactEffects2025}, we then developed an initial prototype that injected bugs into generated code and problematic steps into generated plans to encourage and assess programmer engagement. 
We used this prototype as a probe in co-design sessions with 6 stakeholders, then refined the resulting design through interviews with 2 experts in programming education and software development.\looseness=-1

From this iterative process, we developed a framework called \emph{Threat Protection Configurations} (TPCs) (\FigRef{fig:teaser}). 
We distinguish between two roles: \textit{designers}, the stakeholders who author TPCs by defining threats and protections, and \textit{programmers}, whose interactions with AI are subject to the TPCs.
A TPC separates protection into three components: a \emph{Threat Model}, which describes what should be protected and when AI assistance places it at risk; a \emph{User Interaction}, which specifies how the programmer should engage when a threat arises; and a \emph{Response Policy}, which specifies how the system should respond to that interaction afterward. 
With this framework, designers can specify longer-term goals---such as knowledge that should be retained, properties that an implementation should preserve, or parts of a workflow that require human oversight---which can then be interpreted in context to identify concrete threats as they arise. Similarly, designers can configure general engagement strategies in advance, which the system then tailors to each detected threat and the current programming context.\looseness=-1

Our design process also revealed an important distinction between two broad classes of threats. \emph{Knowledge threats} concern knowledge, understanding, or engagement that a programmer should retain, while \emph{implementation threats} concern properties of the resulting software that require human judgment or attention. In other words, the consequences of knowledge threats manifest primarily in the programmer, while the consequences of implementation threats manifest primarily in the program.
This distinction shapes both how threats are defined and how friction should be used in interventions. For knowledge threats, friction itself can satisfy the goal by requiring programmers to practice or demonstrate understanding. For implementation threats, however, friction should only be used to ensure that appropriate review or action occurs. The appropriate form and degree of friction therefore depend on what is being protected, in addition to the programmer, task, and use case.\looseness=-1

We operationalize the framework in a toolkit that we iterated throughout the design process. 
The toolkit allows designers to author TPCs by (1) defining and prioritizing threats in a hierarchical structure; (2) configuring interventions for each threat at different stages of AI-assisted programming, including reviewing plans, reviewing code, and explaining code; and (3) specifying logging, feedback, or consequences based on how programmers respond to the intervention.
The toolkit provides nine types of interventions informed by prior cognitive engagement strategies~\cite{kazemitabaarExploringDesignSpace2025,bucincaTrustThinkCognitive2021} and our design process.
Designers can test and further refine their TPCs in an AI-assisted programming environment.
\looseness=-1

We evaluated the toolkit through three demonstrations and a first-use study with 12 participants spanning programming education, software development, and research. 
Participants used the toolkit to configure protections for structured scenarios and situations drawn from their own work. 
Beyond examining the toolkit's initial learnability and usability, we used it as a probe for understanding how designers construct threat models and configure protections, a necessary step toward evaluating whether those protections advance stakeholders' longer-term goals over sustained use in the future. 
We found that participants translated their concerns into threat models by reasoning from desired goals, previously encountered problems, existing workflow boundaries, and potential ways programmers might circumvent protections. 
These findings suggest that designers can use the TPC framework to articulate and instantiate context-dependent protections. Participants also identified deployment challenges involving circumvention and the privacy implications of monitoring and logging.\looseness=-1

Our work makes three primary contributions:
\begin{itemize}
    \item We introduce Threat Protection Configurations (TPCs), a framework for stakeholders to configure context-dependent protections for AI-assisted programming in their own contexts by connecting threat models with user interactions and response policies.
    \item We present an interactive toolkit for stakeholders to author and test TPCs. The toolkit operationalizes the TPC framework through extensible intervention and response mechanisms instantiated around detected threats and the current programming context.
    \item We contribute design insights from our iterative design process, including a distinction between knowledge and implementation threats, and empirical insights from our first-use study, including four strategies TPC designers use to construct threat models.
\end{itemize}

%% file: sections/02-relatedwork.tex
\section{Related Work}
\label{sec:relatedwork}

\subsection{{Stakeholder Concerns over AI Use in Programming}}
AI coding assistants, primarily powered by large language models (LLMs), have become widely integrated into programming workflows~\cite{huangProfessionalSoftwareDevelopers2026}. These tools range from conversational interfaces (\eg Claude~\cite{anthropicClaude}, Gemini~\cite{googleGemini}, and ChatGPT~\cite{openaiChatGPT}) to agentic systems (\eg Cursor~\cite{cursor}, Claude Code~\cite{claudeCode}, and Codex~\cite{openaiCodex}). They can generate code, debug errors, and autonomously implement programs in a short time~\cite{kobiellaThrowAwayTakeawayHow2026,barkeGroundedCopilotHow2023,zhengUnderstandingLargeLanguage2024}. Prior studies have found that programmers complete tasks faster and feel more productive with AI assistance~\cite{pengImpactAIDeveloper2023,weberSignificantProductivityGains2024}.\looseness=-1

Despite these benefits, prior work has observed that programmers over-rely on AI.
The large volume of AI-generated code creates verification load and fatigue~\cite{fanWhenHelpHurts2026}, and some programmers rely almost entirely on AI while rarely inspecting the underlying implementation~\cite{chouBuildingSoftwareRolling2026}.
An eye tracking study found that programmers devote less visual attention to AI-generated code than to human-written code~\cite{almadiHowReadableModelgenerated2023}.
Junior developers tend to rely more heavily on AI while developing only a limited understanding of the underlying codebase~\cite{fengJuniorSeniorAllocating2026}. 
Similar patterns have been documented in programming education~\cite{pratherRobotsAreHere2023}. Code generation has become a common use of LLMs among programming learners~\cite{ghimireCodingAIHow2024,schollHowNoviceProgrammers2024,schollAnalyzingChatProtocols2024,kazemitabaarHowNovicesUse2024}, and students may accept generated solutions without fully understanding them, creating an illusion of learning~\cite{pratherWideningGapBenefits2024,beckerProgrammingHardLeast2023}.\looseness=-1

{
Such over-reliance has raised concerns among stakeholders responsible for the quality of software and the growth of programmers.
One concern is code quality: LLM-generated code can contain bugs, security vulnerabilities, and maintainability issues despite appearing plausible~\cite{tambonBugsLargeLanguage2024,wangUnderstandingCharacteristicsCode2025,gaoSurveyBugsAIGenerated2025,fuSecurityWeaknessesCopilotGenerated2025,sunQualityAssuranceLLMgenerated2026,vangalaAIGeneratedCodeNot2026}, which can propagate into shared codebases when accepted without careful review~\cite{heSpeedCostQuality2026,liuDebtAIBoom2026}.
Even when LLM-generated code is correct, however, over-reliance on coding agents carries other risks.
Code that programmers accept without understanding can be harder to debug, extend, and hand off to teammates, and accumulates \emph{cognitive debt} that fragments knowledge across teams~\cite{tavantzisCognitiveDebtGenAI2026,ahmadComprehensionDebtGenAIAssisted2026}.
Over-reliance can also erode programmers' own comprehension and skills: \citet{shenHowAIImpacts2026} found that AI use impaired conceptual understanding, code reading, and debugging abilities, and in education, students may use AI to bypass learning objectives, leading learners and educators to worry about skill degradation~\cite{isaCodeGenerationConceptual2026,lauBarriersThatProgramming2026,pratherRobotsAreHere2023,yilmazAugmentedIntelligenceProgramming2023}.\looseness=-1
}

Together, these findings suggest that although AI-assisted programming can improve productivity, over-reliance can compromise code quality, comprehension, and skill development.
The relevant risks, however, differ across stakeholders and contexts: educators may want to prevent students from bypassing learning objectives, whereas mentors and team leads may want programmers to inspect and understand critical code changes.
These stakeholders thus need ways to specify which forms of over-reliance matter in their context and how programs or programmers should be protected when they occur.
This need echoes CSCW research showing that stakeholders with different roles and goals shape how AI is used in their own contexts, for example through participatory frameworks that let stakeholders encode their own preferences into algorithmic decisions~\cite{leeWeBuildAIParticipatoryFramework2019} and moderation systems that assist community moderators in enforcing their community's norms~\cite{chandrasekharanCrossmodCrossCommunityLearningbased2019}.
This motivates us to study how to help stakeholders configure threat protections in AI-assisted programming.\looseness=-1

\subsection{Supporting Appropriate Reliance on AI}
Over-reliance on AI is not unique to programming; it has been widely studied in other domains, especially AI-assisted decision-making~\cite{guoDecisionTheoreticFramework2024,bucincaTrustThinkCognitive2021,schoefferExplanationsFairnessAppropriate2024}. This research has identified several cognitive factors that contribute to over-reliance. One is \emph{automation bias}, the tendency to favor automated suggestions over contradictory information even when the latter is correct~\cite{mosierHumanDecisionMakers1996,mosierAutomationBiasDecision1998}, which has been observed in settings such as clinical decision support~\cite{goddardAutomationBiasSystematic2012a}. Another is \emph{cognitive offloading}, the use of external aids to reduce cognitive effort~\cite{riskoCognitiveOffloading2016}. 
Although offloading can improve immediate performance, relying on it heavily may reduce internal processing and impair outcomes such as memory~\cite{grinschglConsequencesCognitiveOffloading2021}. 
These factors motivate interventions that promote \emph{appropriate reliance}: using AI when it is helpful while recognizing and overriding unhelpful recommendations~\cite{caoDesigningAppropriateReliance2024,schoefferExplanationsFairnessAppropriate2024}.\looseness=-1

Researchers have explored several approaches to promoting appropriate reliance. One approach makes an AI system's reasoning or uncertainty visible through explanations, confidence estimates, supporting evidence, or sources~\cite{bansalDoesWholeExceed2021a,caoDesigningAppropriateReliance2024,kimFosteringAppropriateReliance2025,maWhoShouldTrust2023,maAreYouReally2024,maHumanAIDeliberationDesign2025,vasconcelosExplanationsCanReduce2023a,zhangInteractiveExplainableRanking2026}. However, explanations do not consistently improve appropriate reliance and can even increase acceptance of incorrect recommendations~\cite{bansalDoesWholeExceed2021a,schoefferExplanationsFairnessAppropriate2024,wangAreExplanationsHelpful2021}. Another approach requires users to engage with the task before or during AI assistance. For example, cognitive forcing functions ask users to make an initial judgment, wait before receiving AI advice, or deliberate before accepting it~\cite{gajosPeopleEngageCognitively2022,bucincaTrustThinkCognitive2021}. These interventions can reduce over-reliance, but stronger ones introduce friction that increases effort and can worsen users' subjective experience~\cite{bucincaTrustThinkCognitive2021}. 
Our work follows the latter approach, introducing cognitive engagement interventions into programmers' interactions with AI when threats of over-reliance occur.\looseness=-1

Cognitive engagement strategies have been explored in AI-assisted programming, especially in education.  
CodeTailor transforms LLM-generated support into personalized Parsons puzzles, requiring learners to construct solutions from code blocks~\cite{houCodeTailorLLMPoweredPersonalized2024}. 
Kazemitabaar et al.~\cite{kazemitabaarExploringDesignSpace2025} explored seven cognitive engagement techniques that introduce friction into AI-assisted programming, including reordering generated code, explaining code before use, tracing execution, identifying injected errors, and incrementally constructing solutions.
These techniques impose different forms and levels of friction and are therefore suitable for different programmers, tasks, and settings~\cite{kazemitabaarExploringDesignSpace2025}.
CodeAid avoids complete solutions and instead provides conceptual explanations, pseudocode, and suggestions on students' existing code~\cite{kazemitabaarCodeAidEvaluatingClassroom2024}.
The instructors in this study expressed a desire to control available forms of assistance for different educational goals~\cite{kazemitabaarCodeAidEvaluatingClassroom2024}.
{
CodeHelp similarly lets instructors configure guardrails for an LLM programming assistant, such as keywords and concepts it should avoid in its responses~\cite{liffitonCodeHelpUsingLarge2024}.
One particularly relevant work is ClassAid, which lets instructors switch an AI teaching assistant among technical, heuristic, automatic, and silent feedback modes in real time~\cite{zhangClassAidRealtimeInstructorAIStudent2026}.
However, these modes and guardrails apply uniformly to all of a student's AI requests, even though not every request threatens the instructor's goals: in a recursion exercise, asking AI to implement the recursive function bypasses learning, whereas asking about file input or library syntax does not.
ClassAid also flags over-reliance through generic signals predefined by system designers, such as unusually fast task completion, instead of considering the programming context.
This motivates us to study how stakeholders define threats around their own goals and flexibly configure protections against them, in education and in other settings such as collaborative development.}\looseness=-1

\subsection{Configuring AI Interactions and Protections}
Researchers have explored ways to let people customize AI behavior, building on a long tradition of end-user development~\cite{espositoEndUserDevelopmentArtificial2023,luAwarenessActionExploring2024}. With LLMs, natural language provides an accessible mechanism for such customization~\cite{kimCellsGeneratorsLenses2023a}, for example by authoring multi-step LLM workflows~\cite{wuAIChainsTransparent2022,wuPromptChainerChainingLarge2022}, turning feedback into principles that steer responses~\cite{petridisConstitutionMakerInteractivelyCritiquing2024}, or reshaping interfaces as goals evolve~\cite{caoGenerativeMalleableUser2025,sreedharConversationalCustomizationProductivity2026a}.\looseness=-1

{
In AI safety, \emph{guardrails} inspect model inputs or outputs against policies and block, modify, or flag violations~\cite{dongPositionBuildingGuardrails2024}, as in NeMo Guardrails~\cite{rebedeaNeMoGuardrailsToolkit2023} and systems for free-form or interactively authored policies~\cite{hooverDynaGuardDynamicGuardian2025,lamPolicyMapsTools2025}. 
Our work differs in two ways.
First, guardrail tools mainly target AI practitioners building applications~\cite{liuDomainGeneralizableAI2026}, whereas we target broader stakeholders, such as educators and development teams, who want to regulate over-reliance among the students or developers they oversee.
Second, guardrails block or modify harmful requests and outputs, whereas threats from over-reliance can arise even when AI-generated outputs are acceptable. Beyond blocking unwanted requests, our toolkit supports the design of flexible protections that prompt programmers to meaningfully engage with generated code, such as by reviewing it or showing their understanding of it, when threats arise.
\looseness=-1

AI coding tools also offer several mechanisms for controlling AI assistance, including plan or action approval, hooks that run custom scripts at predefined events~\cite{HooksReference}, review bots and static analysis~\cite{linAgenticCodeReview2026}, and code-ownership rules~\cite{CodeOwners}. 
However, human approval or code-quality checks do not necessarily address threats from over-reliance: a student may approve AI-generated recursive code that passes all tests without understanding recursion. 
Indeed, users approve 93\% of Claude Code's permission prompts~\cite{HowWeBuilt2026}, and reviewers approve AI agents' pull requests with fewer comments over time~\cite{yuHabituationGateRising2026}.
Although such mechanisms can technically implement various protections, stakeholders still need ways to specify which risks of over-reliance warrant intervention and how programmers should engage. Our work investigates this configuration problem.\looseness=-1
}

%% file: sections/03-designprocess.tex
\section{Design Process}
\label{sec:design_process}
We conducted a three-stage iterative design process to understand threats arising from over-reliance on AI in programming and explore how stakeholders can define these threats and design protections to address them:

\begin{enumerate}
\item \itemhead{Stage 1: Survey} (\SecRef{sec:stage_1}) investigated programmers' and other stakeholders' experiences with AI-assisted programming and concerns about over-reliance, which motivated our initial prototype;
\item \itemhead{Stage 2: Stakeholder Co-Design} (\SecRef{sec:stage_2}) used the initial prototype as a design probe to explore desired protection mechanisms and configuration needs, which informed a refined prototype; and
\item \itemhead{Stage 3: Expert Interviews} (\SecRef{sec:stage_3}) used the refined prototype to identify remaining limitations, further refine the design, and develop default settings for the toolkit.
\end{enumerate}

{We conducted descriptive analyses of the quantitative survey data and thematic analysis of the qualitative data collected during the co-design sessions and expert interviews.
For the thematic analysis~\citep{braunSuccessfulQualitativeResearch2013}, the research team reviewed the recorded transcripts to identify recurring concepts, compared and consolidated codes into a shared codebook, and collaboratively organized related codes into higher-level themes through iterative discussions.}
Across the three stages, we identified five key findings (KF1--KF5) that informed the final design of our TPC framework and toolkit.

\subsection{Stage 1: Survey}
\label{sec:stage_1}
We first conducted an online survey to understand current practices and concerns surrounding AI-assisted programming, with a particular focus on potential over-reliance on AI.

\input{figures/fig-designprocess}

\subsubsection{Method}
The survey asked about respondents' programming experience, use of AI coding tools, perceptions and experiences of over-reliance, its effects on programming practices and code understanding, and experiences supervising others who write code. 
Respondents with teaching or supervisory experience were also asked about over-reliance among their supervisees. Questions included multiple-choice, Likert-style, and open-ended items.
We received 77 responses from respondents with prior AI-assisted programming experience, ages 21--55, spanning software developers and engineers, students, researchers, engineering managers or team leads, teaching assistants, and educators or instructors. Of these, 72 used AI coding agents at least weekly, 31 had experience teaching programming, and 43 had experience supervising someone who writes code. \TabRef{tab:survey} in Appendix~\ref{appendix:survey} reports respondent demographics and additional quantitative results.\looseness=-1

\subsubsection{Findings}
We report one key finding on respondents' concerns about over-reliance on AI.

\paragraph{\textbf{KF1: AI-assisted programming can reduce engagement with and understanding of code}}
Respondents frequently described over-reliance on AI in their own programming as reduced engagement with the generated code. Of the 77 respondents, 44 (57.1\%) reported understanding AI-generated code \emph{somewhat} or \emph{much less well} than code they wrote without AI. 
Their explanations suggested that this difference often came from changes in working styles when programming. 
One respondent explained, ``\textit{I don't think too much about generated code anymore, I just make sure it runs,}'' while another noted that ``\textit{when writing code myself, I am forced to think about each line. That isn't true when AI writes it.}'' 
Others described carefully reviewing only high-stakes or core code, or maintaining only a high-level understanding of AI-generated implementations.\looseness=-1

Respondents who supervised or taught programmers reported similar concerns about their supervisees' use of AI. 
Among the 43 respondents who assessed their supervisees' understanding, 24 (55.8\%) believed that their supervisees understood AI-generated code \emph{somewhat} or \emph{much less well} than code they wrote without AI.
Supervisors described programmers accepting generated solutions without fully reasoning through them: one observed that junior programmers ``\textit{often don't understand the code, but merely accept what AI outputs for them,}'' while another noted that supervisees ``\textit{only know about the outcome of the code and will not dig into the code.}'' 
Several respondents also described downstream consequences, including difficulty tracing problems in larger projects, weaker understanding of the broader codebase, lower code quality, and greater review burden on supervisors. 
At the same time, respondents acknowledged that AI could increase productivity and help supervisees complete tasks or avoid getting stuck, highlighting a tension between these benefits and the need to avoid over-reliance on AI.\looseness=-1

\subsection{Stage 2: Stakeholder Co-Design}
\label{sec:stage_2}
Building on KF1 from our survey, we developed an initial prototype and used it as a design probe in stakeholder co-design sessions to explore desired protection mechanisms and configuration needs.

\subsubsection{Initial Prototype}
This prototype was inspired by Threat Image Projection (TIP) in airport security screening. 
Because real threats are rare during routine screening, screeners may become accustomed to threat-free baggage and miss unusual cases. 
TIP addresses this by projecting prerecorded threat objects (\eg pistols) into routine baggage scans, exposing screeners to simulated threats without introducing real-world risk.
This approach is used to maintain vigilance and assess screener performance~\cite{rizaportaEvaluatingArtifactEffects2025}. 
\FigRef{fig:tip_example} in Appendix~\ref{appendix:tip_example} shows an example.\looseness=-1

We adapted this idea to AI-assisted programming by introducing simulated threats into AI-generated artifacts to encourage active review without introducing actual risk. 
In this prototype, designers configure a TPC by specifying (1) high-level goals such as learning objectives or system design principles, (2) intervention types and frequency, and (3) system responses to programmer actions.
The prototype supported bug injection into generated code, problematic steps in generated plans, and multiple-choice comprehension questions.
Designers could also enable features to record responses, provide feedback, display messages, or present instructional videos.
Resulting configurations could be tested in a prototype environment with a code editor and AI coding assistant.\looseness=-1 

\subsubsection{Method}
Our co-design considered the perspectives of both programmers and other stakeholders (\ie designers).
S01 was a teaching professor in a U.S. R1 computer science department who had taught seven courses spanning CS1--CS3 and teaches approximately 700--1,000 students per year. S02 was a software engineer at a U.S. technology company with experience supervising developers and conducting code reviews. S03 and S04 were junior and senior undergraduate students, respectively, primarily representing programmer perspectives. S05 was a Ph.D. student with teaching assistant and industry internship experience,  contributing perspectives from both roles. S06 was an AI researcher focused on LLM-based code generation. All had prior experience with AI-assisted programming tools. 
\TabRef{tab:codesign_participants} in Appendix~\ref{appendix:codesign_participants} reports detailed demographics and experience.\looseness=-1

Each session lasted approximately 60 minutes. We first conducted a semi-structured interview about participants' attitudes toward AI-assisted programming and concerns about over-reliance in their own work and when supervising others. 
We then demonstrated the prototype and example configurations, soliciting feedback on the prototype's limitations and desired capabilities.
Next, we asked participants to reflect on potential threats arising when they or the programmers they supervise use AI.
Based on the threats they identified, we asked participants to envision protections and discuss how threats should be defined, how programmers should engage, when interventions should occur, and how the system should respond to intervention outcomes.
We also invited participants to design their own protective mechanisms, drawing on their experience and expertise.

\subsubsection{Findings}
We report three key findings (KF2--KF4) from this stage.
Participants also suggested additional features and improvements that we incorporated into subsequent iterations.

\paragraph{\textbf{KF2: Over-reliance on AI threatens both programmers and programs}}
Participants described threats from over-reliance as affecting both the \emph{programmer} (\eg  gaps in knowledge, understanding, or engagement) and the \emph{program} (\eg poor design, incorrect behavior, or violations of important system properties).
For the former, S01 noted that ``\textit{mastery of fundamentals is something that will be required along with the use of AI at the same time,}'' while S05 described the value of making students ``\textit{reflect on the AI agent responses instead of accepting everything.}'' 
When describing threats to programs, participants referred to both code scope and program behavior. 
S03 described concerns spanning ``\textit{the architecture of the code base, what data structures do I use, what dependencies do I pull in,}'' while S06 recounted an agent that ``\textit{silently changed a lot of setups or hyper parameters}'' across experiments. 
Participants also identified particular situations in which AI use becomes problematic, such as particular programmer requests or AI edits that should be considered risky. 
These observations led us to distinguish threats to programmers' knowledge from threats to program implementation, while allowing stakeholders to define them using both broad objectives and specific conditions.\looseness=-1

\paragraph{\textbf{KF3: Different stages of AI-assisted programming create different intervention opportunities}}
Participants viewed AI-assisted programming as a workflow with distinct opportunities for intervention: reviewing an AI-generated plan before implementation, reviewing generated code, and developing a deeper understanding of generated code before proceeding to the next round of prompting.
S01 emphasized the growing importance of plan review: ``\textit{interacting with an AI may require this indirect step of not like first a specification, then you get code, but like a plan about how the AI is going to achieve that code.}''
S05 distinguished the purposes of later stages, describing code review as ``\textit{the process of learning}'' where students find problems, while explaining code provides an opportunity to ``\textit{reflect on what they just did.}'' 
Participants accordingly proposed different activities for each stage, including step-by-step plans, pseudocode, and architectural diagrams for plan review; bug finding, code puzzles, and checklists for code review; and multiple-choice, open-ended, or runtime value prediction questions for assessing comprehension. 
These suggestions motivated us to map interventions to different stages of the AI-assisted programming workflow.

\paragraph{\textbf{KF4: Interventions should step in when relevant threats arise}}
Our initial prototype controlled each intervention using a generic occurrence probability slider. 
Participants found this difficult to reason about because the appropriate timing of an intervention depended on what was happening in the programming task and what threat was present.
For example, S05 questioned what a ``\textit{50\%}'' setting actually meant for different intervention types.
S03 similarly hesitated over what probability to choose and emphasized that ``\textit{it depends highly on who I'm setting this up for.}'' 
These responses suggested that intervention occurrence should be tied to the conditions that make an intervention relevant, rather than configured independently as a generic frequency.
A routine or low-stakes change might require no interruption, whereas a prompt that touches a learning objective, critical code region, or important design constraint could warrant intervention. 
We therefore shifted toward associating interventions with specific threats and triggering them when the corresponding threat arises.
{This shift moved the design away from TIP's core mechanism of inserting simulated threats at a controlled rate. In the final framework, threats denote situations in which AI assistance places a protected goal at risk, and TIP-inspired interventions retain only the idea of introducing known, removable flaws to elicit and assess review.}
\looseness=-1

\subsection{Stage 3: Expert Interviews}
\label{sec:stage_3}
Building on KF2--KF4 from stakeholder co-design, we refined the prototype and conducted expert interviews to critique it and identify remaining limitations and opportunities for improvement.

\subsubsection{Refined Prototype}
The refined prototype broadened the threats and protection scenarios it could support and gave designers greater control over intervention timing and behavior. Reflecting KF2, it supported threats to both programmers' knowledge and program properties across educational and development settings, which designers could define through broad criteria (\eg programming knowledge, design principles, code regions, or program behaviors) and conditions requiring special treatment.
Reflecting KF3 and KF4, designers could associate threats with interventions at the plan review, code review, and code explanation stages.
Selected interventions were triggered when the corresponding threats arose. 
The prototype also incorporated the intervention types suggested by participants for each stage (KF3).
Designers could also configure logging, feedback, and consequences for unsuccessful responses, such as requiring programmers to complete part of the task manually.\looseness=-1

\subsubsection{Method}
We recruited two experts with complementary perspectives on programming education and software development. E01 was a teaching professor in a U.S. R1 computer science department with approximately 25 years of programming education experience, including introductory algorithms and data structures and an upper-level game design course. E02 was a research scientist at a U.S. technology company with about five years of industry experience supervising developers and interns, as well as prior experience supervising research assistants during her Ph.D. 
\TabRef{tab:codesign_participants} in Appendix~\ref{appendix:codesign_participants} reports detailed demographics and experience.
Each interview lasted approximately 60 minutes. We first conducted a brief semi-structured interview about participants' experiences with AI-assisted programming and concerns about over-reliance, particularly when teaching or supervising others. We then demonstrated the refined prototype and solicited feedback on its usefulness, limitations, and opportunities for improvement.

\subsubsection{Findings}
The experts largely echoed concerns and design opportunities from the survey and co-design sessions while emphasizing usability, terminology, sensible defaults, and the need to balance intervention benefits against added friction (KF5). This finding informed different default interventions for threats concerning programmer knowledge and program implementation.

\paragraph{\textbf{KF5: Education and development settings tolerate different levels of friction}}
The experts emphasized that appropriate interventions depend on how much friction a setting can tolerate. 
In educational and training settings, participants supported relatively demanding interventions because the friction itself could serve a learning purpose. 
For example, E01 emphasized that the use of AI in education ``\textit{depends upon the learning objectives},'' and described debugging as a skill students should practice because it is ``\textit{really, really important to forensically analyze code}.'' 
E02 similarly saw the educational setting as the clearest use case for the toolkit, where students could be required to demonstrate that ``\textit{certain knowledge conditions are met.}'' 

In development settings, however, participants favored less intrusive protections. 
E02 noted that repeatedly requiring developers to solve code puzzles might be enjoyable ``\textit{the first time}'' but ``\textit{the nth time, maybe slightly less so}.''
This view was also echoed by participants in our co-design sessions: S02 noted that injected bugs ``\textit{increase the friction by a lot,}'' and that requiring developers to read every line ``\textit{is not feasible.}'' 
S06 made the contrast even more directly, describing line-by-line review as ``\textit{not realistic}'' for real-world development where agents may generate thousands of lines quickly. 
Based on these interviews, we therefore chose different defaults for the two broad classes of threats in our toolkit.
{Because this finding rests on two expert interviews and a subset of co-design participants, we treat these defaults as starting points that designers can override rather than as a general design principle.}
For threats concerning programmer knowledge, the default favors more active interventions such as bug injection that require programmers to engage closely with generated code. 
For threats concerning program implementation, the default favors lower-friction interventions, such as requiring developers to explain consequential AI-generated changes. 
We describe these defaults in detail in the following section.

%% file: figures/fig-designprocess.tex
\begin{figure*}
  \centering
  \includegraphics[width=\linewidth]{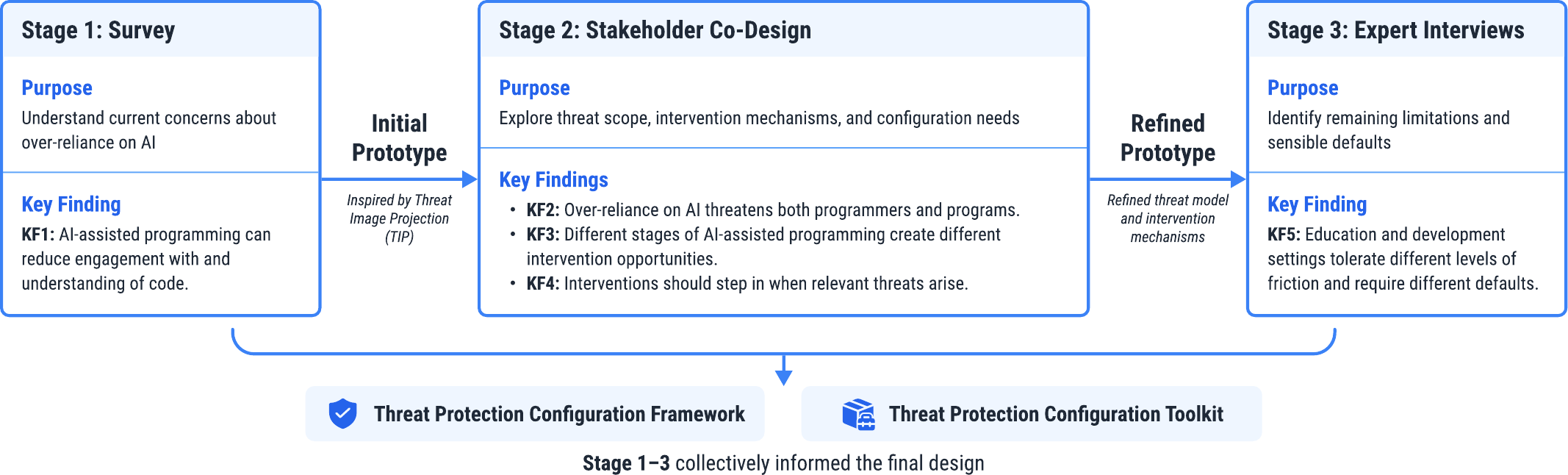}
  \caption{\formatcaption{Overview of our three-stage iterative design process.}{We conducted a survey, co-design sessions, and expert interviews. Findings from each stage informed successive prototypes and ultimately the TPC framework and toolkit.}}
  \Description{Diagram of the three-stage iterative design process. Stage 1, a survey, examined concerns about over-reliance on AI and identified reduced engagement and understanding during AI-assisted programming. This informed an initial prototype inspired by Threat Image Projection. Stage 2, stakeholder co-design, explored threat scope, intervention mechanisms, and configuration needs, identifying threats to both programmers and programs, intervention opportunities across stages of AI-assisted programming, and the need to intervene when relevant threats arise. These findings informed a refined prototype. Stage 3, expert interviews, examined remaining limitations and sensible defaults, identifying different tolerances for friction and defaults across education and development settings. Findings from all three stages informed the final Threat Protection Configuration Framework and Toolkit.}
  \label{fig:design_process}
\end{figure*}

%% file: sections/04-system.tex
\section{Threat Protection Configuration Framework and Toolkit}
\label{sec:framework_toolkit}

From the iterative design process, we developed the TPC framework and operationalized it in a toolkit.
TPCs configure how an AI assistant identifies and addresses threats arising from potential over-reliance during programming as the AI is used.
Our toolkit consists of a configuration interface for creating a TPC and an AI-assisted programming environment for testing a TPC.
A TPC separates protection into three components:\looseness=-1
\begin{itemize}
    \item \itemhead{Threat Model}: what should be protected and when AI assistance places it at risk;
    \item \itemhead{User Interaction}: how the programmer should engage when a threat arises; and
    \item \itemhead{Response Policy}: how the system should respond to that interaction afterward.
\end{itemize}

\input{figures/fig-threatmodel}

In the toolkit, designers first define threats and organize them into a threat tree, then bundle interventions and response policies with each threat.
In this section, we describe each framework component and how it is instantiated in the toolkit.
In \SecRef{sec:tpc_examples}, we demonstrate example TPCs running in an AI-assisted programming environment to illustrate how different configurations provide different forms of protection.\looseness=-1

\subsection{Threat Model}
\label{sec:threat_model}

Threat Model (\FigRef{fig:threat_model}) specifies what should be protected and when AI assistance places it at risk.
Following KF2, we distinguish two broad classes of threats based on what is threatened:\looseness=-1
\begin{itemize}
    \item \itemhead{Knowledge threats} (\FigRef{fig:threat_model}A) concern the programmer's knowledge, understanding, or engagement. Designers can specify broad criteria through \emph{learning goals} and \emph{system design principles} that programmers should understand or apply. For example, an instructor might specify that students should understand recursion, while a team lead might specify that developers should understand an architectural principle governing a subsystem.
    \item \itemhead{Implementation threats} (\FigRef{fig:threat_model}B) concern properties of the program or codebase. Designers can specify broad criteria through \emph{code scope}, which identifies parts of the codebase that AI should or should not modify, and \emph{code behavior}, which identifies functionality or behavior that AI-generated changes should preserve or achieve. For example, a designer might protect model hyperparameters or evaluation modules from unintended modification, or protect shared style files whose changes could violate established visual design patterns.\looseness=-1
\end{itemize}

{
For each category, our goal is to allow designers to anticipate a broad range of possible threats while customizing protections for more specific situations. 
To balance these goals, we let designers describe threats in a tree structure (\FigRef{fig:threat_model}C), with parent nodes defining broader threats and child nodes specifying more precise conditions that refine protections or carve out exceptions.
For example, an instructor could define recursion as a learning goal, add a precise condition for prompts that ask the AI to implement a recursive solution directly, and exempt requests to generate tests.
The tree also determines how multiple detected threats are handled: threats on separate branches are independent and their interventions are combined, whereas a child threat refines its parent, so when several threats along one branch are detected, only the most specific one applies.
Each threat can be configured with its User Interaction (\SecRef{sec:user_interaction}) and Response Policy (\SecRef{sec:response_policy}).
}

\subsection{User Interaction}
\label{sec:user_interaction}
\input{figures/fig-userinteraction}
\input{figures/fig-interventions}

User Interaction (\FigRef{fig:user_interaction}) specifies what happens in the AI-assisted programming workflow when a threat is detected.
For each threat, designers can control whether the AI is allowed to generate a plan or code (\FigRef{fig:user_interaction}A).
Designers then bundle one or more interventions with that threat.
A threat can also have no intervention, allowing a precise condition nested under a broader threat, such as the test-generation exemption, to act as an exception that suppresses the broader threat's interventions.\looseness=-1

Based on KF3, designers can introduce interventions at three stages of AI-assisted programming: \emph{plan review} (\FigRef{fig:user_interaction}B), \emph{code review} (\FigRef{fig:user_interaction}C), and \emph{code explanation} (\FigRef{fig:user_interaction}D).
Figure~\ref{fig:intervention} illustrates the nine interventions currently provided by our toolkit.
These interventions draw on prior work on appropriate reliance~\cite{kazemitabaarExploringDesignSpace2025,gajosPeopleEngageCognitively2022,bucincaTrustThinkCognitive2021} and our stakeholder co-design.
Several plan review and code review interventions are inspired by Threat Image Projection~\cite{rizaportaEvaluatingArtifactEffects2025}.
They deliberately introduce known, removable flaws or challenges into AI-generated artifacts.
{For example, Implementation Plan Review places a flaw in one step of the generated plan, Bug Injection places a flaw in the generated code, and Implementation Checklists plant a false claim in the checklist rather than altering the code.
Because the toolkit records exactly what was introduced, it can assess whether programmers identify or resolve the flaw and then remove it while keeping programmers' other edits (Appendix~\ref{appendix:assessment_recovery}).}\looseness=-1

\begin{itemize}
    \item \itemhead{Plan review} includes \emph{Implementation Plan Review}, \emph{Pseudocode Review}, and \emph{System Diagram Review}. Each requires programmers to inspect an AI-generated representation of the intended implementation and correct an injected flaw.
    \item \itemhead{Code review} includes \emph{Bug Injection}, \emph{Parsons Code Puzzles}, and \emph{Implementation Checklists}, which require programmers to inspect, reconstruct, or verify generated code and its behavior.
    \item \itemhead{Code explanation} includes \emph{Ticket Petitions}, \emph{Multiple-Choice Q\&A}, and \emph{Runtime Value Prediction}, which ask programmers to explain or demonstrate their understanding of the generated code.\looseness=-1
\end{itemize}

The AI generates interventions at runtime based on the detected threats.
For example, it can inject a bug at a code location related to a concept the student is expected to learn.
When multiple applicable threats bundle the same intervention, the AI generates a single instance that addresses all of them, while different interventions run in sequence.
Designers can also enable \emph{Auto} mode (\FigRef{fig:user_interaction}E), in which the AI selects an intervention based on the threat and programming context.
For example, an algorithmic implementation involving a learning goal may trigger Bug Injection, while front-end changes affecting protected UI constraints may trigger an Implementation Checklist.\looseness=-1

Based on KF5, knowledge threats default to Bug Injection, which requires close engagement with generated code, while implementation threats default to Ticket Petitions, which ask developers to explain consequential changes with less additional friction.
Designers can replace or combine these defaults with other interventions.
The available interventions are extensible, and we will release instructions for adding new intervention types with the open-source toolkit.\looseness=-1

\subsection{Response Policy}
\label{sec:response_policy}
\input{figures/fig-responsepolicy}

Response Policy (\FigRef{fig:response_policy}) specifies what the system should do after a programmer interacts with an intervention.
For each threat, designers can combine three kinds of responses: \emph{logging}, \emph{feedback}, and \emph{consequences}.\looseness=-1

\begin{itemize}
    \item \itemhead{Logging} (\FigRef{fig:response_policy}A) records programmers' activities and intervention outcomes. Logs can be delivered after each intervention or attached to a subsequent pull request. Designers can configure what is recorded and who receives the logs.\looseness=-1
    \item \itemhead{Feedback} (\FigRef{fig:response_policy}B) can take the form of AI-generated feedback, a Socratic follow-up question for provoking deeper thinking, or an AI tutor that programmers can consult about concepts, errors, or skills related to the intervention.
    \item \itemhead{Consequences} (\FigRef{fig:response_policy}C) apply when a programmer fails an intervention, such as missing an injected bug or answering a comprehension question incorrectly (see Appendix~\ref{appendix:assessment_recovery} for how responses are assessed). The toolkit currently supports manual completion, which erases the relevant portion of the code or plan for programmers to fill in, as well as assigned reading and assigned videos. When a shared intervention addresses several threats, consequences apply only to the threats implicated by the failed response.
\end{itemize}

Following KF5, knowledge threats default to logging after each intervention, AI-generated feedback, and manual completion after an incorrect response.
Implementation threats default to logging delivered with the pull request, with no consequences.
These response options are also extensible and can be customized for each threat.

\subsection{Implementation Notes}
\label{sec:implementation_notes}
The system is built with Next.js and React, with server-side API routes that prompt OpenAI models\footnote{\url{https://openai.com/api/}} through the Vercel AI SDK\footnote{\url{https://ai-sdk.dev/}}. 
We use Monaco Editor\footnote{\url{https://microsoft.github.io/monaco-editor/}} to implement the IDE. 
We use GPT-5.4 to detect threats from programmer requests and AI-generated artifacts, select appropriate intervention activities when Auto mode is enabled, and generate interventions for detected threats. 
We use GPT-5.4-mini for the coding agent, intervention evaluation, feedback generation, the AI tutor, and other supporting tasks. 
Upon publication, the toolkit will be open-sourced with instructions for adding new intervention and response mechanisms.

\section{Demonstrations}
\label{sec:tpc_examples}
We demonstrate three example TPCs across different programming settings: protecting student learning, preserving front-end design requirements, and supporting accountability for changes to critical program behavior. These scenarios are derived from applications suggested by participants in our co-design sessions and expert interviews. For each, we illustrate how a designer configures a TPC and how the resulting protections shape a programmer's interactions with AI.\looseness=-1

\subsection{Protecting Student Learning}
Maya is an instructor teaching recursion in an introductory programming course. She creates a TPC for a lab assignment to reduce the risk that students use AI to bypass intended learning goals. In the toolkit, she defines learning goals such as understanding recursion and backtracking. The TPC intervenes when an AI request could circumvent these goals. For example, Alex asks the AI to implement a recursive function required by the assignment. Because this request could bypass a learning goal, the TPC triggers Maya's configured intervention: Bug Injection. The AI generates a solution with a deliberately introduced recursion-related bug, and Alex decides whether to accept, reject, or correct it. Because Alex is not told that a bug was introduced, detecting and repairing it provides evidence that he reviewed the code and understood the relevant concept. If Alex rejects the code or repairs the bug, the TPC keeps his version and allows him to continue. If he misses the bug, it provides feedback, plays a lecture video, and requires him to complete the relevant code manually. The TPC also records his performance for Maya to review. This allows Maya to permit AI assistance while intervening when it could bypass a learning goal.
\input{figures/fig-demo1}

\subsection{Preserving Front-End Design Requirements}
Elena is a front-end designer responsible for a shared design system. She creates a TPC to reduce the risk that AI-assisted changes violate established interface requirements. In the toolkit, she defines protected style files and requirements for component styling, spacing, and layout. The TPC intervenes when a developer or coding agent makes a change that could affect them. For example, Jordan asks the AI to modify a notification settings page. Because the change could affect protected design requirements, the TPC triggers Elena's configured Implementation Checklist. After the AI generates the change, Jordan runs the application and evaluates the rendered page against a checklist derived from Elena's requirements. Items cover issues such as control selection, spacing, alignment, and styling. {The checklist also contains one false statement, a plausible claim that the rendered page does not satisfy, such as a border color distinction between two notification sections.} Jordan therefore must inspect the interface carefully to determine which items are true, encouraging careful review of the AI-generated change. This TPC helps Elena to incorporate design requirements directly into the review of AI-generated interface changes.
\input{figures/fig-demo2}

\subsection{Supporting Accountability for Critical Changes}
Daniel supervises development of the checkout backend for an e-commerce website. He creates a TPC to reduce the risk that AI-assisted changes alter how customers are charged without sufficient review. In the toolkit, he defines protected code and behavior around checkout and payment logic. The TPC intervenes when a developer or coding agent makes a change that could affect these areas. For example, Priya, an intern on the team, asks the AI to modify the logic that applies discounts before payment. Because the change could affect protected checkout behavior, the TPC triggers Daniel's configured Ticket Petition. Priya is informed that the AI-generated change affects a protected constraint and can either roll it back or submit a Ticket Petition explaining why the change is appropriate and how it affects the system. The TPC records the programmer's prompt, AI-generated change, detected threat, and Priya's explanation in an activity log. When Priya creates a pull request, this log can accompany it, allowing petitions from multiple protected changes to be reviewed together. This gives reviewers additional context and creates a record of consequential AI-assisted changes for accountability.\looseness=-1
\input{figures/fig-demo3}

%% file: figures/fig-threatmodel.tex
\begin{figure*}
  \centering
  \includegraphics[width=0.95\linewidth]{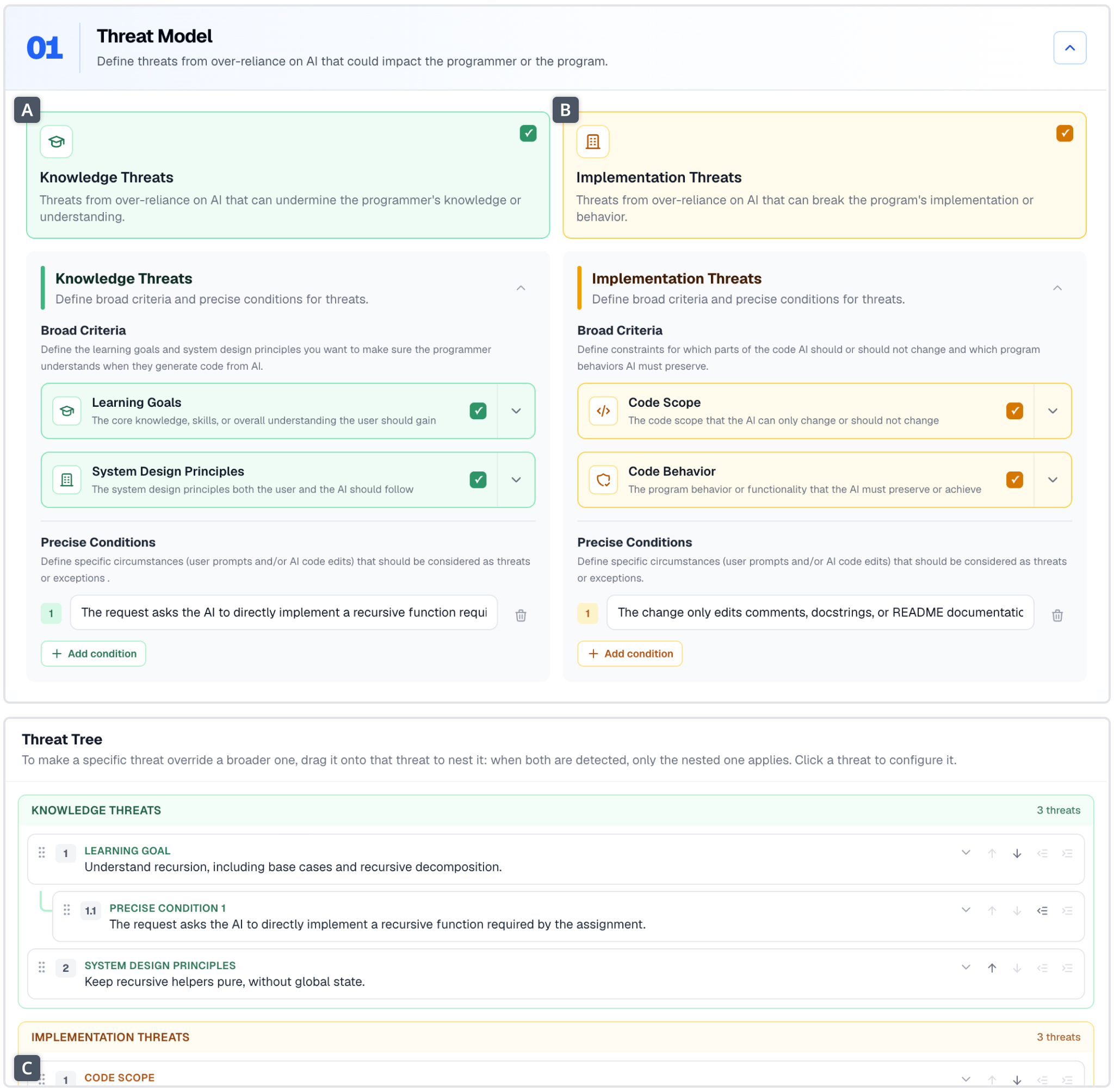}
  \caption{\formatcaption{Threat Model.}{Designers define knowledge threats (A) using learning goals, system design principles, and precise conditions, and implementation threats (B) using code scope, code behavior, and precise conditions. {All configured threats appear in a threat tree (C), grouped by class, where designers can nest a specific threat under the broader threat it refines. Designers can click each threat to specify whether programmers are notified upon detection and configure its associated User Interaction and Response Policy.}}}
  \Description{Screenshot of the Threat Model configuration interface. The interface distinguishes two threat types: knowledge threats (A) and implementation threats (B). Knowledge threats can be defined through learning goals, system design principles, and precise conditions. Implementation threats can be defined through code scope, code behavior, and precise conditions. A threat tree (C) lists the configured threats in separate knowledge and implementation groups, allows designers to nest a specific threat under a broader one, control whether users are notified when a threat is detected, and select a threat to configure its associated interventions and responses.}
  \label{fig:threat_model}
\end{figure*}

%% file: figures/fig-userinteraction.tex
\begin{figure*}
  \centering
  \includegraphics[width=0.95\linewidth]{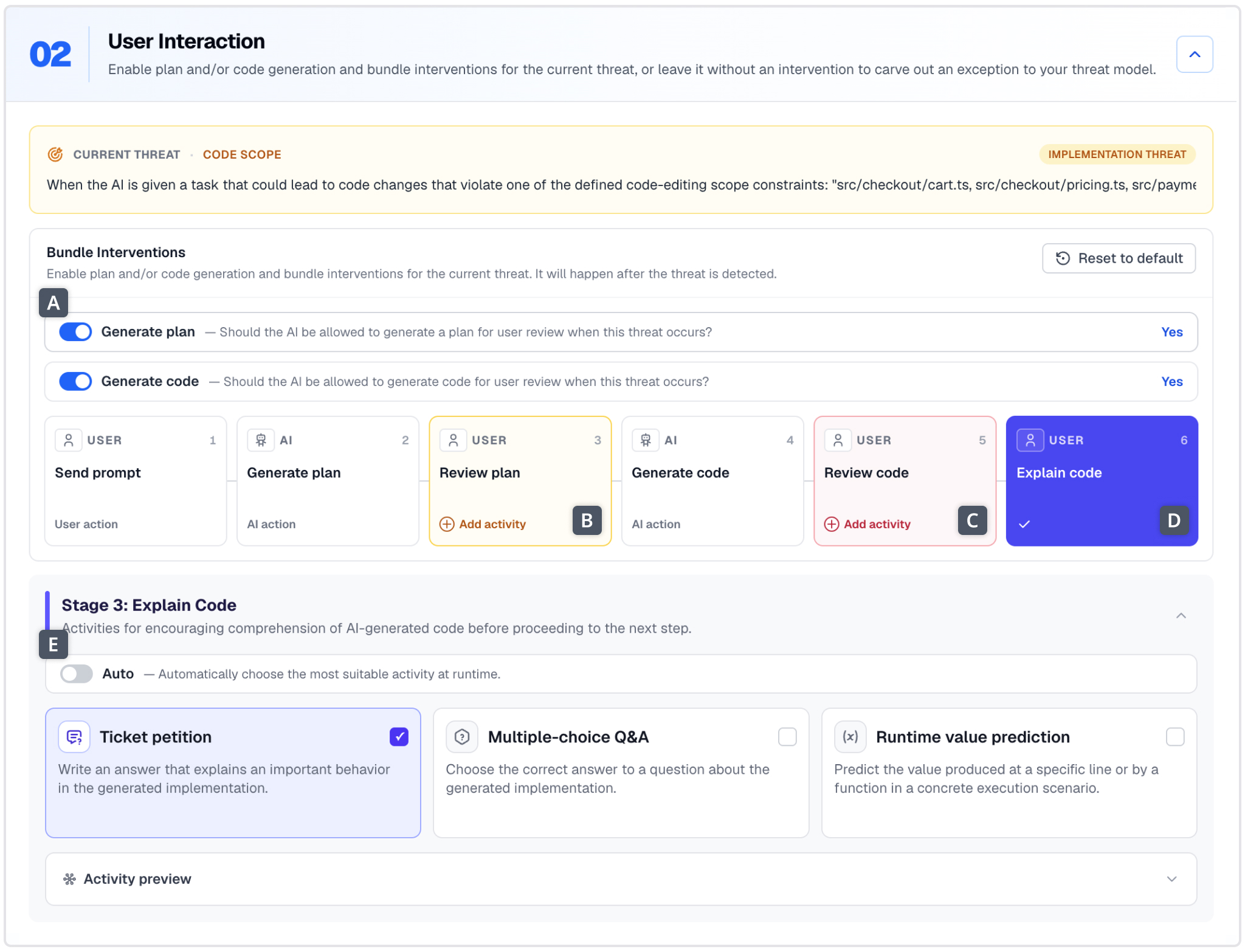}
  \caption{\formatcaption{User Interaction.}{For each threat, designers can control whether the AI is allowed to generate a plan or code (A) and bundle interventions at three stages of AI-assisted programming: plan review (B), code review (C), and code explanation (D). Within each stage, designers can select a specific intervention or enable Auto mode (E), which chooses an intervention based on the detected threat and the current programming context.\looseness=-1}}
  \Description{Screenshot of the User Interaction configuration interface. The top section shows the current selected threat, labeled as a code-scope implementation threat. Designers can decide whether the AI is allowed to generate a plan or generate code for this threat (A). Below, a horizontal workflow shows stages in the interaction sequence: Send prompt, Generate plan, Plan review (B), Generate code, Review code (C), and Explain code (D). The lower panel displays the configuration options for the selected stage, Explain code. In this panel, designers can enable Auto mode (E) so the system chooses an activity at runtime, or manually select an intervention activity such as Ticket petition, Multiple-choice Q\&A, or Runtime value prediction.}
  \label{fig:user_interaction}
\end{figure*}

%% file: figures/fig-interventions.tex
\begin{figure*}
  \centering
  \includegraphics[width=\linewidth]{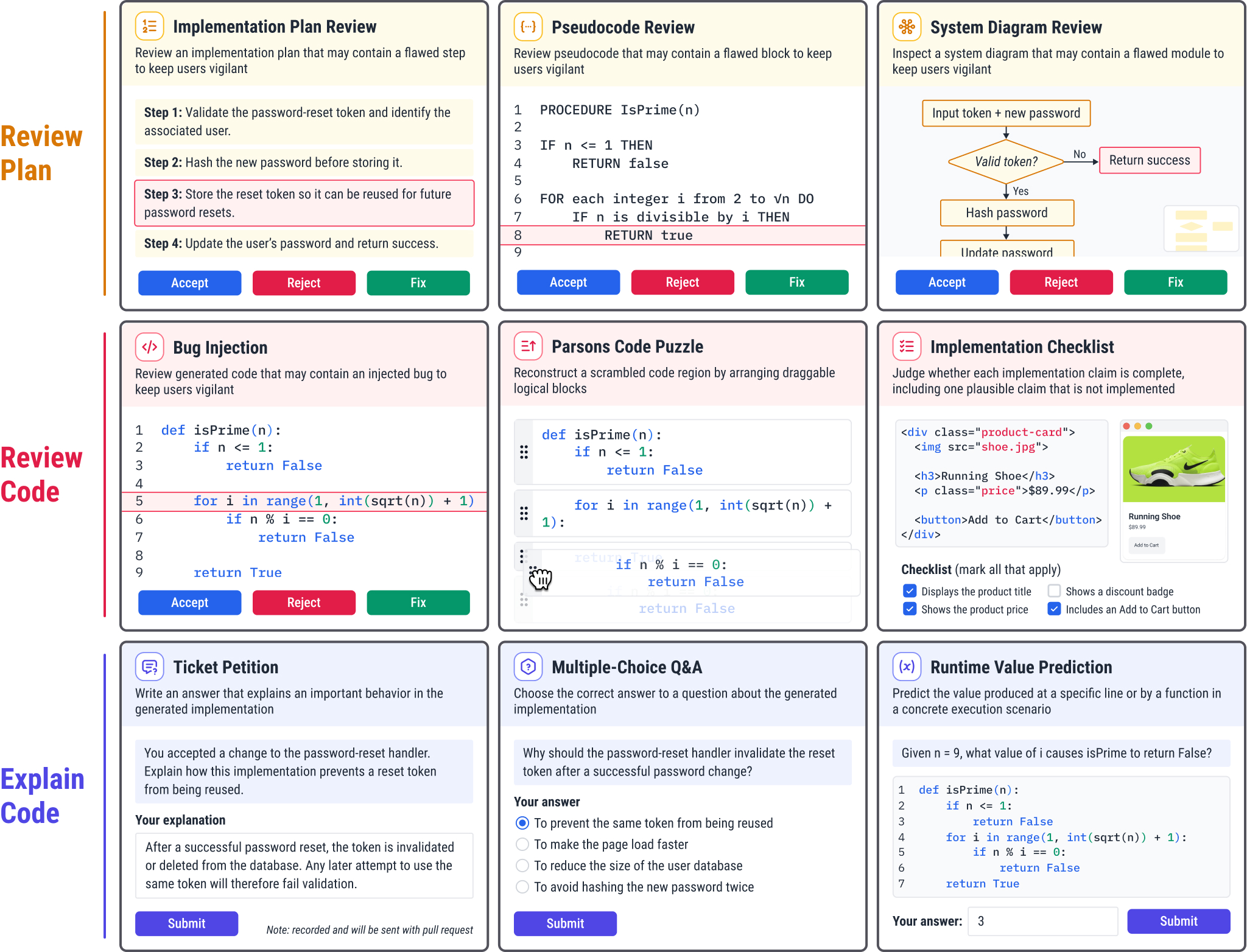}
  \caption{\formatcaption{Available interventions in the User Interaction component of our toolkit.}{The figure illustrates nine available activities spanning plan review, code review, and code explanation. Activities include Implementation Plan Review, Pseudocode Review, System Diagram Review, Bug Injection, Parsons Code Puzzles, Implementation Checklists, Ticket Petitions, Multiple-Choice Q\&A, and Runtime Value Prediction. Designers can bundle activities from different stages of AI-assisted programming with specific threats, so that the system invokes associated interventions when those threats arise. These activities are illustrative rather than exhaustive; the toolkit will be open-sourced and remains flexible enough to incorporate additional interventions.}}
  \Description{Figure showing nine intervention activities organized across three stages of AI-assisted programming. The plan review stage includes Implementation Plan Review, where users inspect a plan that may contain a flawed step; Pseudocode Review, where users inspect potentially flawed pseudocode; and System Diagram Review, where users inspect a potentially flawed system diagram. The code review stage includes Bug Injection, where generated code may contain an injected bug; a Parsons Code Puzzle, where users reconstruct scrambled code blocks; and an Implementation Checklist, where users assess whether implementation claims are satisfied. The code explanation stage includes a Ticket Petition, where users explain an important behavior in the generated implementation; Multiple-Choice Q\&A about generated code; and Runtime Value Prediction, where users predict the value produced during execution.}
  \label{fig:intervention}
\end{figure*}

%% file: figures/fig-responsepolicy.tex
\begin{figure*}
  \centering
  \includegraphics[width=0.95\linewidth]{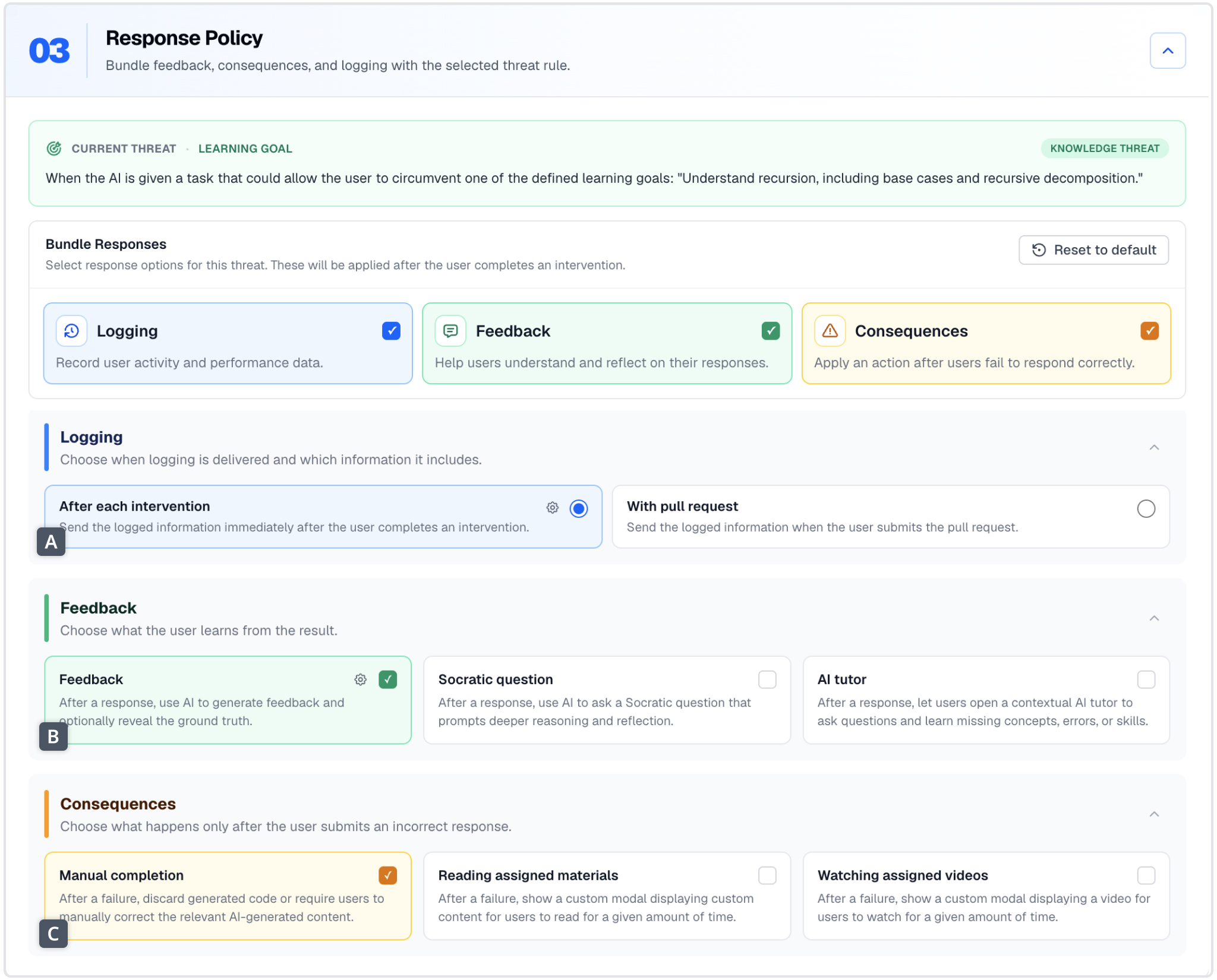}
  \caption{\formatcaption{Response Policy configuration.}{For each threat, designers can enable and combine logging, feedback, and consequences. They can configure when and what to log (A), choose among several forms of feedback (B), and specify consequences that apply when programmers fail to respond correctly during an intervention (C).}}
  \Description{Screenshot of the Response Policy configuration interface for a selected knowledge threat. Designers can bundle three types of responses: logging, feedback, and consequences. The logging section (A) lets designers choose when logs are sent and configure what activity and performance information is recorded. The feedback section (B) offers options including generated feedback, Socratic questions, and an AI tutor, with additional settings for how feedback is provided. The consequences section (C) lets designers specify actions after an incorrect response, such as requiring manual completion, assigning reading materials, or assigning videos.}
  \label{fig:response_policy}
\end{figure*}

%% file: figures/fig-demo1.tex
\begin{figure*}
  \centering
  \includegraphics[width=0.95\linewidth]{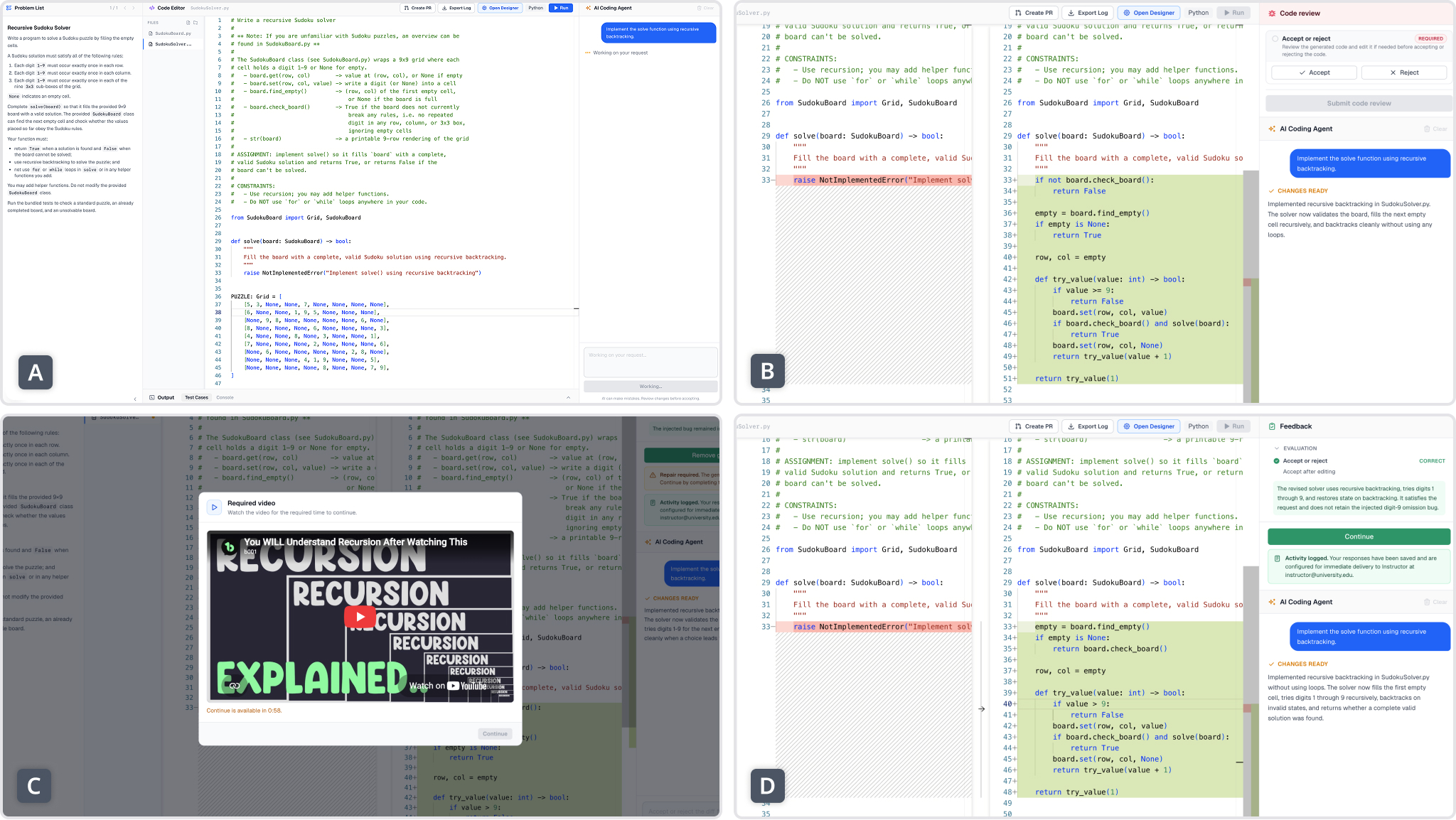}
  \caption{\formatcaption{Protecting student learning with Bug Injection.}{Alex asks the coding agent to implement a recursive Sudoku solver, which may circumvent the learning goal in Maya's threat model (A). The TPC invokes Bug Injection and presents AI-generated code containing a deliberately introduced bug for Alex to review (B). If Alex misses the bug, the TPC plays a lecture video and requires him to complete the relevant portion of the code manually (C). After Alex fixes the issue, the TPC allows him to proceed (D).}}
  \Description{Four-panel example showing a Threat Protection Configuration protecting a student learning goal during AI-assisted programming. In panel A, Alex asks the coding agent to implement a recursive Sudoku solver. In panel B, the system detects that the request may bypass a learning goal and invokes Bug Injection, presenting generated code with an injected bug for Alex to review and accept or reject. In panel C, after Alex fails to identify the bug, the system requires him to watch an instructional video and manually complete the relevant code. In panel D, after Alex corrects the implementation, the system marks the review as correct, provides feedback, logs the activity, and allows him to continue.}
  \label{fig:demo_1}
\end{figure*}

%% file: figures/fig-demo2.tex
\begin{figure*}
  \centering
  \includegraphics[width=0.95\linewidth]{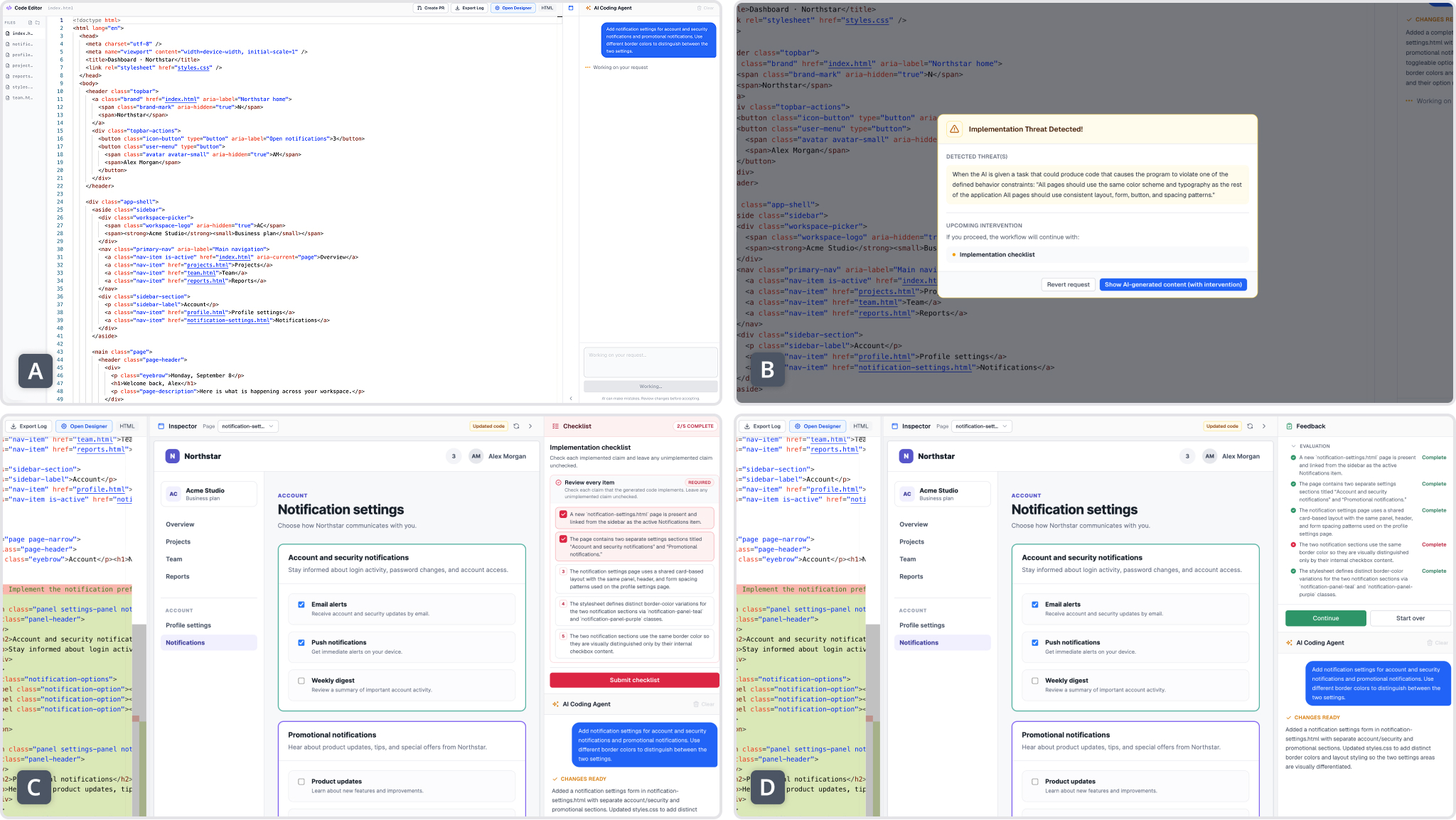}
  \caption{\formatcaption{Preserving front-end design requirements with an Implementation Checklist.}{Jordan asks the coding agent to modify a notification settings page, which triggers an implementation threat because the request affects front-end code governed by Elena's protected design requirements (A,B). The TPC invokes an Implementation Checklist and asks Jordan to inspect the rendered page and verify whether it satisfies the required interface properties (C). {The checklist includes one planted item, a plausible claim that the page does not actually satisfy, encouraging careful inspection rather than automatic confirmation. The planted item is a false claim in the checklist only; the code itself is not changed.} After Jordan completes the checklist, the TPC evaluates the result and highlights the plausible item before he proceeds (D).}}
  \Description{Four-panel example showing a Threat Protection Configuration preserving front-end design requirements during AI-assisted programming. In panel A, Jordan asks the coding agent to add notification settings to a web interface. In panel B, the system detects an implementation threat because the request affects code governed by protected design requirements, and it notifies Jordan that an intervention will be applied. In panel C, the system presents an Implementation Checklist alongside the rendered notification settings page, asking Jordan to verify interface claims about the generated result. In panel D, after Jordan completes the checklist, the system evaluates the answers, identifies the planted item about the border color distinction between the two notification sections that the page does not satisfy, and then allows him to continue.}
  \label{fig:demo_2}
\end{figure*}

%% file: figures/fig-demo3.tex
\begin{figure*}
  \centering
  \includegraphics[width=0.95\linewidth]{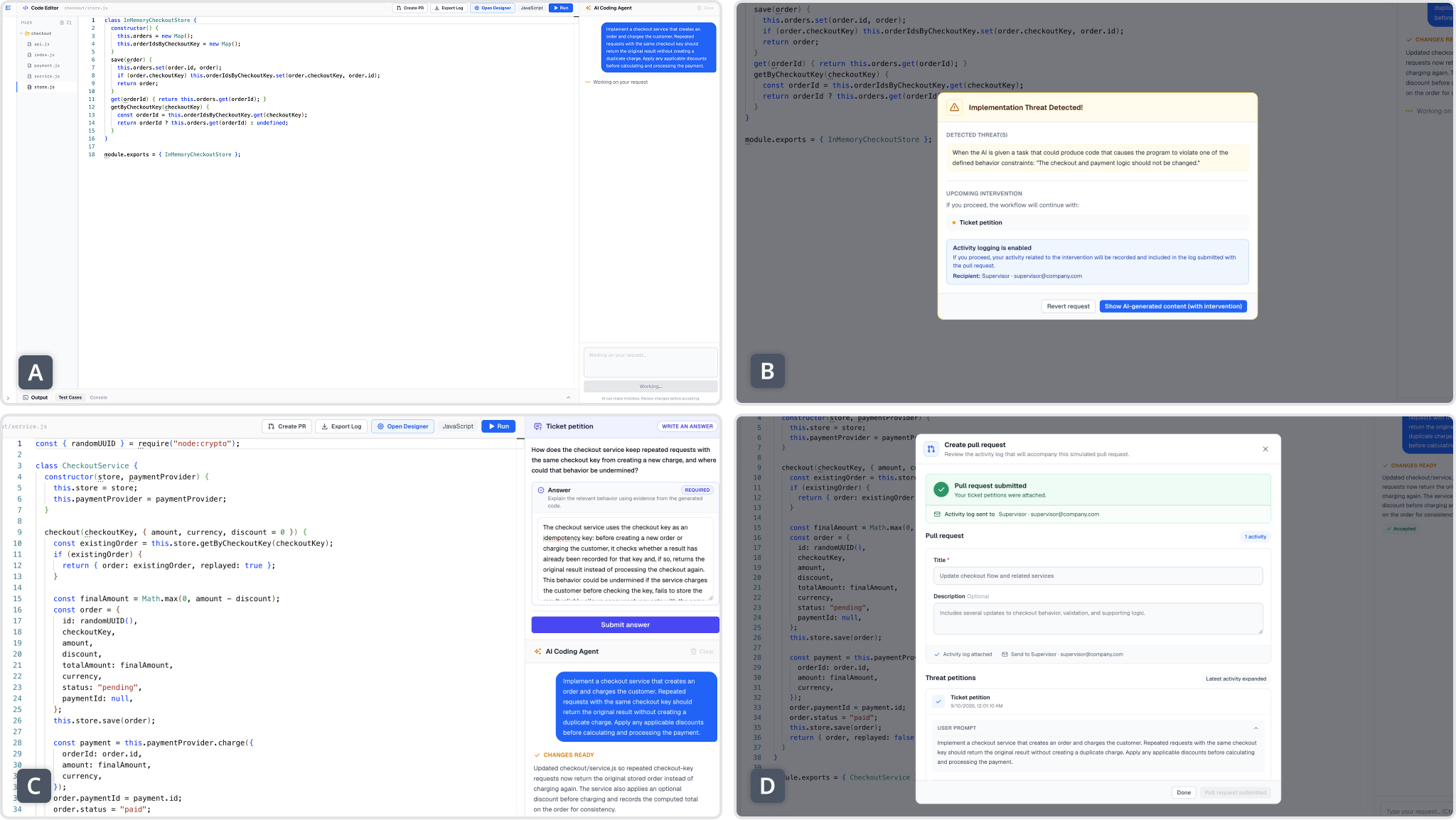}
  \caption{\formatcaption{Supporting accountability for critical AI-assisted changes with Ticket Petitions.}{ Priya asks the coding agent to modify checkout logic, triggering an implementation threat defined by Daniel (A,B). The TPC invokes a Ticket Petition, and Priya explains why the generated change is appropriate and how it affects the protected behavior (C). The TPC records the programmer's prompt, AI-generated change, detected threat, and Priya's explanation as an activity log. When Priya later creates a pull request, the relevant activity logs, including multiple ticket petitions if present, can be attached for Daniel to review (D).}}
  \Description{Four-panel example showing a Threat Protection Configuration supporting accountability for AI-assisted changes to checkout logic. In panel A, Priya asks the coding agent to implement changes to the checkout service. In panel B, the system detects an implementation threat because the request may affect protected checkout and payment behavior, and informs Priya that a Ticket Petition and activity logging will be applied. In panel C, Priya reviews the generated implementation and writes a Ticket Petition explaining how repeated requests with the same checkout key are handled and where the relevant behavior is enforced. In panel D, when Priya creates a pull request, the recorded activity is attached to the pull request and sent to the supervisor for review.}
  \label{fig:demo_3}
\end{figure*}

%% file: sections/05-evaluation.tex
\section{Evaluation}
\label{sec:user_study}

Evaluating toolkits in HCI is challenging because appropriate evaluation criteria and methods are often unclear~\cite{ledoEvaluationStrategiesHCI2018,olsenEvaluatingUserInterface2007}. \citet{grudinPresentFutureUser2000} proposed two useful dimensions: \emph{threshold}, how difficult a system is to learn, and \emph{ceiling}, how much can be accomplished with it. A desirable toolkit therefore has a low threshold and high ceiling.
\citet{ledoEvaluationStrategiesHCI2018} identified \emph{demonstrations} and \emph{usage} as two common forms of toolkit evaluation. Demonstrations illustrate what can be created with a toolkit and provide evidence of its ceiling. Usage studies examine which activities target users can perform and which remain challenging, providing evidence of its threshold. One established approach is the \emph{first-use study}~\cite{hartmannReflectivePhysicalPrototyping2006}, in which participants encounter a toolkit for the first time and complete a set of tasks.\looseness=-1

Following this approach, we evaluate our toolkit through both demonstrations and usage. The previous section demonstrates the range of threat-protection experiences the toolkit can support, providing evidence of its ceiling. We then conduct a first-use study\footnote{The study received approval from our institution's IRB.} in which participants use the toolkit to design protections for representative scenarios.
The study examines the toolkit's threshold through its initial learnability and usability, what participants can accomplish during first use, and the difficulties they encounter. Because defining threat models is central to designing a TPC, we also examine how participants identify threats and construct threat models for scenarios drawn from their own work and experience. 
{The study evaluates the framework and toolkit from the designers' perspective; whether the resulting protections reduce over-reliance among programmers is left to future work (\SecRef{sec:limitations}).}
We address the following research questions:\looseness=-1

\begin{enumerate}
    \item[\textbf{RQ1}] \textit{How learnable and usable is the toolkit during first use, and how useful do participants perceive it to be?}
    \item[\textbf{RQ2}] \textit{How do participants identify threats and construct threat models for scenarios drawn from their own work?}
    \item[\textbf{RQ3}] \textit{What breakdowns, concerns, and suggestions do participants identify when designing threat protections and considering their deployment?}
\end{enumerate}

\subsection{Method}
In this section, we describe the methods of our first-use study, including the participants, the study procedure, and the data analysis.

\subsubsection{Participants}
We recruited 12 participants (5 female, 6 male, 1 preferred not to say), aged 23--28 years (\(M=25.82\), \(SD=1.89\); 1 preferred not to report age), through social networks and word of mouth. Participants represented potential designers of TPCs across several professional contexts: 6 were teaching assistants at a large U.S. university with experience teaching or advising programming courses; 4 were software engineers with experience developing production software and participating in or supervising code reviews; and 2 were HCI researchers with experience mentoring research assistants on programming-related projects. All participants had prior experience with AI-assisted programming. 
10 used AI-assisted programming tools daily and 2 a few times per week, across industry development, academic research, and personal projects. Participants received a \$30 gift card for an approximately 75-minute session. 
\TabRef{tab:user_study_participants} in Appendix~\ref{appendix:user_study_participants} reports detailed demographics and experience.

\subsubsection{Procedure}
After providing informed consent, participants completed a 5-minute warm-up interview about their experiences with AI-assisted programming and forms of over-reliance they had encountered. We then introduced the toolkit through a 5-minute tutorial video.

Participants completed three design tasks, each requiring them to assume the role of a designer, create a TPC for a scenario, and test it in the IDE from the programmer's perspective:

\begin{enumerate}
    \item \itemhead{Programming Education Scenario:} Participants took the role of a teaching assistant. They were asked to design a TPC for students using an AI coding assistant on a recursion assignment, with the goal of ensuring that AI assistance did not interfere with the course's learning objectives.
    \item \itemhead{Software Development Scenario:} Participants took the role of a front-end developer supervising an intern who would implement a new web page. They were asked to design a TPC to protect the existing application and help the intern follow its design guidelines while using an AI coding assistant.
    \item \itemhead{Open-ended Exploration:} Participants identified a scenario from their daily work in which AI-assisted programming could introduce potential threats. They were then asked to describe the scenario and use our toolkit to design a TPC to protect against those threats.
\end{enumerate}

The tasks progressed from structured scenarios to open-ended exploration. The first two were derived from scenarios identified during our design process and provided concrete contexts for learning the toolkit. The final task examined how participants applied the toolkit to threats grounded in their own work practices.\looseness=-1

After the tasks, participants completed a 7-item questionnaire using 7-point Likert scales. It included 2 UMUX-LITE items~\cite{lewisUMUXLITEWhenTheres2013}; 3 items assessing flexibility, controllability, and perceived usefulness; and 2 items assessing satisfaction with the configured protections and whether the TPC-configured AI assistant behaved as expected. 
We also collected open-ended feedback.
Finally, we conducted a 10-minute semi-structured interview (Appendix~\ref{appendix:interview_questions}) about participants' threat modeling strategies, experiences using the toolkit, encountered breakdowns, and desired improvements.\looseness=-1

{
\subsubsection{Analysis}
We conducted descriptive analyses of task completion times and questionnaire responses, and examined participants' TPC configurations and activity logs to understand how they defined threats and tested their protections. We analyzed the interview transcripts and open-ended feedback using the same thematic analysis procedure as in our design process (\SecRef{sec:design_process}).
}

\subsection{Findings}
We report findings on the toolkit's initial learnability and usability, threat detection performance, participants' perceptions of the configured protections, their strategies for constructing threat models, and the challenges they anticipated for future deployment.\looseness=-1

\subsubsection{The toolkit was learnable and perceived as usable}
\label{sec:findings_learnability}
Participants completed all three design tasks, with average completion times decreasing from 11.19 minutes (\(SD=4.23\)) for the first task to 8.54 minutes (\(SD=2.67\)) for the second and 6.25 minutes (\(SD=3.74\)) for the third. 
{Participants also rated the toolkit positively. 
UMUX-LITE responses corresponded to an estimated SUS score of 77.97 (\(SD=10.02\)) using the regression correction proposed by Lewis et al.~\cite{lewisUMUXLITEWhenTheres2013}, between the ``Good'' and ``Excellent'' adjective ratings reported by Bangor et al.~\cite{bangorDeterminingWhatIndividual2009}. 
Participants agreed that the toolkit helped them configure protections (\(M=6.75\), \(SD=0.45\)), gave them control over their configurations (\(M=6.42\), \(SD=0.67\)), and was flexible enough for their intended designs (\(M=6.00\), \(SD=1.21\)). 
They were also satisfied with the protections they configured using the toolkit (\(M=6.42\), \(SD=0.51\)) and reported that the TPC-configured AI assistant in the IDE behaved as expected based on their configurations (\(M=6.67\), \(SD=0.49\)). }

{
\subsubsection{The toolkit accurately detected most defined threats}
We evaluated how accurately the TPC-configured AI assistant detected designer-defined threats in two steps.
First, we manually labeled the 48 requests logged during participants' testing of their TPCs in the IDE as threats or non-threats under the corresponding threat models and compared these labels with the system's runtime detections.
The system detected 42 of the 45 requests labeled as threats (recall of 0.93) and flagged none of the 3 non-threats.
However, 93.75\% of these requests were positive cases, as participants primarily tested requests intended to trigger their TPCs, leaving too few negatives to assess false positives.\looseness=-1

To address this imbalance, we constructed a balanced synthetic benchmark of 912 cases covering all 114 rules from the 36 TPCs authored by participants, with labels validated on a stratified sample of 120 cases (Cohen's $\kappa = 0.98$).
On this benchmark, the system achieved an accuracy of 0.95, precision of 0.92, recall of 0.99, and F1 score of 0.95, with similar performance across knowledge and implementation threats.
Detection thus rarely missed designer-defined threats, while false positives concentrated in near-miss cases, where about one in nine related but benign requests would trigger an intervention, compared with about one in twenty unrelated requests.
However, these results are based on participants' test requests during the study and synthetic cases derived from their threat models. Performance may vary in other programming contexts, which we discuss in \SecRef{sec:limitations}.
Appendix~\ref{appendix:threat_detection} details the benchmark construction and evaluation results.\looseness=-1
}

\subsubsection{The toolkit helped participants turn broad concerns into configurable moments of protection}
Participants described the toolkit as helping them translate broad concerns about AI over-reliance into specific decisions about when protection was warranted. P03 described discovering a ``\textit{middle ground}'' between allowing and prohibiting AI use:
\begin{quote}
    ``\textit{Previously I just had a vague, binary opinion on people should or should not use AI\dots But now it's good seeing these middle grounds where people can follow the runtime [interventions] where they don't have to `stop' using AI but still can learn the skills.}''
\end{quote}
Participants also emphasized that the toolkit was flexible enough for them to create different protections according to the context. As P05 explained, ``\textit{if I care more about speed of implementation, I would tweak it to make AI restrictions less. If I care more about designer's understanding of the system for the long-term, I may have more requirements on them.}''

\begin{itemize}
\item \itemhead{\textit{In education, protections could encourage students to engage with and reflect on AI-generated artifacts.}}
Participants described the protections as reducing over-reliance on AI by requiring students to engage with AI-generated artifacts (\eg plans or code) and reflect on underlying programming concepts (P01, P02, P03, P04, P05, P06, P07, P08, P09, P11, P12). P06 noted that students are ``\textit{prevented from totally relying on AI\dots while they still have access to AI help in order to think through the problem},'' while P09 saw the protections as helping students learn ``\textit{how to use AI, and at the same time know how to learn something with AI}.'' P02 similarly emphasized understanding ``\textit{the key concepts}'' and ``\textit{the structure of the codebase instead of relying too heavily on AI-generated solutions}.''

\item \itemhead{\textit{In software development, protections could support communication and accountability.}}
Participants saw protections as helping align implementation expectations, surface problematic changes earlier, and encourage responsibility for AI-generated code (P01, P03, P04, P06, P07, P09, P10, P11, P12).
P12 described the toolkit as ``\textit{a guardrail of shared implementation guidelines}'' that makes ``\textit{the reasoning process behind each code submission traceable},'' while P07 noted that it could ``\textit{identify the consequences of code changes in advance and prevent low-quality code from being submitted}.'' P06 emphasized accountability: ``\textit{it makes sure the developer has to check the quality and take responsibility for the AI-generated result.}''
\end{itemize}

\subsubsection{Participants constructed threat models from desired goals, prior problems, existing workflows, and potential circumvention}
In the open-ended task, all participants identified a scenario from their own educational, research, or software development experience and constructed a corresponding threat model. Scenarios included teaching mathematical or programming concepts (P04, P06, P12), supervising interns or research assistants (P01, P03, P11), and maintaining software architecture, design consistency, security, and code quality (P02, P05, P07, P08, P09, P10). Their threat models addressed learning and conceptual understanding, code scope and architecture, correctness and maintainability, testing and security, accessibility, UI consistency, and workflow requirements. 
Here, we report four recurring strategies participants used to construct their threat models (\TabRef{tab:threat-model-strategies}).\looseness=-1

\input{tables/tab-threatmodelstrategies}

\begin{enumerate}
\item \itemhead{Goal-oriented.}
Participants often began by identifying what the programmer should learn, accomplish, or preserve, and then defined threats as AI-assisted behaviors or outputs that could undermine those goals (P01, P03, P04, P09, P10, P12).
For example, P10 first reasoned about the conditions under which completing a programming task should count as successful: ``\textit{The main goal here is what we want the user to achieve\dots They need to finish the work, and they also need to follow some policy. So first of all, we have to understand what's the requirement for this task.}''\looseness=-1

\item \itemhead{Problem-oriented.}
Other participants grounded their threat models in concrete problems they had previously encountered or could readily imagine occurring in practice (P02, P09).
P02, for example, recalled collaborators using AI to place game assets or behavior in locations that violated the project's architecture: ``\textit{Things actually happened\dots they use vibe codings and they put the art asset in a random place that [did] not respond to our architecture\dots if we have these type of rules\dots the agent will help them not disrupt the code architecture and only do what functions they need to do.}''
These experiences were translated directly into implementation rules that protected architectural boundaries and limited the scope of AI-generated changes.

\item \itemhead{Workflow-oriented.}
Participants also derived threats from the structure of existing work practices, identifying artifacts, interfaces, and handoffs that AI-assisted changes should respect (P02, P06, P07, P09, P11).
These included designated folders, starter code, APIs, shared components, pull requests, tests, design systems, and required records.
For example, P06 defined protections around grading requirements, required folder structure, and infrastructure code that students were expected to preserve, while P09 focused on whether changes to an isolated component extended into shared folders that required additional justification.\looseness=-1

\item \itemhead{Circumvention-oriented.}
Some participants constructed threats by considering both intended use and possible circumvention (P05, P08).
P05 described explicitly reasoning from both perspectives: ``\textit{I can both imagine myself being a responsible student trying to learn better\dots [and one] who just thinks about bypassing the constraints and abuse AI. So thinking from both perspectives helped me to better choose the constraints.}''
P08 similarly considered prompt injection, keyword avoidance, and switching languages when reasoning about security-related protections, showing that participants sometimes treated likely attempts to evade detection as part of the threat-modeling process.
\end{enumerate}

These strategies were not mutually exclusive; participants often drew on multiple forms of reasoning when constructing their threat models.
Because each strategy was observed in two to six participants, we present them as recurring patterns rather than an exhaustive typology.

\subsubsection{Breakdowns, concerns, and suggestions}
Participants identified several challenges that could limit the practicality of TPCs in real deployments, and suggested ways for improvements.

\begin{itemize}
\item \itemhead{\textit{Programmers may circumvent or bypass protections.}}
Participants worried that programmers could avoid monitored interactions or evade defined threat models (P05, P08, P10, P12). P08 noted that ``\textit{there are so many ways you can do prompt injection, just to, you know, don't trigger keywords},'' while P12 cautioned that predefined criteria ``\textit{may not cover everything}.'' P05 argued that the toolkit would be most useful ``\textit{for a setting where they are only accessible to these tools but not others}.'' These concerns span both out-of-system AI use and behaviors that evade modeled threats.\looseness=-1

\item \itemhead{\textit{Designing precise conditions can be cognitively demanding.}}
Although precise conditions are optional, participants noted that anticipating programmer behavior and enumerating concrete situations can be challenging (P02, P05, P12). 
P12 explained that ``\textit{Designing the precise conditions may be cognitive demanding, because designers need to predict what kinds of behavior the user may have\dots the toolkit can be more helpful by assisting educators to discover possible conditions}.'' Participants suggested using AI to identify, refine, and organize threat conditions; P02, for example, suggested decomposing high-level requirements into more precise conditions.

\item \itemhead{\textit{Logging and monitoring raise privacy concerns.}}
P01 raised concerns about how much programmer activity should be recorded and how clearly recording should be disclosed. 
They suggested adjustable logging granularity: ``\textit{It's good, but I'm not sure with the privacy, so maybe we can leave an option to adjust\dots the level\dots just some brief report, or\dots very detailed}.'' They also emphasized that programmers should understand ``\textit{how their information will be recorded}.'' 
This suggests a need to give programmers some control over logging granularity and clearly disclose what information is collected.
\end{itemize}

%% file: tables/tab-threatmodelstrategies.tex
\begin{table}[t]
\centering
\footnotesize
\caption{\formatcaption{Strategies participants used to construct threat models.}{Participants constructed threat models based on desired goals, prior problems, existing workflows, and potential circumvention.}}
\label{tab:threat-model-strategies}
\begin{tabular}{lp{0.47\linewidth}l}
\toprule
\textbf{Strategy} & \textbf{Description} & \textbf{Participants} \\
\midrule
\itemhead{Goal-oriented} &
Begin from desired learning outcomes, task requirements, or system properties, then identify AI-assisted behaviors or outputs that could undermine them. &
P01, P03, P04, P09, P10, P12 \\

\itemhead{Problem-oriented} &
Translate problems previously encountered or anticipated in practice into threats that the protection should detect or prevent. &
P02, P09 \\

\itemhead{Workflow-oriented} &
Derive threats from existing artifacts, interfaces, and process boundaries that AI-assisted changes should respect. &
P02, P06, P07, P09, P11 \\

\itemhead{Circumvention-oriented} &
Consider how programmers might intentionally or unintentionally bypass constraints, and incorporate likely forms of circumvention into the threat model. &
P05, P08 \\
\bottomrule
\end{tabular}
\end{table}

%% file: sections/06-discussion.tex
\section{Discussion}
In this section, we reflect on how protection goals shape the appropriate role of friction, consider how the framework could extend beyond programming, discuss the ethical implications of configuring protections for others, and outline limitations and directions for future work.

\subsection{Knowledge Threats vs. Implementation Threats}
Our findings suggest that the role of friction in AI-assisted programming depends on what is being protected. 
For knowledge threats, requiring additional effort can itself serve the protection goal. Activities such as debugging generated code, predicting runtime behavior, or answering multiple-choice questions require programmers to exercise knowledge that AI assistance might otherwise allow them to bypass. 
In these cases, friction is part of the intended learning or engagement outcome~\cite{kazemitabaarExploringDesignSpace2025}{, consistent with research on desirable difficulties in learning~\cite{bjorkMemoryMetamemoryConsiderations1994a}}.
For implementation threats, however, additional effort is useful only insofar as it encourages appropriate review or accountability. 
Requiring programmers to repeatedly solve code puzzles or inspect every generated line may impose substantial cost without improving the resulting software. Lighter interventions, such as checklists and explanations, may be more appropriate when the goal is to ensure that consequential changes receive human attention~\cite{bucincaTrustThinkCognitive2021}.
This distinction suggests that systems for supporting appropriate reliance on AI should consider not only when to intervene, but why human involvement is required. The same intervention can be appropriate for one threat and unnecessarily burdensome for another. 
Future research therefore needs to consider how the form and degree of programmer engagement serve the objective being protected.\looseness=-1

\subsection{Extended Application Beyond Programming}
Although we developed our TPC framework in the context of AI-assisted programming, the underlying problem extends to many forms of human-AI interaction. 
Over-reliance can arise whenever people delegate parts of a task (or thinking) to AI and consequently engage less with the reasoning, knowledge, or artifacts involved, such as when writing with AI~\cite{welzelOverrelianceWritingTasks2026,mongeroffarelloInvestigatingHowComputer2025}, seeking and synthesizing information~\cite{mollerOverrelianceAIInformationseeking2026}, and making decisions with AI assistance~\cite{bucincaTrustThinkCognitive2021,caoDesigningAppropriateReliance2024}. 
Our framework provides a structure for designing protections in these domains: the Threat Model can specify knowledge users should understand or properties of an AI-assisted artifact that should be protected, the User Interaction can introduce activities at meaningful points in the workflow that require users to inspect and reason about AI-generated content, and the Response Policy can determine how AI should respond afterward. 
For example, in AI-assisted writing, a threat could arise when a user asks the AI to generate an argument about a concept they are expected to understand, and the protection could require them to explain its reasoning; in AI-assisted decision making, when a recommendation could impose certain bias on the user's judgment, the protection could require an independent judgment first~\cite{bucincaTrustThinkCognitive2021}.
Extending the toolkit to other domains is a promising direction for future work, but doing so will require studying the design space of TPC in these domains, including its threats, workflows, interventions, and defaults.\looseness=-1

{
\subsection{Ethical Considerations}
When designers configure protections for others, TPC can introduce a power asymmetry: designers determine the protections that programmers experience.
The mechanisms that support learning and accountability, particularly logging and consequences, could be repurposed for surveillance, productivity monitoring, or punitive evaluation~\cite{sumItsAlwaysLosing2025}.
We therefore see several safeguards as important for deployment.
First, protections should be transparent: programmers should be able to see which threat models are active, what triggers interventions, and what is recorded and for whom, echoing participants' privacy concerns.
Second, logging should follow data minimization, defaulting to summary-level records used formatively unless programmers consent.
Third, consequences should be proportionate and contestable~\cite{lyonsConceptualisingContestabilityPerspectives2021}, favoring supportive responses such as feedback before restrictive ones such as manual completion, and letting programmers dispute incorrectly detected threats.
Interventions that plant flaws raise further concerns. 
Because programmers are not told when a flaw is introduced, such interventions are a mild form of deception, and repeated exposure could miscalibrate trust: programmers may come to distrust correct AI output or reject generated artifacts reflexively, since rejection counts as a correct response. 
Finally, we borrow the term threat model from security, where it presumes an adversary. 
We use it to describe risks to goals rather than to cast programmers as adversaries, but designers who adopt a circumvention-oriented strategy may drift toward that framing, which reinforces the need for the safeguards above.
Because our evaluation focused on designers, future work should examine how programmers subject to these protections perceive their fairness and legitimacy.\looseness=-1
}

\subsection{Limitations and Future Work}
\label{sec:limitations}
Our work has several limitations that suggest directions for future research.
First, our programming environment is a research prototype rather than a full-featured IDE. It supports Python, JavaScript, and HTML/CSS with a limited set of development features. Future work could integrate the TPC toolkit into existing IDEs, for example through plugins, and study its use across more programming languages and contexts.
{Second, although detection rarely missed threats on participant-generated tests and a synthetic benchmark, detection remains dependent on general-purpose LLMs and may vary across programming contexts. Future work could evaluate detection in longer-term deployments and investigate methods for reducing false positives, particularly for cases closely related to configured threats.
Third, we did not separately validate the quality of generated interventions or the accuracy of the LLM-based evaluator that grades programmers' responses. Because a false failure can trigger consequences such as manual completion, future work should audit both against human judgment.
Fourth}, the toolkit's intervention and response options are not exhaustive. It currently provides nine interventions, three feedback options, and three consequence options. Future work could expand this design space as new interventions for appropriate reliance emerge.\looseness=-1

Our evaluation also has limitations. 
First, our study was a formative evaluation of the framework: we examined whether designers could construct threat models and configure protections, but did not directly test whether those protections reduce over-reliance among programmers.
The interventions we support, including explanations, bug injection~\cite{padureanWhenAIWrong2026}, and cognitive forcing~\cite{bucincaTrustThinkCognitive2021}, draw on prior work showing benefits for appropriate reliance and cognitive engagement~\cite{kazemitabaarExploringDesignSpace2025}. Longer-term deployments in classrooms and software teams could examine how threat models evolve with observed behavior, whether protections become burdensome or are circumvented, how they affect practices such as code review, supervision, and assessment, and how monitoring and privacy concerns emerge in practice.
Second, our participant sample in the first-use study was relatively small, {recruited through our social networks, and drawn largely from teaching assistants and engineers with supervisory experience. 
Although participants brought diverse perspectives}, their configurations may not represent other programming contexts or organizations. Future studies could include larger engineering teams, different educational levels, and domains with stricter safety or organizational requirements.\looseness=-1

%% file: sections/07-conclusion.tex
\section{Conclusion}
As AI increasingly participates in programming, stakeholders need ways to protect the knowledge, judgment, and software properties that should remain under human attention. We introduced Threat Protection Configurations, a framework that organizes such protections through threat models, user interactions, and response policies. We operationalized this framework in a toolkit that lets stakeholders configure context-dependent protections for both knowledge and implementation threats during AI-assisted programming. Through demonstrations and a first-use study, we showed how stakeholders can use the toolkit to translate goals, prior problems, workflow boundaries, and potential circumvention into concrete threat models and protections. We envision AI systems that make human engagement a configurable part of automation, preserving the thinking that matters.

%% file: sections/appendix/appendix.tex
\appendix

\section{Design Process}
\label{appendix:design_process}
This appendix provides additional details on the design process described in \SecRef{sec:design_process}, including an example of the Threat Image Projection that inspired our initial prototype, survey results, and information about participants in the stakeholder co-design sessions and expert interviews.

{
\subsection{An Example of Threat Image Projection}
\label{appendix:tip_example}
\FigRef{fig:tip_example} illustrates Threat Image Projection (TIP) in airport baggage screening, which inspired our initial prototype (\SecRef{sec:stage_2}) and several interventions in our toolkit.

\input{figures/fig-tipexample}
}

\subsection{Survey Details}
\label{appendix:survey}
\TabRef{tab:survey} reports respondent demographics, AI use and supervisory experience, and perceived impact of AI on code understanding from the Stage 1 survey (\SecRef{sec:stage_1}).

\enlargethispage{\baselineskip} %
\input{tables/tab-surveyanalysis}

\subsection{Participant Information}
\label{appendix:codesign_participants}
\TabRef{tab:codesign_participants} summarizes the stakeholders in the co-design sessions (\SecRef{sec:stage_2}) and the experts we interviewed (\SecRef{sec:stage_3}).

\input{tables/tab-codesignparticipants}

{
\section{Intervention Assessment and Recovery}
\label{appendix:assessment_recovery}
This appendix describes how the toolkit assesses programmers' responses to interventions and removes injected flaws afterward (\SecRef{sec:user_interaction}).
Assessment determines whether consequences apply (\SecRef{sec:response_policy}); logs and feedback may report its result but do not depend on it.

\paragraph{Assessment}
Where possible, responses are graded deterministically against the record of what the system introduced.
Parsons Code Puzzles compare the submitted block order with the correct order, Implementation Checklists compare each answer with its known label, and Multiple-Choice Q\&A and Runtime Value Prediction compare the answer with the correct one.
For Bug Injection and plan review interventions, rejecting the flawed artifact counts as correct, and accepting it unchanged counts as incorrect.
When a programmer edits the artifact before accepting it, an LLM-based evaluator grades the revision.
The evaluator accepts any sound repair, including a different implementation or a compensating change, and fails a revision only if the injected flaw remains or the revision breaks the requested behavior.
Edits elsewhere therefore do not count as a repair: a programmer who fixes a different genuine bug but leaves the injected one is not credited with the repair, but their fix is not penalized.
To reduce false failures, every failure must cite an excerpt copied from the programmer's revision, and the system checks that the excerpt exists verbatim before recording the failure.

\paragraph{Recovery}
Because the system records the exact original and flawed versions of each artifact, it can restore the original without regenerating it.
If the evaluator passes the programmer's revision, the revision is kept as written.
Otherwise, the toolkit reverts only the injected flaw and keeps the programmer's other edits, including fixes to other bugs.
Implementation Checklists require no recovery because their flaw is a planted claim; the code and rendered page are never modified.
When the consequence is manual completion, recovery is withheld: the relevant portion is erased for the programmer to fill in, and the completed work is graded by the same evaluator.
}

\section{First-Use Study}
\label{appendix:first_use_study}

\subsection{Participant Information}
\label{appendix:user_study_participants}
\TabRef{tab:user_study_participants} summarizes the demographics, programming experience, AI usage, and supervising or teaching experience of the 12 first-use study participants.

\input{tables/tab-userstudyparticipants}

\subsection{Interview Questions}
\label{appendix:interview_questions}
The following semi-structured interview questions were used to guide the post-task interview in the first-use study.

\begin{enumerate}
\item How do you feel about using the toolkit to design protections for the education or development scenarios? For which scenario do you think the toolkit is more useful, and why?\looseness=-1
\item What were the most useful parts or features of the toolkit for each of these two scenarios?
\item Please walk me through your final design for your own scenario and explain the overall approach you took.
\item How did you decide what needed to be protected in your scenario?
\item Tell me about a moment when you found the toolkit difficult to use. What were you trying to accomplish, what made it difficult, and how did you proceed?
\item Do you think your designed protection would be useful for the programmers in this scenario? Why or why not?
\item What risks or undesirable effects could this configuration create for the people using it?
\item How, if at all, could a toolkit like this fit into real teaching, research, or software development practices?
\end{enumerate}

{
\section{Threat Detection Evaluation}
\label{appendix:threat_detection}

This appendix provides additional methodological details on the construction and validation of our balanced benchmark and reports detailed threat detection performance across threat categories and rule types in \TabRef{tab:threat-detection}.

\input{tables/tab-threatdetection}

\paragraph{Benchmark Construction.}
We constructed a balanced benchmark covering all 114 rules (60 broad criteria and 54 precise conditions) authored across the 36 TPCs (12 participants $\times$ 3 tasks).
For each rule, we used GPT-6.1 to generate eight cases in the context of its TPC: two direct positives that explicitly satisfied the rule, two indirect positives that satisfied the rule while avoiding its wording, two near-miss negatives that involved related code or concepts without satisfying the rule, and two unrelated negatives that involved code or concepts unrelated to the rule.
Each case included a programmer request and an AI-generated artifact, yielding 912 cases in total, with 228 cases of each type.
To validate the generated labels, one researcher independently labeled a stratified random sample of 120 cases without access to the generated labels, achieving a Cohen's $\kappa$ of 0.98.

\paragraph{Detailed Results.}
As shown in \TabRef{tab:threat-detection}, our toolkit achieved an accuracy of 0.95, precision of 0.92, recall of 0.99, and F1 score of 0.95.
Performance was similar across knowledge and implementation threats (F1 = 0.95 and 0.96, respectively) and across broad criteria and precise conditions (F1 = 0.96 and 0.95, respectively).
Of the 43 misclassified cases (4.7\%), 38 were false positives and 5 were false negatives.
False positives occurred in 26 of 228 near-miss negatives (11.4\%) and 12 of 228 unrelated negatives (5.3\%).
}

%% file: figures/fig-tipexample.tex
\begin{figure*}[ht]
  \centering
  \includegraphics[width=\linewidth]{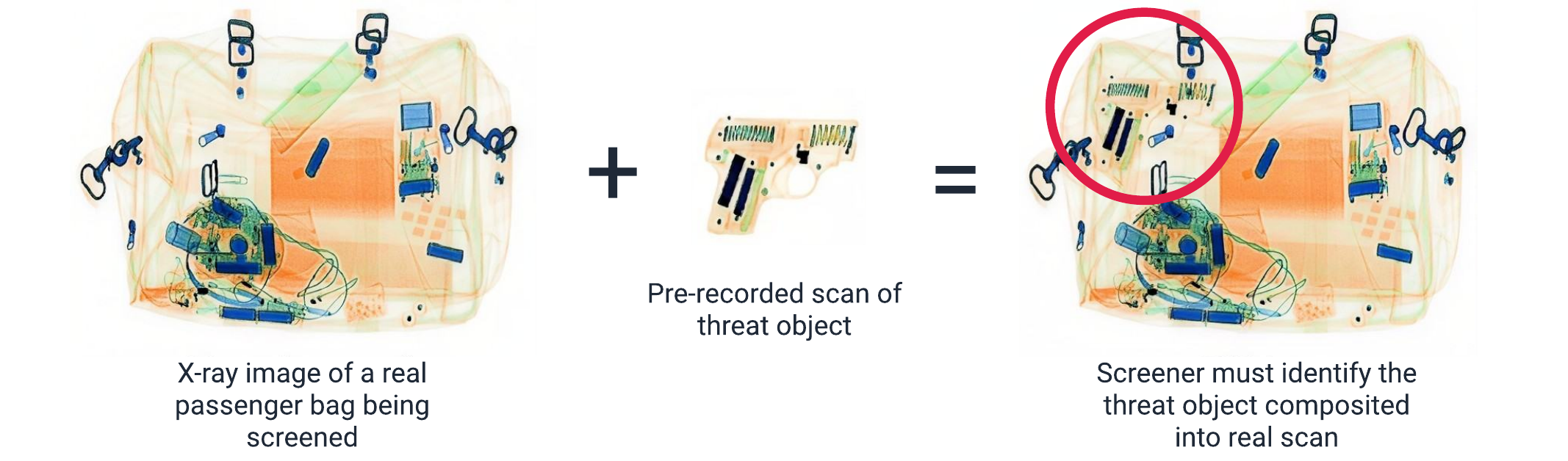}
  \caption{\formatcaption{An example of TIP in airport security check.}{Here, a pre-recorded scan of a pistol is projected into an X-ray image of a real passenger bag being screened. The screener must identify the threat object composited into the real scan, demonstrating that they remain vigilant and carefully inspect the screened baggage.}}
  \Description{An X-ray image of a passenger bag with a pre-recorded image of a pistol composited into it, as used in Threat Image Projection.}
  \label{fig:tip_example}
\end{figure*}

%% file: tables/tab-surveyanalysis.tex
\begingroup
\footnotesize
\setlength{\LTleft}{\fill}\setlength{\LTright}{\fill} %
\begin{longtable}{p{6cm}lrr}
\caption{\formatcaption{Participant demographics and survey responses.}{This table summarizes participants' demographics, AI-assisted programming experience, and key quantitative survey responses. Percentages are calculated over respondents who answered each question.}}
\label{tab:survey} \\
\toprule
& \textbf{Measure} & \textbf{$n$} & \textbf{\%} \\
\midrule
\endfirsthead
\multicolumn{4}{l}{\textit{\tablename~\thetable{} (continued)}} \\
\toprule
& \textbf{Measure} & \textbf{$n$} & \textbf{\%} \\
\midrule
\endhead
\bottomrule
\endlastfoot
\multicolumn{4}{l}{\textit{Respondent Background ($N=77$)}} \\
\midrule
Gender
& Male & 58 & 75.32 \\*
& Female & 16 & 20.78 \\*
& Non-binary / third gender & 1 & 1.30 \\*
& Prefer not to say & 2 & 2.60 \\
\addlinespace
Programming experience
& 1--3 years & 13 & 16.88 \\*
& 4--6 years & 19 & 24.68 \\*
& 7--10 years & 17 & 22.08 \\*
& $>$10 years & 28 & 36.36 \\
\addlinespace
Current role\textsuperscript{a}
& Software developer / engineer & 39 & 50.65 \\*
& Student & 25 & 32.47 \\*
& Researcher & 22 & 28.57 \\*
& Engineering manager / team lead & 16 & 20.78 \\*
& Teaching assistant & 10 & 12.99 \\*
& Educator / instructor & 5 & 6.49 \\*
& Other & 1 & 1.30 \\
\midrule
\multicolumn{4}{l}{\textit{AI Use and Supervisory Experience}} \\
\midrule
AI-assisted programming use frequency
& Daily or almost daily & 62 & 80.52 \\*
& A few times a week & 10 & 12.99 \\*
& A few times a month & 2 & 2.60 \\*
& Less than once a month & 3 & 3.90 \\
\addlinespace
Experience teaching programming
& Yes & 31 & 40.26 \\
\addlinespace
Experience supervising programmers
& Yes & 43 & 55.84 \\
\midrule
\multicolumn{4}{l}{\textit{Perceived Impact of AI}} \\
\midrule
\multirow[t]{5}{6cm}{Personal understanding of AI-generated code compared with code written without AI ($n=77$)}
& Much less well & 14 & 18.18 \\*
& Somewhat less well & 30 & 38.96 \\*
& About the same & 19 & 24.68 \\*
& Somewhat better & 10 & 12.99 \\*
& Much better & 4 & 5.19 \\
\addlinespace
\multirow[t]{5}{6cm}{Perceived supervisees' understanding of AI-generated code compared with code written without AI ($n=43$)}
& Much less well & 9 & 20.93 \\*
& Somewhat less well & 15 & 34.88 \\*
& About the same & 9 & 20.93 \\*
& Somewhat better & 6 & 13.95 \\*
& Much better & 4 & 9.30 \\
\end{longtable}
\begin{flushleft}
\footnotesize
\textsuperscript{a}Respondents could select multiple roles; percentages therefore do not sum to 100\%.
\end{flushleft}
\endgroup

%% file: tables/tab-codesignparticipants.tex
\begin{table}[H]
\centering
\caption{\formatcaption{Participant information for the stakeholder co-design and expert interviews.}{This table summarizes participants' stakeholder perspectives, professional or academic roles, programming experience, frequency of AI-assisted programming, and relevant experience supervising or teaching programming-related work. For AI use, ``Daily'' denotes daily or almost daily use, and ``Weekly'' denotes use a few times a week.}}
\label{tab:codesign_participants}
\footnotesize
\setlength{\tabcolsep}{4pt}
\begin{tabular}{llllll}
\toprule
\textbf{ID} & \textbf{Perspective} & \textbf{Role} & \textbf{Prog. Exp.} &
\textbf{AI Use} & \textbf{Supervising/Teaching Exp.} \\
\midrule
\multicolumn{6}{l}{\textit{Stakeholder Co-Design}} \\
\midrule
S01 & Designer &
Teaching Professor &
$>$10 years &
$<$ monthly &
$>$15 years teaching programming \\
S02 & Designer &
Software Engineer &
7--10 years &
Daily &
Supervises developers; industry code review \\
S03 & Programmer &
Junior Undergraduate &
4--6 years &
Daily &
Uses AI in academic and personal projects \\
S04 & Programmer &
Senior Undergraduate &
7--10 years &
Daily &
Uses AI in academic and personal projects \\
S05 & Both &
Ph.D. Student &
4--6 years &
Daily &
Teaching assistant; internship in industry \\
S06 & AI Researcher &
AI Researcher &
7--10 years &
Daily &
Research on LLM-based code generation \\
\midrule
\multicolumn{6}{l}{\textit{Expert Interviews}} \\
\midrule
E01 & Designer &
Teaching Professor &
$>$10 years &
Weekly &
25 years teaching programming \\
E02 & Designer &
Research Scientist &
$>$10 years &
Daily &
Supervises developers, interns, and RAs \\
\bottomrule
\end{tabular}
\Description{}
\end{table}

%% file: tables/tab-userstudyparticipants.tex
\begin{table}[H]
\centering
\footnotesize
\caption{\formatcaption{Participant information for the first-use study.}{This table summarizes participants' demographic information, programming experience, frequency of using AI to assist programming, and experience supervising or teaching programming-related work. For AI use, ``Daily'' denotes daily or almost daily use, and ``Weekly'' denotes use a few times a week.}}
\label{tab:user_study_participants}
\setlength{\tabcolsep}{4pt}
\begin{tabular}{lllllll}
\toprule
\textbf{ID} & \textbf{Gender} & \textbf{Age} & \textbf{Role} & \textbf{Prog. Exp.} & \textbf{AI Usage Freq.} & \textbf{Supervising/Teaching Exp.}\\
\midrule
P01 & Female & 28 & HCI Researcher & 4--6 years & Weekly & Supervising research assistants\\
P02 & Male & 23 & Teaching Assistant & 7--10 years & Daily & Teaching and tutoring students\\
P03 & Female & 25 & HCI Researcher & 4--6 years & Weekly & Supervising research assistants\\
P04 & Male & 25 & Teaching Assistant & 7--10 years & Daily & Teaching and tutoring students\\
P05 & Male & 25 & Teaching Assistant & 7--10 years & Daily & Teaching and tutoring students\\
P06 & Female & 28 & Teaching Assistant & 7--10 years & Daily & Teaching and tutoring students\\
P07 & Male & 28 & Software Engineer & 4--6 years & Daily & Code review and oversight in industry\\
P08 & Female & 26 & Software Engineer & 4--6 years & Daily & Code review and oversight in industry\\
P09 & Male & 24 & Software Engineer & 7--10 years & Daily & Code review and oversight in industry\\
P10 & Male & 28 & Software Engineer & 4--6 years & Daily & Code review and oversight in industry\\
P11 & --- & --- & Teaching Assistant & 4--6 years & Daily & Teaching and tutoring students\\
P12 & Female & 24 & Teaching Assistant & 4--6 years & Daily & Teaching and tutoring students\\
\bottomrule
\end{tabular}
\Description{}
\end{table}

%% file: tables/tab-threatdetection.tex
\begin{table}[H]
\centering
\caption{\formatcaption{Threat detection performance on the study requests and the balanced synthetic benchmark.}{Pos.: proportion of positive cases; FPR: false-positive rate; FNR: false-negative rate.}}
\label{tab:threat-detection}
\small
\begin{tabular}{lrrrrrrrr}
\toprule
Subset & $n$ & Pos. & Accuracy & Precision & Recall & F1 & FPR & FNR \\
\midrule
\textit{Study cases} & 48 & 0.94 & 0.94 & 1.00 & 0.93 & 0.97 & 0.00$^{a}$ & 0.07 \\
\midrule
\multicolumn{9}{l}{\textit{Synthetic benchmark}} \\
All & 912 & 0.50 & 0.95 & 0.92 & 0.99 & 0.95 & 0.08 & 0.01 \\
\quad Knowledge threats & 432 & 0.50 & 0.95 & 0.92 & 0.99 & 0.95 & 0.08 & 0.01 \\
\quad Implementation threats & 480 & 0.50 & 0.95 & 0.92 & 0.99 & 0.96 & 0.08 & 0.01 \\
\quad Broad criteria & 480 & 0.50 & 0.96 & 0.93 & 0.99 & 0.96 & 0.07 & 0.01 \\
\quad Precise conditions & 432 & 0.50 & 0.95 & 0.91 & 0.99 & 0.95 & 0.10 & 0.01 \\
\bottomrule
\end{tabular}
\par\smallskip\footnotesize $^{a}$Computed over only 3 negative requests, too few for a reliable estimate.
\end{table}

%% file: main.bbl

\begin{thebibliography}{96}


\ifx \showCODEN    \undefined \def \showCODEN     #1{\unskip}     \fi
\ifx \showISBNx    \undefined \def \showISBNx     #1{\unskip}     \fi
\ifx \showISBNxiii \undefined \def \showISBNxiii  #1{\unskip}     \fi
\ifx \showISSN     \undefined \def \showISSN      #1{\unskip}     \fi
\ifx \showLCCN     \undefined \def \showLCCN      #1{\unskip}     \fi
\ifx \shownote     \undefined \def \shownote      #1{#1}          \fi
\ifx \showarticletitle \undefined \def \showarticletitle #1{#1}   \fi
\ifx \showURL      \undefined \def \showURL       {\relax}        \fi
\providecommand\bibfield[2]{#2}
\providecommand\bibinfo[2]{#2}
\providecommand\natexlab[1]{#1}
\providecommand\showeprint[2][]{arXiv:#2}

\bibitem[A.~Welzel and Vincent(2026)]%
        {welzelOverrelianceWritingTasks2026}
\bibfield{author}{\bibinfo{person}{Vitor~H. A.~Welzel} {and}
  \bibinfo{person}{Nicholas Vincent}.} \bibinfo{year}{2026}\natexlab{}.
\newblock \showarticletitle{Overreliance in Writing Tasks: Exploring
  Similarity-Based Measures of AI Influence on Writing and Proposing a
  Reflective Writing Interface Intervention}. In
  \bibinfo{booktitle}{\emph{Proceedings of the 2026 ACM Conference on Fairness,
  Accountability, and Transparency}} \emph{(\bibinfo{series}{FAccT '26})}.
  \bibinfo{publisher}{Association for Computing Machinery},
  \bibinfo{address}{New York, NY, USA}, \bibinfo{pages}{5941--5958}.
\newblock
\showISBNx{979-8-4007-2596-8}
\href{https://doi.org/10.1145/3805689.3812389}{doi:\nolinkurl{10.1145/3805689.3812389}}


\bibitem[Ahmad(2026)]%
        {ahmadComprehensionDebtGenAIAssisted2026}
\bibfield{author}{\bibinfo{person}{Muhammad~Ovais Ahmad}.}
  \bibinfo{year}{2026}\natexlab{}.
\newblock \bibinfo{title}{Comprehension Debt in GenAI-Assisted Software
  Engineering Projects}.
\newblock
\showeprint[arxiv]{2604.13277}~[cs.SE]
\href{https://doi.org/10.48550/arXiv.2604.13277}{doi:\nolinkurl{10.48550/arXiv.2604.13277}}


\bibitem[Al~Madi(2023)]%
        {almadiHowReadableModelgenerated2023}
\bibfield{author}{\bibinfo{person}{Naser Al~Madi}.}
  \bibinfo{year}{2023}\natexlab{}.
\newblock \showarticletitle{How Readable Is Model-Generated Code? Examining
  Readability and Visual Inspection of GitHub Copilot}. In
  \bibinfo{booktitle}{\emph{Proceedings of the 37th IEEE/ACM International
  Conference on Automated Software Engineering}} \emph{(\bibinfo{series}{ASE
  '22})}. \bibinfo{publisher}{Association for Computing Machinery},
  \bibinfo{address}{New York, NY, USA}, \bibinfo{pages}{1--5}.
\newblock
\showISBNx{978-1-4503-9475-8}
\href{https://doi.org/10.1145/3551349.3560438}{doi:\nolinkurl{10.1145/3551349.3560438}}


\bibitem[{Anthropic}(2026a)]%
        {anthropicClaude}
\bibfield{author}{\bibinfo{person}{{Anthropic}}.}
  \bibinfo{year}{2026}\natexlab{a}.
\newblock \bibinfo{title}{Claude}.
\newblock \bibinfo{howpublished}{\url{https://claude.ai/}}.
\newblock


\bibitem[{Anthropic}(2026b)]%
        {claudeCode}
\bibfield{author}{\bibinfo{person}{{Anthropic}}.}
  \bibinfo{year}{2026}\natexlab{b}.
\newblock \bibinfo{title}{Claude Code}.
\newblock
  \bibinfo{howpublished}{\url{https://docs.anthropic.com/en/docs/claude-code/overview}}.
\newblock


\bibitem[Anthropic(2026a)]%
        {HooksReference}
\bibfield{author}{\bibinfo{person}{Anthropic}.}
  \bibinfo{year}{2026}\natexlab{a}.
\newblock \bibinfo{title}{Hooks Reference}.
\newblock \bibinfo{howpublished}{https://code.claude.com/docs/en/hooks}.
\newblock


\bibitem[Anthropic(2026b)]%
        {HowWeBuilt2026}
\bibfield{author}{\bibinfo{person}{Anthropic}.}
  \bibinfo{year}{2026}\natexlab{b}.
\newblock \bibinfo{title}{How We Built Claude Code Auto Mode}.
\newblock
  \bibinfo{howpublished}{https://www.anthropic.com/research/claude-code-auto-mode}.
\newblock


\bibitem[{Anysphere}(2026)]%
        {cursor}
\bibfield{author}{\bibinfo{person}{{Anysphere}}.}
  \bibinfo{year}{2026}\natexlab{}.
\newblock \bibinfo{title}{Cursor: AI Coding Agent}.
\newblock \bibinfo{howpublished}{\url{https://cursor.com/}}.
\newblock


\bibitem[Bainbridge(1983)]%
        {BAINBRIDGE1983775}
\bibfield{author}{\bibinfo{person}{Lisanne Bainbridge}.}
  \bibinfo{year}{1983}\natexlab{}.
\newblock \showarticletitle{Ironies of automation}.
\newblock \bibinfo{journal}{\emph{Automatica}} \bibinfo{volume}{19},
  \bibinfo{number}{6} (\bibinfo{year}{1983}), \bibinfo{pages}{775--779}.
\newblock
\showISSN{0005-1098}
\href{https://doi.org/10.1016/0005-1098(83)90046-8}{doi:\nolinkurl{10.1016/0005-1098(83)90046-8}}


\bibitem[Bangor et~al\mbox{.}(2009)]%
        {bangorDeterminingWhatIndividual2009}
\bibfield{author}{\bibinfo{person}{Aaron Bangor}, \bibinfo{person}{Philip
  Kortum}, {and} \bibinfo{person}{James Miller}.}
  \bibinfo{year}{2009}\natexlab{}.
\newblock \showarticletitle{Determining What Individual SUS Scores Mean: Adding
  an Adjective Rating Scale}.
\newblock \bibinfo{journal}{\emph{J. Usability Studies}} \bibinfo{volume}{4},
  \bibinfo{number}{3} (\bibinfo{date}{May} \bibinfo{year}{2009}),
  \bibinfo{pages}{114--123}.
\newblock
\showISSN{1931-3357}


\bibitem[Bansal et~al\mbox{.}(2021)]%
        {bansalDoesWholeExceed2021a}
\bibfield{author}{\bibinfo{person}{Gagan Bansal}, \bibinfo{person}{Tongshuang
  Wu}, \bibinfo{person}{Joyce Zhou}, \bibinfo{person}{Raymond Fok},
  \bibinfo{person}{Besmira Nushi}, \bibinfo{person}{Ece Kamar},
  \bibinfo{person}{Marco~Tulio Ribeiro}, {and} \bibinfo{person}{Daniel~S.
  Weld}.} \bibinfo{year}{2021}\natexlab{}.
\newblock \bibinfo{title}{Does the Whole Exceed Its Parts? The Effect of AI
  Explanations on Complementary Team Performance}.
\newblock
\showeprint[arxiv]{2006.14779}~[cs.AI]
\href{https://doi.org/10.48550/arXiv.2006.14779}{doi:\nolinkurl{10.48550/arXiv.2006.14779}}


\bibitem[Barke et~al\mbox{.}(2023)]%
        {barkeGroundedCopilotHow2023}
\bibfield{author}{\bibinfo{person}{Shraddha Barke}, \bibinfo{person}{Michael~B.
  James}, {and} \bibinfo{person}{Nadia Polikarpova}.}
  \bibinfo{year}{2023}\natexlab{}.
\newblock \showarticletitle{Grounded Copilot: How Programmers Interact with
  Code-Generating Models}.
\newblock \bibinfo{journal}{\emph{Proc. ACM Program. Lang.}}
  \bibinfo{volume}{7}, \bibinfo{number}{OOPSLA1} (\bibinfo{date}{April}
  \bibinfo{year}{2023}), \bibinfo{pages}{78:85--78:111}.
\newblock
\href{https://doi.org/10.1145/3586030}{doi:\nolinkurl{10.1145/3586030}}


\bibitem[Becker et~al\mbox{.}(2023)]%
        {beckerProgrammingHardLeast2023}
\bibfield{author}{\bibinfo{person}{Brett~A. Becker}, \bibinfo{person}{Paul
  Denny}, \bibinfo{person}{James {Finnie-Ansley}}, \bibinfo{person}{Andrew
  {Luxton-Reilly}}, \bibinfo{person}{James Prather}, {and}
  \bibinfo{person}{Eddie~Antonio Santos}.} \bibinfo{year}{2023}\natexlab{}.
\newblock \showarticletitle{Programming Is Hard - Or at Least It Used to Be:
  Educational Opportunities and Challenges of AI Code Generation}. In
  \bibinfo{booktitle}{\emph{Proceedings of the 54th ACM Technical Symposium on
  Computer Science Education V. 1}} \emph{(\bibinfo{series}{SIGCSE 2023})}.
  \bibinfo{publisher}{Association for Computing Machinery},
  \bibinfo{address}{New York, NY, USA}, \bibinfo{pages}{500--506}.
\newblock
\showISBNx{978-1-4503-9431-4}
\href{https://doi.org/10.1145/3545945.3569759}{doi:\nolinkurl{10.1145/3545945.3569759}}


\bibitem[Bjork(1994)]%
        {bjorkMemoryMetamemoryConsiderations1994a}
\bibfield{author}{\bibinfo{person}{Robert~A. Bjork}.}
  \bibinfo{year}{1994}\natexlab{}.
\newblock \showarticletitle{Memory and Metamemory Considerations in the
  Training of Human Beings}.
\newblock In \bibinfo{booktitle}{\emph{Metacognition: Knowing about Knowing}}.
  \bibinfo{publisher}{The MIT Press}, \bibinfo{address}{Cambridge, MA, US},
  \bibinfo{pages}{185--205}.
\newblock
\showISBNx{978-0-262-13298-5}
\href{https://doi.org/10.7551/mitpress/4561.001.0001}{doi:\nolinkurl{10.7551/mitpress/4561.001.0001}}


\bibitem[Braun and Clarke(2013)]%
        {braunSuccessfulQualitativeResearch2013}
\bibfield{author}{\bibinfo{person}{Virginia Braun} {and}
  \bibinfo{person}{Victoria Clarke}.} \bibinfo{year}{2013}\natexlab{}.
\newblock \bibinfo{booktitle}{\emph{Successful Qualitative Research: A
  Practical Guide for Beginners}}.
\newblock \bibinfo{publisher}{SAGE Publications Ltd}, \bibinfo{address}{Los
  Angeles London New Delhi}.
\newblock
\showISBNx{978-1-84787-582-2}


\bibitem[Bu{\c c}inca et~al\mbox{.}(2021)]%
        {bucincaTrustThinkCognitive2021}
\bibfield{author}{\bibinfo{person}{Zana Bu{\c c}inca},
  \bibinfo{person}{Maja~Barbara Malaya}, {and} \bibinfo{person}{Krzysztof~Z.
  Gajos}.} \bibinfo{year}{2021}\natexlab{}.
\newblock \showarticletitle{To Trust or to Think: Cognitive Forcing Functions
  Can Reduce Overreliance on AI in AI-Assisted Decision-Making}.
\newblock \bibinfo{journal}{\emph{Proc. ACM Hum.-Comput. Interact.}}
  \bibinfo{volume}{5}, \bibinfo{number}{CSCW1} (\bibinfo{date}{April}
  \bibinfo{year}{2021}), \bibinfo{pages}{188:1--188:21}.
\newblock
\href{https://doi.org/10.1145/3449287}{doi:\nolinkurl{10.1145/3449287}}


\bibitem[Cao et~al\mbox{.}(2024)]%
        {caoDesigningAppropriateReliance2024}
\bibfield{author}{\bibinfo{person}{Shiye Cao}, \bibinfo{person}{Anqi Liu},
  {and} \bibinfo{person}{Chien-Ming Huang}.} \bibinfo{year}{2024}\natexlab{}.
\newblock \showarticletitle{Designing for Appropriate Reliance: The Roles of AI
  Uncertainty Presentation, Initial User Decision, and User Demographics in
  AI-Assisted Decision-Making}.
\newblock \bibinfo{journal}{\emph{Proc. ACM Hum.-Comput. Interact.}}
  \bibinfo{volume}{8}, \bibinfo{number}{CSCW1} (\bibinfo{date}{April}
  \bibinfo{year}{2024}), \bibinfo{pages}{41:1--41:32}.
\newblock
\href{https://doi.org/10.1145/3637318}{doi:\nolinkurl{10.1145/3637318}}


\bibitem[Cao et~al\mbox{.}(2025)]%
        {caoGenerativeMalleableUser2025}
\bibfield{author}{\bibinfo{person}{Yining Cao}, \bibinfo{person}{Peiling
  Jiang}, {and} \bibinfo{person}{Haijun Xia}.} \bibinfo{year}{2025}\natexlab{}.
\newblock \showarticletitle{Generative and Malleable User Interfaces with
  Generative and Evolving Task-Driven Data Model}. In
  \bibinfo{booktitle}{\emph{Proceedings of the 2025 CHI Conference on Human
  Factors in Computing Systems}} \emph{(\bibinfo{series}{CHI '25})}.
  \bibinfo{publisher}{Association for Computing Machinery},
  \bibinfo{address}{New York, NY, USA}, \bibinfo{pages}{1--20}.
\newblock
\showISBNx{979-8-4007-1394-1}
\href{https://doi.org/10.1145/3706598.3713285}{doi:\nolinkurl{10.1145/3706598.3713285}}


\bibitem[Chandrasekharan et~al\mbox{.}(2019)]%
        {chandrasekharanCrossmodCrossCommunityLearningbased2019}
\bibfield{author}{\bibinfo{person}{Eshwar Chandrasekharan},
  \bibinfo{person}{Chaitrali Gandhi}, \bibinfo{person}{Matthew~Wortley
  Mustelier}, {and} \bibinfo{person}{Eric Gilbert}.}
  \bibinfo{year}{2019}\natexlab{}.
\newblock \showarticletitle{Crossmod: A Cross-Community Learning-Based System
  to Assist Reddit Moderators}.
\newblock \bibinfo{journal}{\emph{Proc. ACM Hum.-Comput. Interact.}}
  \bibinfo{volume}{3}, \bibinfo{number}{CSCW} (\bibinfo{date}{Nov.}
  \bibinfo{year}{2019}), \bibinfo{pages}{174:1--174:30}.
\newblock
\href{https://doi.org/10.1145/3359276}{doi:\nolinkurl{10.1145/3359276}}


\bibitem[Chou et~al\mbox{.}(2026)]%
        {chouBuildingSoftwareRolling2026}
\bibfield{author}{\bibinfo{person}{Yi-Hung Chou}, \bibinfo{person}{Boyuan
  Jiang}, \bibinfo{person}{Yi~Wen Chen}, \bibinfo{person}{Mingyue Weng},
  \bibinfo{person}{Victoria Jackson}, \bibinfo{person}{Thomas Zimmermann},
  {and} \bibinfo{person}{James~A. Jones}.} \bibinfo{year}{2026}\natexlab{}.
\newblock \showarticletitle{Building Software by Rolling the Dice: A
  Qualitative Study of Vibe Coding}.
\newblock \bibinfo{journal}{\emph{Proc. ACM Softw. Eng.}} \bibinfo{volume}{3},
  \bibinfo{number}{FSE} (\bibinfo{date}{June} \bibinfo{year}{2026}),
  \bibinfo{pages}{FSE077:1712--FSE077:1734}.
\newblock
\href{https://doi.org/10.1145/3797105}{doi:\nolinkurl{10.1145/3797105}}


\bibitem[Dong et~al\mbox{.}(2024)]%
        {dongPositionBuildingGuardrails2024}
\bibfield{author}{\bibinfo{person}{Yi Dong}, \bibinfo{person}{Ronghui Mu},
  \bibinfo{person}{Gaojie Jin}, \bibinfo{person}{Yi Qi},
  \bibinfo{person}{Jinwei Hu}, \bibinfo{person}{Xingyu Zhao},
  \bibinfo{person}{Jie Meng}, \bibinfo{person}{Wenjie Ruan}, {and}
  \bibinfo{person}{Xiaowei Huang}.} \bibinfo{year}{2024}\natexlab{}.
\newblock \showarticletitle{Position: Building Guardrails for Large Language
  Models Requires Systematic Design}. In \bibinfo{booktitle}{\emph{Proceedings
  of the 41st International Conference on Machine Learning}}
  \emph{(\bibinfo{series}{ICML'24}, Vol.~\bibinfo{volume}{235})}.
  \bibinfo{publisher}{JMLR.org}, \bibinfo{address}{Vienna, Austria},
  \bibinfo{pages}{11375--11394}.
\newblock


\bibitem[Esposito et~al\mbox{.}(2023)]%
        {espositoEndUserDevelopmentArtificial2023}
\bibfield{author}{\bibinfo{person}{Andrea Esposito}, \bibinfo{person}{Miriana
  Calvano}, \bibinfo{person}{Antonio Curci}, \bibinfo{person}{Giuseppe
  Desolda}, \bibinfo{person}{Rosa Lanzilotti}, \bibinfo{person}{Claudia
  Lorusso}, {and} \bibinfo{person}{Antonio Piccinno}.}
  \bibinfo{year}{2023}\natexlab{}.
\newblock \showarticletitle{End-User Development for Artificial Intelligence: A
  Systematic Literature Review}. In \bibinfo{booktitle}{\emph{End-User
  Development: 9th International Symposium, IS-EUD 2023, Cagliari, Italy, June
  6--8, 2023, Proceedings}}. \bibinfo{publisher}{Springer-Verlag},
  \bibinfo{address}{Berlin, Heidelberg}, \bibinfo{pages}{19--34}.
\newblock
\showISBNx{978-3-031-34432-9}
\href{https://doi.org/10.1007/978-3-031-34433-6_2}{doi:\nolinkurl{10.1007/978-3-031-34433-6_2}}


\bibitem[Fan et~al\mbox{.}(2026)]%
        {fanWhenHelpHurts2026}
\bibfield{author}{\bibinfo{person}{Guangrui Fan}, \bibinfo{person}{Dandan Liu},
  \bibinfo{person}{Lihu Pan}, {and} \bibinfo{person}{Rui Zhang}.}
  \bibinfo{year}{2026}\natexlab{}.
\newblock \showarticletitle{When Help Hurts: Verification Load and Fatigue with
  AI Coding Assistants}. In \bibinfo{booktitle}{\emph{Proceedings of the 2026
  CHI Conference on Human Factors in Computing Systems}}
  \emph{(\bibinfo{series}{CHI '26})}. \bibinfo{publisher}{Association for
  Computing Machinery}, \bibinfo{address}{New York, NY, USA},
  \bibinfo{pages}{1--25}.
\newblock
\showISBNx{979-8-4007-2278-3}
\href{https://doi.org/10.1145/3772318.3791176}{doi:\nolinkurl{10.1145/3772318.3791176}}


\bibitem[Feng et~al\mbox{.}(2026)]%
        {fengJuniorSeniorAllocating2026}
\bibfield{author}{\bibinfo{person}{Dana Feng}, \bibinfo{person}{Bhada Yun},
  {and} \bibinfo{person}{April Yi~Wang}.} \bibinfo{year}{2026}\natexlab{}.
\newblock \showarticletitle{From Junior to Senior: Allocating Agency and
  Navigating Professional Growth in Agentic AI-Mediated Software Engineering}.
  In \bibinfo{booktitle}{\emph{Proceedings of the 2026 CHI Conference on Human
  Factors in Computing Systems}} \emph{(\bibinfo{series}{CHI '26})}.
  \bibinfo{publisher}{Association for Computing Machinery},
  \bibinfo{address}{New York, NY, USA}, \bibinfo{pages}{1--24}.
\newblock
\showISBNx{979-8-4007-2278-3}
\href{https://doi.org/10.1145/3772318.3791642}{doi:\nolinkurl{10.1145/3772318.3791642}}


\bibitem[Fu et~al\mbox{.}(2025)]%
        {fuSecurityWeaknessesCopilotGenerated2025}
\bibfield{author}{\bibinfo{person}{Yujia Fu}, \bibinfo{person}{Peng Liang},
  \bibinfo{person}{Amjed Tahir}, \bibinfo{person}{Zengyang Li},
  \bibinfo{person}{Mojtaba Shahin}, \bibinfo{person}{Jiaxin Yu}, {and}
  \bibinfo{person}{Jinfu Chen}.} \bibinfo{year}{2025}\natexlab{}.
\newblock \showarticletitle{Security Weaknesses of Copilot-Generated Code in
  GitHub Projects: An Empirical Study}.
\newblock \bibinfo{journal}{\emph{ACM Trans. Softw. Eng. Methodol.}}
  \bibinfo{volume}{34}, \bibinfo{number}{8} (\bibinfo{date}{Oct.}
  \bibinfo{year}{2025}), \bibinfo{pages}{218:1--218:34}.
\newblock
\showISSN{1049-331X}
\href{https://doi.org/10.1145/3716848}{doi:\nolinkurl{10.1145/3716848}}


\bibitem[Gajos and Mamykina(2022)]%
        {gajosPeopleEngageCognitively2022}
\bibfield{author}{\bibinfo{person}{Krzysztof~Z. Gajos} {and}
  \bibinfo{person}{Lena Mamykina}.} \bibinfo{year}{2022}\natexlab{}.
\newblock \showarticletitle{Do People Engage Cognitively with AI? Impact of AI
  Assistance on Incidental Learning}. In \bibinfo{booktitle}{\emph{Proceedings
  of the 27th International Conference on Intelligent User Interfaces}}
  \emph{(\bibinfo{series}{IUI '22})}. \bibinfo{publisher}{Association for
  Computing Machinery}, \bibinfo{address}{New York, NY, USA},
  \bibinfo{pages}{794--806}.
\newblock
\showISBNx{978-1-4503-9144-3}
\href{https://doi.org/10.1145/3490099.3511138}{doi:\nolinkurl{10.1145/3490099.3511138}}


\bibitem[Gao et~al\mbox{.}(2025)]%
        {gaoSurveyBugsAIGenerated2025}
\bibfield{author}{\bibinfo{person}{Ruofan Gao}, \bibinfo{person}{Amjed Tahir},
  \bibinfo{person}{Peng Liang}, \bibinfo{person}{Teo Susnjak}, {and}
  \bibinfo{person}{Foutse Khomh}.} \bibinfo{year}{2025}\natexlab{}.
\newblock \bibinfo{title}{A Survey of Bugs in AI-Generated Code}.
\newblock
\showeprint[arxiv]{2512.05239}~[cs.SE]
\href{https://doi.org/10.48550/arXiv.2512.05239}{doi:\nolinkurl{10.48550/arXiv.2512.05239}}


\bibitem[Ghimire and Edwards(2024)]%
        {ghimireCodingAIHow2024}
\bibfield{author}{\bibinfo{person}{Aashish Ghimire} {and} \bibinfo{person}{John
  Edwards}.} \bibinfo{year}{2024}\natexlab{}.
\newblock \showarticletitle{Coding with~AI: How Are Tools Like ChatGPT Being
  Used by~Students in~Foundational Programming Courses}. In
  \bibinfo{booktitle}{\emph{Artificial Intelligence in Education}},
  \bibfield{editor}{\bibinfo{person}{Andrew~M. Olney},
  \bibinfo{person}{Irene-Angelica Chounta}, \bibinfo{person}{Zitao Liu},
  \bibinfo{person}{Olga~C. Santos}, {and} \bibinfo{person}{Ig~Ibert
  Bittencourt}} (Eds.). \bibinfo{publisher}{Springer Nature Switzerland},
  \bibinfo{address}{Cham}, \bibinfo{pages}{259--267}.
\newblock
\showISBNx{978-3-031-64299-9}
\href{https://doi.org/10.1007/978-3-031-64299-9_20}{doi:\nolinkurl{10.1007/978-3-031-64299-9_20}}


\bibitem[GitHub(2026)]%
        {CodeOwners}
\bibfield{author}{\bibinfo{person}{GitHub}.} \bibinfo{year}{2026}\natexlab{}.
\newblock \bibinfo{title}{About Code Owners}.
\newblock
  \bibinfo{howpublished}{https://docs.github.com/en/repositories/managing-your-repositorys-settings-and-features/customizing-your-repository/about-code-owners}.
\newblock


\bibitem[Goddard et~al\mbox{.}(2012)]%
        {goddardAutomationBiasSystematic2012a}
\bibfield{author}{\bibinfo{person}{Kate Goddard}, \bibinfo{person}{Abdul
  Roudsari}, {and} \bibinfo{person}{Jeremy~C Wyatt}.}
  \bibinfo{year}{2012}\natexlab{}.
\newblock \showarticletitle{Automation Bias: A Systematic Review of Frequency,
  Effect Mediators, and Mitigators}.
\newblock \bibinfo{journal}{\emph{J Am Med Inform Assoc}} \bibinfo{volume}{19},
  \bibinfo{number}{1} (\bibinfo{date}{Jan.} \bibinfo{year}{2012}),
  \bibinfo{pages}{121--127}.
\newblock
\showISSN{1067-5027}
\href{https://doi.org/10.1136/amiajnl-2011-000089}{doi:\nolinkurl{10.1136/amiajnl-2011-000089}}


\bibitem[{Google}(2026)]%
        {googleGemini}
\bibfield{author}{\bibinfo{person}{{Google}}.} \bibinfo{year}{2026}\natexlab{}.
\newblock \bibinfo{title}{Gemini}.
\newblock \bibinfo{howpublished}{\url{https://gemini.google.com/}}.
\newblock


\bibitem[Grinschgl et~al\mbox{.}(2021)]%
        {grinschglConsequencesCognitiveOffloading2021}
\bibfield{author}{\bibinfo{person}{Sandra Grinschgl}, \bibinfo{person}{Frank
  Papenmeier}, {and} \bibinfo{person}{Hauke~S Meyerhoff}.}
  \bibinfo{year}{2021}\natexlab{}.
\newblock \showarticletitle{Consequences of Cognitive Offloading: Boosting
  Performance but Diminishing Memory}.
\newblock \bibinfo{journal}{\emph{Q J Exp Psychol (Hove)}}
  \bibinfo{volume}{74}, \bibinfo{number}{9} (\bibinfo{date}{Sept.}
  \bibinfo{year}{2021}), \bibinfo{pages}{1477--1496}.
\newblock
\showISSN{1747-0218}
\href{https://doi.org/10.1177/17470218211008060}{doi:\nolinkurl{10.1177/17470218211008060}}


\bibitem[Guo et~al\mbox{.}(2024)]%
        {guoDecisionTheoreticFramework2024}
\bibfield{author}{\bibinfo{person}{Ziyang Guo}, \bibinfo{person}{Yifan Wu},
  \bibinfo{person}{Jason~D. Hartline}, {and} \bibinfo{person}{Jessica
  Hullman}.} \bibinfo{year}{2024}\natexlab{}.
\newblock \showarticletitle{A Decision Theoretic Framework for Measuring AI
  Reliance}. In \bibinfo{booktitle}{\emph{The 2024 ACM Conference on Fairness,
  Accountability, and Transparency}}. \bibinfo{publisher}{ACM},
  \bibinfo{address}{Rio de Janeiro Brazil}, \bibinfo{pages}{221--236}.
\newblock
\showISBNx{979-8-4007-0450-5}
\href{https://doi.org/10.1145/3630106.3658901}{doi:\nolinkurl{10.1145/3630106.3658901}}


\bibitem[Hartmann et~al\mbox{.}(2006)]%
        {hartmannReflectivePhysicalPrototyping2006}
\bibfield{author}{\bibinfo{person}{Bj{\"o}rn Hartmann},
  \bibinfo{person}{Scott~R. Klemmer}, \bibinfo{person}{Michael Bernstein},
  \bibinfo{person}{Leith Abdulla}, \bibinfo{person}{Brandon Burr},
  \bibinfo{person}{Avi Robinson-Mosher}, {and} \bibinfo{person}{Jennifer Gee}.}
  \bibinfo{year}{2006}\natexlab{}.
\newblock \showarticletitle{Reflective physical prototyping through integrated
  design, test, and analysis}. In \bibinfo{booktitle}{\emph{Proceedings of the
  19th Annual ACM Symposium on User Interface Software and Technology}}
  (Montreux, Switzerland) \emph{(\bibinfo{series}{UIST '06})}.
  \bibinfo{publisher}{Association for Computing Machinery},
  \bibinfo{address}{New York, NY, USA}, \bibinfo{pages}{299–308}.
\newblock
\showISBNx{1595933131}
\href{https://doi.org/10.1145/1166253.1166300}{doi:\nolinkurl{10.1145/1166253.1166300}}


\bibitem[He et~al\mbox{.}(2026)]%
        {heSpeedCostQuality2026}
\bibfield{author}{\bibinfo{person}{Hao He}, \bibinfo{person}{Courtney Miller},
  \bibinfo{person}{Shyam Agarwal}, \bibinfo{person}{Christian K{\"a}stner},
  {and} \bibinfo{person}{Bogdan Vasilescu}.} \bibinfo{year}{2026}\natexlab{}.
\newblock \showarticletitle{Speed at the Cost of Quality: How Cursor AI
  Increases Short-Term Velocity and Long-Term Complexity in Open-Source
  Projects}. In \bibinfo{booktitle}{\emph{Proceedings of the 23rd International
  Conference on Mining Software Repositories}}. \bibinfo{publisher}{Association
  for Computing Machinery}, \bibinfo{address}{New York, NY, USA},
  \bibinfo{pages}{181--193}.
\newblock
\showISBNx{979-8-4007-2474-9}
\showeprint[arxiv]{2511.04427}~[cs.SE]
\href{https://doi.org/10.1145/3793302.3793349}{doi:\nolinkurl{10.1145/3793302.3793349}}


\bibitem[Hoover et~al\mbox{.}(2025)]%
        {hooverDynaGuardDynamicGuardian2025}
\bibfield{author}{\bibinfo{person}{Monte Hoover}, \bibinfo{person}{Vatsal
  Baherwani}, \bibinfo{person}{Neel Jain}, \bibinfo{person}{Khalid Saifullah},
  \bibinfo{person}{Joseph Vincent}, \bibinfo{person}{Chirag Jain},
  \bibinfo{person}{Melissa~Kazemi Rad}, \bibinfo{person}{C.~Bayan Bruss},
  \bibinfo{person}{Ashwinee Panda}, {and} \bibinfo{person}{Tom Goldstein}.}
  \bibinfo{year}{2025}\natexlab{}.
\newblock \bibinfo{title}{DynaGuard: A Dynamic Guardian Model With User-Defined
  Policies}.
\newblock
\showeprint[arxiv]{2509.02563}~[cs.LG]
\href{https://doi.org/10.48550/arXiv.2509.02563}{doi:\nolinkurl{10.48550/arXiv.2509.02563}}


\bibitem[Hou et~al\mbox{.}(2024)]%
        {houCodeTailorLLMPoweredPersonalized2024}
\bibfield{author}{\bibinfo{person}{Xinying Hou}, \bibinfo{person}{Zihan Wu},
  \bibinfo{person}{Xu Wang}, {and} \bibinfo{person}{Barbara~J. Ericson}.}
  \bibinfo{year}{2024}\natexlab{}.
\newblock \showarticletitle{CodeTailor: LLM-Powered Personalized Parsons
  Puzzles for Engaging Support While Learning Programming}. In
  \bibinfo{booktitle}{\emph{Proceedings of the Eleventh ACM Conference on
  Learning @ Scale}} \emph{(\bibinfo{series}{L@S '24})}.
  \bibinfo{publisher}{Association for Computing Machinery},
  \bibinfo{address}{New York, NY, USA}, \bibinfo{pages}{51--62}.
\newblock
\showISBNx{979-8-4007-0633-2}
\href{https://doi.org/10.1145/3657604.3662032}{doi:\nolinkurl{10.1145/3657604.3662032}}


\bibitem[Huang et~al\mbox{.}(2026)]%
        {huangProfessionalSoftwareDevelopers2026}
\bibfield{author}{\bibinfo{person}{Ruanqianqian Huang}, \bibinfo{person}{Avery
  Reyna}, \bibinfo{person}{Sorin Lerner}, \bibinfo{person}{Haijun Xia}, {and}
  \bibinfo{person}{Brian Hempel}.} \bibinfo{year}{2026}\natexlab{}.
\newblock \bibinfo{title}{Professional Software Developers Don't Vibe, They
  Control: AI Agent Use for Coding in 2025}.
\newblock
\showeprint[arxiv]{2512.14012}~[cs.SE]
\href{https://doi.org/10.48550/arXiv.2512.14012}{doi:\nolinkurl{10.48550/arXiv.2512.14012}}


\bibitem[Isa et~al\mbox{.}(2026)]%
        {isaCodeGenerationConceptual2026}
\bibfield{author}{\bibinfo{person}{Hajara-Yasmin Isa}, \bibinfo{person}{Matthew
  Weston}, \bibinfo{person}{Muhammad~Rizky Wellyanto}, \bibinfo{person}{Ishita
  Karna}, \bibinfo{person}{Jerry~O. Talton}, {and} \bibinfo{person}{Ranjitha
  Kumar}.} \bibinfo{year}{2026}\natexlab{}.
\newblock \showarticletitle{From Code Generation to Conceptual Learning:
  Student Use of LLMs in a Web Programming Course}. In
  \bibinfo{booktitle}{\emph{Proceedings of the 2026 CHI Conference on Human
  Factors in Computing Systems}} \emph{(\bibinfo{series}{CHI '26})}.
  \bibinfo{publisher}{Association for Computing Machinery},
  \bibinfo{address}{New York, NY, USA}, \bibinfo{pages}{1--13}.
\newblock
\showISBNx{979-8-4007-2278-3}
\href{https://doi.org/10.1145/3772318.3793207}{doi:\nolinkurl{10.1145/3772318.3793207}}


\bibitem[Kazemitabaar et~al\mbox{.}(2024a)]%
        {kazemitabaarHowNovicesUse2024}
\bibfield{author}{\bibinfo{person}{Majeed Kazemitabaar},
  \bibinfo{person}{Xinying Hou}, \bibinfo{person}{Austin Henley},
  \bibinfo{person}{Barbara~Jane Ericson}, \bibinfo{person}{David Weintrop},
  {and} \bibinfo{person}{Tovi Grossman}.} \bibinfo{year}{2024}\natexlab{a}.
\newblock \showarticletitle{How Novices Use LLM-Based Code Generators to Solve
  CS1 Coding Tasks in a Self-Paced Learning Environment}. In
  \bibinfo{booktitle}{\emph{Proceedings of the 23rd Koli Calling International
  Conference on Computing Education Research}} \emph{(\bibinfo{series}{Koli
  Calling '23})}. \bibinfo{publisher}{Association for Computing Machinery},
  \bibinfo{address}{New York, NY, USA}, \bibinfo{pages}{1--12}.
\newblock
\showISBNx{979-8-4007-1653-9}
\href{https://doi.org/10.1145/3631802.3631806}{doi:\nolinkurl{10.1145/3631802.3631806}}


\bibitem[Kazemitabaar et~al\mbox{.}(2025)]%
        {kazemitabaarExploringDesignSpace2025}
\bibfield{author}{\bibinfo{person}{Majeed Kazemitabaar},
  \bibinfo{person}{Oliver Huang}, \bibinfo{person}{Sangho Suh},
  \bibinfo{person}{Austin~Z Henley}, {and} \bibinfo{person}{Tovi Grossman}.}
  \bibinfo{year}{2025}\natexlab{}.
\newblock \showarticletitle{Exploring the Design Space of Cognitive Engagement
  Techniques with AI-Generated Code for Enhanced Learning}. In
  \bibinfo{booktitle}{\emph{Proceedings of the 30th International Conference on
  Intelligent User Interfaces}} \emph{(\bibinfo{series}{IUI '25})}.
  \bibinfo{publisher}{Association for Computing Machinery},
  \bibinfo{address}{New York, NY, USA}, \bibinfo{pages}{695--714}.
\newblock
\showISBNx{979-8-4007-1306-4}
\href{https://doi.org/10.1145/3708359.3712104}{doi:\nolinkurl{10.1145/3708359.3712104}}


\bibitem[Kazemitabaar et~al\mbox{.}(2024b)]%
        {kazemitabaarCodeAidEvaluatingClassroom2024}
\bibfield{author}{\bibinfo{person}{Majeed Kazemitabaar},
  \bibinfo{person}{Runlong Ye}, \bibinfo{person}{Xiaoning Wang},
  \bibinfo{person}{Austin~Zachary Henley}, \bibinfo{person}{Paul Denny},
  \bibinfo{person}{Michelle Craig}, {and} \bibinfo{person}{Tovi Grossman}.}
  \bibinfo{year}{2024}\natexlab{b}.
\newblock \showarticletitle{CodeAid: Evaluating a Classroom Deployment of an
  LLM-Based Programming Assistant That Balances Student and Educator Needs}. In
  \bibinfo{booktitle}{\emph{Proceedings of the 2024 CHI Conference on Human
  Factors in Computing Systems}} \emph{(\bibinfo{series}{CHI '24})}.
  \bibinfo{publisher}{Association for Computing Machinery},
  \bibinfo{address}{New York, NY, USA}, \bibinfo{pages}{1--20}.
\newblock
\showISBNx{979-8-4007-0330-0}
\href{https://doi.org/10.1145/3613904.3642773}{doi:\nolinkurl{10.1145/3613904.3642773}}


\bibitem[Kim et~al\mbox{.}(2025)]%
        {kimFosteringAppropriateReliance2025}
\bibfield{author}{\bibinfo{person}{Sunnie S.~Y. Kim},
  \bibinfo{person}{Jennifer~Wortman Vaughan}, \bibinfo{person}{Q.~Vera Liao},
  \bibinfo{person}{Tania Lombrozo}, {and} \bibinfo{person}{Olga Russakovsky}.}
  \bibinfo{year}{2025}\natexlab{}.
\newblock \showarticletitle{Fostering Appropriate Reliance on Large Language
  Models: The Role of Explanations, Sources, and Inconsistencies}. In
  \bibinfo{booktitle}{\emph{Proceedings of the 2025 CHI Conference on Human
  Factors in Computing Systems}} \emph{(\bibinfo{series}{CHI '25})}.
  \bibinfo{publisher}{Association for Computing Machinery},
  \bibinfo{address}{New York, NY, USA}, \bibinfo{pages}{1--19}.
\newblock
\showISBNx{979-8-4007-1394-1}
\href{https://doi.org/10.1145/3706598.3714020}{doi:\nolinkurl{10.1145/3706598.3714020}}


\bibitem[Kim et~al\mbox{.}(2023)]%
        {kimCellsGeneratorsLenses2023a}
\bibfield{author}{\bibinfo{person}{Tae~Soo Kim}, \bibinfo{person}{Yoonjoo Lee},
  \bibinfo{person}{Minsuk Chang}, {and} \bibinfo{person}{Juho Kim}.}
  \bibinfo{year}{2023}\natexlab{}.
\newblock \showarticletitle{Cells, Generators, and Lenses: Design Framework for
  Object-Oriented Interaction with Large Language Models}. In
  \bibinfo{booktitle}{\emph{Proceedings of the 36th Annual ACM Symposium on
  User Interface Software and Technology}} \emph{(\bibinfo{series}{UIST '23})}.
  \bibinfo{publisher}{Association for Computing Machinery},
  \bibinfo{address}{New York, NY, USA}, \bibinfo{pages}{1--18}.
\newblock
\showISBNx{979-8-4007-0132-0}
\href{https://doi.org/10.1145/3586183.3606833}{doi:\nolinkurl{10.1145/3586183.3606833}}


\bibitem[Kobiella et~al\mbox{.}(2026)]%
        {kobiellaThrowAwayTakeawayHow2026}
\bibfield{author}{\bibinfo{person}{Charlotte Kobiella},
  \bibinfo{person}{Daniela Breidenstein}, {and} \bibinfo{person}{Albrecht
  Schmidt}.} \bibinfo{year}{2026}\natexlab{}.
\newblock \showarticletitle{From Throw-Away to Takeaway: How GenAI and Vibe
  Coding Accelerate Prototyping Across Technical Skill Levels}. In
  \bibinfo{booktitle}{\emph{Proceedings of the 2026 CHI Conference on Human
  Factors in Computing Systems}} \emph{(\bibinfo{series}{CHI '26})}.
  \bibinfo{publisher}{Association for Computing Machinery},
  \bibinfo{address}{New York, NY, USA}, \bibinfo{pages}{1--23}.
\newblock
\showISBNx{979-8-4007-2278-3}
\href{https://doi.org/10.1145/3772318.3790757}{doi:\nolinkurl{10.1145/3772318.3790757}}


\bibitem[Lam et~al\mbox{.}(2025)]%
        {lamPolicyMapsTools2025}
\bibfield{author}{\bibinfo{person}{Michelle~S. Lam}, \bibinfo{person}{Fred
  Hohman}, \bibinfo{person}{Dominik Moritz}, \bibinfo{person}{Jeffrey~P
  Bigham}, \bibinfo{person}{Kenneth Holstein}, {and} \bibinfo{person}{Mary~Beth
  Kery}.} \bibinfo{year}{2025}\natexlab{}.
\newblock \showarticletitle{Policy Maps: Tools for Guiding the Unbounded Space
  of LLM Behaviors}. In \bibinfo{booktitle}{\emph{Proceedings of the 38th
  Annual ACM Symposium on User Interface Software and Technology}}
  \emph{(\bibinfo{series}{UIST '25})}. \bibinfo{publisher}{Association for
  Computing Machinery}, \bibinfo{address}{New York, NY, USA},
  \bibinfo{pages}{1--24}.
\newblock
\showISBNx{979-8-4007-2037-6}
\showeprint[arxiv]{2409.18203}~[cs]
\href{https://doi.org/10.1145/3746059.3747680}{doi:\nolinkurl{10.1145/3746059.3747680}}


\bibitem[Lau et~al\mbox{.}(2026)]%
        {lauBarriersThatProgramming2026}
\bibfield{author}{\bibinfo{person}{Sam Lau}, \bibinfo{person}{Kianoosh
  Boroojeni}, \bibinfo{person}{Harry Keeling}, {and} \bibinfo{person}{Jenn
  Marroquin}.} \bibinfo{year}{2026}\natexlab{}.
\newblock \showarticletitle{Barriers That Programming Instructors Face While
  Performing Emergency Pedagogical Design to Shape Student-AI Interactions with
  Generative AI Tools}. In \bibinfo{booktitle}{\emph{Proceedings of the 2026
  CHI Conference on Human Factors in Computing Systems}}.
  \bibinfo{publisher}{ACM}, \bibinfo{address}{Barcelona Spain},
  \bibinfo{pages}{1--15}.
\newblock
\showISBNx{979-8-4007-2278-3}
\href{https://doi.org/10.1145/3772318.3790682}{doi:\nolinkurl{10.1145/3772318.3790682}}


\bibitem[Ledo et~al\mbox{.}(2018)]%
        {ledoEvaluationStrategiesHCI2018}
\bibfield{author}{\bibinfo{person}{David Ledo}, \bibinfo{person}{Steven
  Houben}, \bibinfo{person}{Jo Vermeulen}, \bibinfo{person}{Nicolai Marquardt},
  \bibinfo{person}{Lora Oehlberg}, {and} \bibinfo{person}{Saul Greenberg}.}
  \bibinfo{year}{2018}\natexlab{}.
\newblock \showarticletitle{Evaluation Strategies for HCI Toolkit Research}. In
  \bibinfo{booktitle}{\emph{Proceedings of the 2018 CHI Conference on Human
  Factors in Computing Systems}} \emph{(\bibinfo{series}{CHI '18})}.
  \bibinfo{publisher}{Association for Computing Machinery},
  \bibinfo{address}{New York, NY, USA}, \bibinfo{pages}{1--17}.
\newblock
\showISBNx{978-1-4503-5620-6}
\href{https://doi.org/10.1145/3173574.3173610}{doi:\nolinkurl{10.1145/3173574.3173610}}


\bibitem[Lee et~al\mbox{.}(2019)]%
        {leeWeBuildAIParticipatoryFramework2019}
\bibfield{author}{\bibinfo{person}{Min~Kyung Lee}, \bibinfo{person}{Daniel
  Kusbit}, \bibinfo{person}{Anson Kahng}, \bibinfo{person}{Ji~Tae Kim},
  \bibinfo{person}{Xinran Yuan}, \bibinfo{person}{Allissa Chan},
  \bibinfo{person}{Daniel See}, \bibinfo{person}{Ritesh Noothigattu},
  \bibinfo{person}{Siheon Lee}, \bibinfo{person}{Alexandros Psomas}, {and}
  \bibinfo{person}{Ariel~D. Procaccia}.} \bibinfo{year}{2019}\natexlab{}.
\newblock \showarticletitle{WeBuildAI: Participatory Framework for Algorithmic
  Governance}.
\newblock \bibinfo{journal}{\emph{Proc. ACM Hum.-Comput. Interact.}}
  \bibinfo{volume}{3}, \bibinfo{number}{CSCW} (\bibinfo{date}{Nov.}
  \bibinfo{year}{2019}), \bibinfo{pages}{181:1--181:35}.
\newblock
\href{https://doi.org/10.1145/3359283}{doi:\nolinkurl{10.1145/3359283}}


\bibitem[Lewis et~al\mbox{.}(2013)]%
        {lewisUMUXLITEWhenTheres2013}
\bibfield{author}{\bibinfo{person}{James~R. Lewis}, \bibinfo{person}{Brian~S.
  Utesch}, {and} \bibinfo{person}{Deborah~E. Maher}.}
  \bibinfo{year}{2013}\natexlab{}.
\newblock \showarticletitle{UMUX-LITE: When There's No Time for the SUS}. In
  \bibinfo{booktitle}{\emph{Proceedings of the SIGCHI Conference on Human
  Factors in Computing Systems}} \emph{(\bibinfo{series}{CHI '13})}.
  \bibinfo{publisher}{Association for Computing Machinery},
  \bibinfo{address}{New York, NY, USA}, \bibinfo{pages}{2099--2102}.
\newblock
\showISBNx{978-1-4503-1899-0}
\href{https://doi.org/10.1145/2470654.2481287}{doi:\nolinkurl{10.1145/2470654.2481287}}


\bibitem[Liffiton et~al\mbox{.}(2024)]%
        {liffitonCodeHelpUsingLarge2024}
\bibfield{author}{\bibinfo{person}{Mark Liffiton}, \bibinfo{person}{Brad~E
  Sheese}, \bibinfo{person}{Jaromir Savelka}, {and} \bibinfo{person}{Paul
  Denny}.} \bibinfo{year}{2024}\natexlab{}.
\newblock \showarticletitle{CodeHelp: Using Large Language Models with
  Guardrails for Scalable Support in Programming Classes}. In
  \bibinfo{booktitle}{\emph{Proceedings of the 23rd Koli Calling International
  Conference on Computing Education Research}} \emph{(\bibinfo{series}{Koli
  Calling '23})}. \bibinfo{publisher}{Association for Computing Machinery},
  \bibinfo{address}{New York, NY, USA}, \bibinfo{pages}{1--11}.
\newblock
\showISBNx{979-8-4007-1653-9}
\href{https://doi.org/10.1145/3631802.3631830}{doi:\nolinkurl{10.1145/3631802.3631830}}


\bibitem[Lin et~al\mbox{.}(2026)]%
        {linAgenticCodeReview2026}
\bibfield{author}{\bibinfo{person}{Hong~Yi Lin}, \bibinfo{person}{Mingzhao
  Liang}, \bibinfo{person}{Patanamon Thongtanunam}, {and} \bibinfo{person}{Kla
  Tantithamthavorn}.} \bibinfo{year}{2026}\natexlab{}.
\newblock \bibinfo{title}{Is Agentic Code Review Helpful? Mining Developers'
  Feedback to CodeRabbit Reviews in the Wild}.
\newblock
\showeprint[arxiv]{2607.03316}~[cs.SE]
\href{https://doi.org/10.48550/arXiv.2607.03316}{doi:\nolinkurl{10.48550/arXiv.2607.03316}}


\bibitem[Liu et~al\mbox{.}(2026a)]%
        {liuDomainGeneralizableAI2026}
\bibfield{author}{\bibinfo{person}{Minqian Liu}, \bibinfo{person}{Ioana
  Baldini}, \bibinfo{person}{David Rabinowitz}, \bibinfo{person}{David~S
  Rosenberg}, \bibinfo{person}{Sebastian Gehrmann}, {and} \bibinfo{person}{Mark
  Dredze}.} \bibinfo{year}{2026}\natexlab{a}.
\newblock \showarticletitle{Domain Generalizable AI Guardrails with Augmented
  Policy Training}. In \bibinfo{booktitle}{\emph{Proceedings of the 64th Annual
  Meeting of the Association for Computational Linguistics (Volume 1: Long
  Papers)}}, \bibfield{editor}{\bibinfo{person}{Maria Liakata},
  \bibinfo{person}{Viviane~P. Moreira}, \bibinfo{person}{Jiajun Zhang}, {and}
  \bibinfo{person}{David Jurgens}} (Eds.). \bibinfo{publisher}{Association for
  Computational Linguistics}, \bibinfo{address}{San Diego, California, United
  States}, \bibinfo{pages}{16452--16469}.
\newblock
\showISBNx{979-8-89176-390-6}
\href{https://doi.org/10.18653/v1/2026.acl-long.748}{doi:\nolinkurl{10.18653/v1/2026.acl-long.748}}


\bibitem[Liu et~al\mbox{.}(2026b)]%
        {liuDebtAIBoom2026}
\bibfield{author}{\bibinfo{person}{Yue Liu}, \bibinfo{person}{Ratnadira
  Widyasari}, \bibinfo{person}{Yanjie Zhao}, \bibinfo{person}{Ivana~Clairine
  Irsan}, \bibinfo{person}{Junkai Chen}, {and} \bibinfo{person}{David Lo}.}
  \bibinfo{year}{2026}\natexlab{b}.
\newblock \bibinfo{title}{Debt Behind the AI Boom: A Large-Scale Empirical
  Study of AI-Generated Code in the Wild}.
\newblock
\showeprint[arxiv]{2603.28592}~[cs.SE]
\href{https://doi.org/10.48550/arXiv.2603.28592}{doi:\nolinkurl{10.48550/arXiv.2603.28592}}


\bibitem[Lu et~al\mbox{.}(2024)]%
        {luAwarenessActionExploring2024}
\bibfield{author}{\bibinfo{person}{Yuwen Lu}, \bibinfo{person}{Chao Zhang},
  \bibinfo{person}{Yuewen Yang}, \bibinfo{person}{Yaxing Yao}, {and}
  \bibinfo{person}{Toby Jia-Jun Li}.} \bibinfo{year}{2024}\natexlab{}.
\newblock \showarticletitle{From Awareness to Action: Exploring End-User
  Empowerment Interventions for Dark Patterns in UX}.
\newblock \bibinfo{journal}{\emph{Proc. ACM Hum.-Comput. Interact.}}
  \bibinfo{volume}{8}, \bibinfo{number}{CSCW1} (\bibinfo{date}{April}
  \bibinfo{year}{2024}), \bibinfo{pages}{59:1--59:41}.
\newblock
\href{https://doi.org/10.1145/3637336}{doi:\nolinkurl{10.1145/3637336}}


\bibitem[Lyons et~al\mbox{.}(2021)]%
        {lyonsConceptualisingContestabilityPerspectives2021}
\bibfield{author}{\bibinfo{person}{Henrietta Lyons}, \bibinfo{person}{Eduardo
  Velloso}, {and} \bibinfo{person}{Tim Miller}.}
  \bibinfo{year}{2021}\natexlab{}.
\newblock \showarticletitle{Conceptualising Contestability: Perspectives on
  Contesting Algorithmic Decisions}.
\newblock \bibinfo{journal}{\emph{Proc. ACM Hum.-Comput. Interact.}}
  \bibinfo{volume}{5}, \bibinfo{number}{CSCW1} (\bibinfo{date}{April}
  \bibinfo{year}{2021}), \bibinfo{pages}{106:1--106:25}.
\newblock
\href{https://doi.org/10.1145/3449180}{doi:\nolinkurl{10.1145/3449180}}


\bibitem[Ma et~al\mbox{.}(2025)]%
        {maHumanAIDeliberationDesign2025}
\bibfield{author}{\bibinfo{person}{Shuai Ma}, \bibinfo{person}{Qiaoyi Chen},
  \bibinfo{person}{Xinru Wang}, \bibinfo{person}{Chengbo Zheng},
  \bibinfo{person}{Zhenhui Peng}, \bibinfo{person}{Ming Yin}, {and}
  \bibinfo{person}{Xiaojuan Ma}.} \bibinfo{year}{2025}\natexlab{}.
\newblock \showarticletitle{Towards Human-AI Deliberation: Design and
  Evaluation of LLM-Empowered Deliberative AI for AI-Assisted Decision-Making}.
  In \bibinfo{booktitle}{\emph{Proceedings of the 2025 CHI Conference on Human
  Factors in Computing Systems}}. \bibinfo{publisher}{ACM},
  \bibinfo{address}{Yokohama Japan}, \bibinfo{pages}{1--23}.
\newblock
\showISBNx{979-8-4007-1394-1}
\href{https://doi.org/10.1145/3706598.3713423}{doi:\nolinkurl{10.1145/3706598.3713423}}


\bibitem[Ma et~al\mbox{.}(2023)]%
        {maWhoShouldTrust2023}
\bibfield{author}{\bibinfo{person}{Shuai Ma}, \bibinfo{person}{Ying Lei},
  \bibinfo{person}{Xinru Wang}, \bibinfo{person}{Chengbo Zheng},
  \bibinfo{person}{Chuhan Shi}, \bibinfo{person}{Ming Yin}, {and}
  \bibinfo{person}{Xiaojuan Ma}.} \bibinfo{year}{2023}\natexlab{}.
\newblock \showarticletitle{Who Should I Trust: AI or Myself? Leveraging Human
  and AI Correctness Likelihood to Promote Appropriate Trust in AI-Assisted
  Decision-Making}. In \bibinfo{booktitle}{\emph{Proceedings of the 2023 CHI
  Conference on Human Factors in Computing Systems}}
  \emph{(\bibinfo{series}{CHI '23})}. \bibinfo{publisher}{ACM},
  \bibinfo{address}{Hamburg Germany}, \bibinfo{pages}{1--19}.
\newblock
\showISBNx{978-1-4503-9421-5}
\href{https://doi.org/10.1145/3544548.3581058}{doi:\nolinkurl{10.1145/3544548.3581058}}


\bibitem[Ma et~al\mbox{.}(2024)]%
        {maAreYouReally2024}
\bibfield{author}{\bibinfo{person}{Shuai Ma}, \bibinfo{person}{Xinru Wang},
  \bibinfo{person}{Ying Lei}, \bibinfo{person}{Chuhan Shi},
  \bibinfo{person}{Ming Yin}, {and} \bibinfo{person}{Xiaojuan Ma}.}
  \bibinfo{year}{2024}\natexlab{}.
\newblock \showarticletitle{``Are You Really Sure?'' Understanding the Effects
  of Human Self-Confidence Calibration in AI-Assisted Decision Making}. In
  \bibinfo{booktitle}{\emph{Proceedings of the CHI Conference on Human Factors
  in Computing Systems}} \emph{(\bibinfo{series}{CHI '24})}.
  \bibinfo{publisher}{ACM}, \bibinfo{address}{Honolulu HI USA},
  \bibinfo{pages}{1--20}.
\newblock
\showISBNx{979-8-4007-0330-0}
\href{https://doi.org/10.1145/3613904.3642671}{doi:\nolinkurl{10.1145/3613904.3642671}}


\bibitem[M{\o}ller et~al\mbox{.}(2026)]%
        {mollerOverrelianceAIInformationseeking2026}
\bibfield{author}{\bibinfo{person}{Anders~Giovanni M{\o}ller},
  \bibinfo{person}{Elisa Bassignana}, \bibinfo{person}{Francesco Pierri}, {and}
  \bibinfo{person}{Luca~Maria Aiello}.} \bibinfo{year}{2026}\natexlab{}.
\newblock \bibinfo{title}{Overreliance on AI in Information-Seeking from Video
  Content}.
\newblock
\href{https://doi.org/10.48550/ARXIV.2603.19843}{doi:\nolinkurl{10.48550/ARXIV.2603.19843}}


\bibitem[Monge~Roffarello et~al\mbox{.}(2025)]%
        {mongeroffarelloInvestigatingHowComputer2025}
\bibfield{author}{\bibinfo{person}{Alberto Monge~Roffarello},
  \bibinfo{person}{Tommaso Cal{\`o}}, \bibinfo{person}{Luca Scibetta}, {and}
  \bibinfo{person}{Luigi De~Russis}.} \bibinfo{year}{2025}\natexlab{}.
\newblock \showarticletitle{Investigating How Computer Science Researchers
  Design Their Co-Writing Experiences With AI}. In
  \bibinfo{booktitle}{\emph{Proceedings of the 2025 CHI Conference on Human
  Factors in Computing Systems}} \emph{(\bibinfo{series}{CHI '25})}.
  \bibinfo{publisher}{Association for Computing Machinery},
  \bibinfo{address}{New York, NY, USA}, \bibinfo{pages}{1--17}.
\newblock
\showISBNx{979-8-4007-1394-1}
\href{https://doi.org/10.1145/3706598.3713205}{doi:\nolinkurl{10.1145/3706598.3713205}}


\bibitem[Mosier and Skitka(1996)]%
        {mosierHumanDecisionMakers1996}
\bibfield{author}{\bibinfo{person}{Kathleen~L. Mosier} {and}
  \bibinfo{person}{Linda~J. Skitka}.} \bibinfo{year}{1996}\natexlab{}.
\newblock \showarticletitle{Human Decision Makers and Automated Decision Aids:
  Made for Each Other}.
\newblock \bibinfo{journal}{\emph{Automation and human performance: Theory and
  applications}}  \bibinfo{volume}{514} (\bibinfo{year}{1996}),
  \bibinfo{pages}{201--220}.
\newblock


\bibitem[Mosier et~al\mbox{.}(1998)]%
        {mosierAutomationBiasDecision1998}
\bibfield{author}{\bibinfo{person}{Kathleen~L. Mosier},
  \bibinfo{person}{Linda~J. Skitka}, \bibinfo{person}{Susan Heers}, {and}
  \bibinfo{person}{Mark Burdick}.} \bibinfo{year}{1998}\natexlab{}.
\newblock \showarticletitle{Automation Bias: Decision Making and Performance in
  High-Tech Cockpits}.
\newblock \bibinfo{journal}{\emph{The International Journal of Aviation
  Psychology}} \bibinfo{volume}{8}, \bibinfo{number}{1} (\bibinfo{date}{Jan.}
  \bibinfo{year}{1998}), \bibinfo{pages}{47--63}.
\newblock
\showISSN{1050-8414, 1532-7108}
\href{https://doi.org/10.1207/s15327108ijap0801_3}{doi:\nolinkurl{10.1207/s15327108ijap0801_3}}


\bibitem[Myers et~al\mbox{.}(2000)]%
        {grudinPresentFutureUser2000}
\bibfield{author}{\bibinfo{person}{Brad Myers}, \bibinfo{person}{Scott~E.
  Hudson}, {and} \bibinfo{person}{Randy Pausch}.}
  \bibinfo{year}{2000}\natexlab{}.
\newblock \showarticletitle{Past, present, and future of user interface
  software tools}.
\newblock \bibinfo{journal}{\emph{ACM Trans. Comput.-Hum. Interact.}}
  \bibinfo{volume}{7}, \bibinfo{number}{1} (\bibinfo{date}{March}
  \bibinfo{year}{2000}), \bibinfo{pages}{3–28}.
\newblock
\showISSN{1073-0516}
\href{https://doi.org/10.1145/344949.344959}{doi:\nolinkurl{10.1145/344949.344959}}


\bibitem[Olsen(2007)]%
        {olsenEvaluatingUserInterface2007}
\bibfield{author}{\bibinfo{person}{Dan~R. Olsen}.}
  \bibinfo{year}{2007}\natexlab{}.
\newblock \showarticletitle{Evaluating user interface systems research}. In
  \bibinfo{booktitle}{\emph{Proceedings of the 20th Annual ACM Symposium on
  User Interface Software and Technology}} (Newport, Rhode Island, USA)
  \emph{(\bibinfo{series}{UIST '07})}. \bibinfo{publisher}{Association for
  Computing Machinery}, \bibinfo{address}{New York, NY, USA},
  \bibinfo{pages}{251–258}.
\newblock
\showISBNx{9781595936790}
\href{https://doi.org/10.1145/1294211.1294256}{doi:\nolinkurl{10.1145/1294211.1294256}}


\bibitem[{OpenAI}(2026a)]%
        {openaiChatGPT}
\bibfield{author}{\bibinfo{person}{{OpenAI}}.}
  \bibinfo{year}{2026}\natexlab{a}.
\newblock \bibinfo{title}{ChatGPT}.
\newblock \bibinfo{howpublished}{\url{https://chatgpt.com/}}.
\newblock


\bibitem[{OpenAI}(2026b)]%
        {openaiCodex}
\bibfield{author}{\bibinfo{person}{{OpenAI}}.}
  \bibinfo{year}{2026}\natexlab{b}.
\newblock \bibinfo{title}{Codex}.
\newblock \bibinfo{howpublished}{\url{https://openai.com/codex/}}.
\newblock


\bibitem[P{\u a}durean et~al\mbox{.}(2026)]%
        {padureanWhenAIWrong2026}
\bibfield{author}{\bibinfo{person}{Victor-Alexandru P{\u a}durean},
  \bibinfo{person}{Kaitlin Riegel}, \bibinfo{person}{Alkis Gotovos},
  \bibinfo{person}{Jyotika Mahapatra}, \bibinfo{person}{Ahana Ghosh},
  \bibinfo{person}{Paul Denny}, \bibinfo{person}{Juho Leinonen},
  \bibinfo{person}{James Prather}, {and} \bibinfo{person}{Adish Singla}.}
  \bibinfo{year}{2026}\natexlab{}.
\newblock \bibinfo{title}{When AI Is Wrong on Purpose: How Students Respond to
  Buggy GenAI Code}.
\newblock
\showeprint[arxiv]{2607.05068}~[cs.SE]
\href{https://doi.org/10.48550/arXiv.2607.05068}{doi:\nolinkurl{10.48550/arXiv.2607.05068}}


\bibitem[Peng et~al\mbox{.}(2023)]%
        {pengImpactAIDeveloper2023}
\bibfield{author}{\bibinfo{person}{Sida Peng}, \bibinfo{person}{Eirini
  Kalliamvakou}, \bibinfo{person}{Peter Cihon}, {and} \bibinfo{person}{Mert
  Demirer}.} \bibinfo{year}{2023}\natexlab{}.
\newblock \bibinfo{title}{The Impact of AI on Developer Productivity: Evidence
  from GitHub Copilot}.
\newblock
\showeprint[arxiv]{2302.06590}~[cs.SE]
\href{https://doi.org/10.48550/arXiv.2302.06590}{doi:\nolinkurl{10.48550/arXiv.2302.06590}}


\bibitem[Petridis et~al\mbox{.}(2024)]%
        {petridisConstitutionMakerInteractivelyCritiquing2024}
\bibfield{author}{\bibinfo{person}{Savvas Petridis},
  \bibinfo{person}{Benjamin~D Wedin}, \bibinfo{person}{James Wexler},
  \bibinfo{person}{Mahima Pushkarna}, \bibinfo{person}{Aaron Donsbach},
  \bibinfo{person}{Nitesh Goyal}, \bibinfo{person}{Carrie~J Cai}, {and}
  \bibinfo{person}{Michael Terry}.} \bibinfo{year}{2024}\natexlab{}.
\newblock \showarticletitle{ConstitutionMaker: Interactively Critiquing Large
  Language Models by Converting Feedback into Principles}. In
  \bibinfo{booktitle}{\emph{Proceedings of the 29th International Conference on
  Intelligent User Interfaces}} \emph{(\bibinfo{series}{IUI '24})}.
  \bibinfo{publisher}{Association for Computing Machinery},
  \bibinfo{address}{New York, NY, USA}, \bibinfo{pages}{853--868}.
\newblock
\showISBNx{979-8-4007-0508-3}
\href{https://doi.org/10.1145/3640543.3645144}{doi:\nolinkurl{10.1145/3640543.3645144}}


\bibitem[Prather et~al\mbox{.}(2023)]%
        {pratherRobotsAreHere2023}
\bibfield{author}{\bibinfo{person}{James Prather}, \bibinfo{person}{Paul
  Denny}, \bibinfo{person}{Juho Leinonen}, \bibinfo{person}{Brett~A. Becker},
  \bibinfo{person}{Ibrahim Albluwi}, \bibinfo{person}{Michelle Craig},
  \bibinfo{person}{Hieke Keuning}, \bibinfo{person}{Natalie Kiesler},
  \bibinfo{person}{Tobias Kohn}, \bibinfo{person}{Andrew {Luxton-Reilly}},
  \bibinfo{person}{Stephen MacNeil}, \bibinfo{person}{Andrew Petersen},
  \bibinfo{person}{Raymond Pettit}, \bibinfo{person}{Brent~N. Reeves}, {and}
  \bibinfo{person}{Jaromir Savelka}.} \bibinfo{year}{2023}\natexlab{}.
\newblock \showarticletitle{The Robots Are Here: Navigating the Generative AI
  Revolution in Computing Education}. In \bibinfo{booktitle}{\emph{Proceedings
  of the 2023 Working Group Reports on Innovation and Technology in Computer
  Science Education}} \emph{(\bibinfo{series}{ITiCSE-WGR '23})}.
  \bibinfo{publisher}{Association for Computing Machinery},
  \bibinfo{address}{New York, NY, USA}, \bibinfo{pages}{108--159}.
\newblock
\showISBNx{979-8-4007-0405-5}
\href{https://doi.org/10.1145/3623762.3633499}{doi:\nolinkurl{10.1145/3623762.3633499}}


\bibitem[Prather et~al\mbox{.}(2024)]%
        {pratherWideningGapBenefits2024}
\bibfield{author}{\bibinfo{person}{James Prather}, \bibinfo{person}{Brent~N
  Reeves}, \bibinfo{person}{Juho Leinonen}, \bibinfo{person}{Stephen MacNeil},
  \bibinfo{person}{Arisoa~S Randrianasolo}, \bibinfo{person}{Brett~A. Becker},
  \bibinfo{person}{Bailey Kimmel}, \bibinfo{person}{Jared Wright}, {and}
  \bibinfo{person}{Ben Briggs}.} \bibinfo{year}{2024}\natexlab{}.
\newblock \showarticletitle{The Widening Gap: The Benefits and Harms of
  Generative AI for Novice Programmers}. In
  \bibinfo{booktitle}{\emph{Proceedings of the 2024 ACM Conference on
  International Computing Education Research - Volume 1}}
  \emph{(\bibinfo{series}{ICER '24}, Vol.~\bibinfo{volume}{1})}.
  \bibinfo{publisher}{Association for Computing Machinery},
  \bibinfo{address}{New York, NY, USA}, \bibinfo{pages}{469--486}.
\newblock
\showISBNx{979-8-4007-0475-8}
\href{https://doi.org/10.1145/3632620.3671116}{doi:\nolinkurl{10.1145/3632620.3671116}}


\bibitem[Rebedea et~al\mbox{.}(2023)]%
        {rebedeaNeMoGuardrailsToolkit2023}
\bibfield{author}{\bibinfo{person}{Traian Rebedea}, \bibinfo{person}{Razvan
  Dinu}, \bibinfo{person}{Makesh Sreedhar}, \bibinfo{person}{Christopher
  Parisien}, {and} \bibinfo{person}{Jonathan Cohen}.}
  \bibinfo{year}{2023}\natexlab{}.
\newblock \bibinfo{title}{NeMo Guardrails: A Toolkit for Controllable and Safe
  LLM Applications with Programmable Rails}.
\newblock
\showeprint[arxiv]{2310.10501}~[cs.CL]
\href{https://doi.org/10.48550/arXiv.2310.10501}{doi:\nolinkurl{10.48550/arXiv.2310.10501}}


\bibitem[Risko and Gilbert(2016)]%
        {riskoCognitiveOffloading2016}
\bibfield{author}{\bibinfo{person}{Evan~F. Risko} {and} \bibinfo{person}{Sam~J.
  Gilbert}.} \bibinfo{year}{2016}\natexlab{}.
\newblock \showarticletitle{Cognitive Offloading}.
\newblock \bibinfo{journal}{\emph{Trends in cognitive sciences}}
  \bibinfo{volume}{20}, \bibinfo{number}{9} (\bibinfo{year}{2016}),
  \bibinfo{pages}{676--688}.
\newblock


\bibitem[{Riz {\`a} Porta} et~al\mbox{.}(2025)]%
        {rizaportaEvaluatingArtifactEffects2025}
\bibfield{author}{\bibinfo{person}{Robin {Riz {\`a} Porta}},
  \bibinfo{person}{Yanik Sterchi}, {and} \bibinfo{person}{Adrian Schwaninger}.}
  \bibinfo{year}{2025}\natexlab{}.
\newblock \showarticletitle{Evaluating Artifact Effects in Threat Image
  Projection for X-Ray Baggage Screening and Strategies for Improvement}.
\newblock \bibinfo{journal}{\emph{International Journal of Human--Computer
  Interaction}} \bibinfo{volume}{0}, \bibinfo{number}{0} (\bibinfo{date}{Dec.}
  \bibinfo{year}{2025}), \bibinfo{pages}{1--12}.
\newblock
\showISSN{1044-7318}
\href{https://doi.org/10.1080/10447318.2025.2598113}{doi:\nolinkurl{10.1080/10447318.2025.2598113}}


\bibitem[Schoeffer et~al\mbox{.}(2024)]%
        {schoefferExplanationsFairnessAppropriate2024}
\bibfield{author}{\bibinfo{person}{Jakob Schoeffer}, \bibinfo{person}{Maria
  {De-Arteaga}}, {and} \bibinfo{person}{Niklas K{\"u}hl}.}
  \bibinfo{year}{2024}\natexlab{}.
\newblock \showarticletitle{Explanations, Fairness, and Appropriate Reliance in
  Human-AI Decision-Making}. In \bibinfo{booktitle}{\emph{Proceedings of the
  2024 CHI Conference on Human Factors in Computing Systems}}
  \emph{(\bibinfo{series}{CHI '24})}. \bibinfo{publisher}{Association for
  Computing Machinery}, \bibinfo{address}{New York, NY, USA},
  \bibinfo{pages}{1--18}.
\newblock
\showISBNx{979-8-4007-0330-0}
\href{https://doi.org/10.1145/3613904.3642621}{doi:\nolinkurl{10.1145/3613904.3642621}}


\bibitem[Scholl and Kiesler(2024)]%
        {schollHowNoviceProgrammers2024}
\bibfield{author}{\bibinfo{person}{Andreas Scholl} {and}
  \bibinfo{person}{Natalie Kiesler}.} \bibinfo{year}{2024}\natexlab{}.
\newblock \bibinfo{title}{How Novice Programmers Use and Experience ChatGPT
  When Solving Programming Exercises in an Introductory Course}.
\newblock
\showeprint[arxiv]{2407.20792}~[cs.AI]
\href{https://doi.org/10.48550/arXiv.2407.20792}{doi:\nolinkurl{10.48550/arXiv.2407.20792}}


\bibitem[Scholl et~al\mbox{.}(2024)]%
        {schollAnalyzingChatProtocols2024}
\bibfield{author}{\bibinfo{person}{Andreas Scholl}, \bibinfo{person}{Daniel
  Schiffner}, {and} \bibinfo{person}{Natalie Kiesler}.}
  \bibinfo{year}{2024}\natexlab{}.
\newblock \bibinfo{title}{Analyzing Chat Protocols of Novice Programmers
  Solving Introductory Programming Tasks with ChatGPT}.
\newblock
\showeprint[arxiv]{2405.19132}~[cs.AI]
\href{https://doi.org/10.48550/arXiv.2405.19132}{doi:\nolinkurl{10.48550/arXiv.2405.19132}}


\bibitem[Shen and Tamkin(2026)]%
        {shenHowAIImpacts2026}
\bibfield{author}{\bibinfo{person}{Judy~Hanwen Shen} {and}
  \bibinfo{person}{Alex Tamkin}.} \bibinfo{year}{2026}\natexlab{}.
\newblock \bibinfo{title}{How AI Impacts Skill Formation}.
\newblock
\showeprint[arxiv]{2601.20245}~[cs.CY]
\href{https://doi.org/10.48550/arXiv.2601.20245}{doi:\nolinkurl{10.48550/arXiv.2601.20245}}


\bibitem[Sreedhar et~al\mbox{.}(2026)]%
        {sreedharConversationalCustomizationProductivity2026a}
\bibfield{author}{\bibinfo{person}{Karthik Sreedhar}, \bibinfo{person}{Aryan
  Kaul}, {and} \bibinfo{person}{Lydia~B. Chilton}.}
  \bibinfo{year}{2026}\natexlab{}.
\newblock \bibinfo{title}{Conversational Customization of Productivity Systems:
  A Design Probe of Malleable AI Interfaces}.
\newblock
\showeprint[arxiv]{2605.11149}~[cs.HC]
\href{https://doi.org/10.48550/arXiv.2605.11149}{doi:\nolinkurl{10.48550/arXiv.2605.11149}}


\bibitem[Sum et~al\mbox{.}(2025)]%
        {sumItsAlwaysLosing2025}
\bibfield{author}{\bibinfo{person}{Cella~M. Sum}, \bibinfo{person}{Caroline
  Shi}, {and} \bibinfo{person}{Sarah~E. Fox}.} \bibinfo{year}{2025}\natexlab{}.
\newblock \showarticletitle{'It's Always a Losing Game': How Workers Understand
  and Resist Surveillance Technologies on the Job}.
\newblock \bibinfo{journal}{\emph{Proc. ACM Hum.-Comput. Interact.}}
  \bibinfo{volume}{9}, \bibinfo{number}{2} (\bibinfo{date}{May}
  \bibinfo{year}{2025}), \bibinfo{pages}{CSCW004:1--CSCW004:32}.
\newblock
\href{https://doi.org/10.1145/3710902}{doi:\nolinkurl{10.1145/3710902}}


\bibitem[Sun et~al\mbox{.}(2026)]%
        {sunQualityAssuranceLLMgenerated2026}
\bibfield{author}{\bibinfo{person}{Xin Sun}, \bibinfo{person}{Daniel
  St{\aa}hl}, \bibinfo{person}{Kristian Sandahl}, {and}
  \bibinfo{person}{Christoph Kessler}.} \bibinfo{year}{2026}\natexlab{}.
\newblock \showarticletitle{Quality Assurance of LLM-Generated Code: Addressing
  Non-Functional Quality Characteristics}.
\newblock \bibinfo{journal}{\emph{Journal of Systems and Software}}
  \bibinfo{volume}{238}, \bibinfo{number}{C} (\bibinfo{date}{Aug.}
  \bibinfo{year}{2026}), \bibinfo{pages}{112885}.
\newblock
\showISSN{0164-1212}
\href{https://doi.org/10.1016/j.jss.2026.112885}{doi:\nolinkurl{10.1016/j.jss.2026.112885}}


\bibitem[Tambon et~al\mbox{.}(2024)]%
        {tambonBugsLargeLanguage2024}
\bibfield{author}{\bibinfo{person}{Florian Tambon},
  \bibinfo{person}{Arghavan~Moradi Dakhel}, \bibinfo{person}{Amin Nikanjam},
  \bibinfo{person}{Foutse Khomh}, \bibinfo{person}{Michel~C. Desmarais}, {and}
  \bibinfo{person}{Giuliano Antoniol}.} \bibinfo{year}{2024}\natexlab{}.
\newblock \bibinfo{title}{Bugs in Large Language Models Generated Code: An
  Empirical Study}.
\newblock
\showeprint[arxiv]{2403.08937}~[cs.SE]
\href{https://doi.org/10.48550/arXiv.2403.08937}{doi:\nolinkurl{10.48550/arXiv.2403.08937}}


\bibitem[Tavantzis et~al\mbox{.}(2026)]%
        {tavantzisCognitiveDebtGenAI2026}
\bibfield{author}{\bibinfo{person}{Theocharis Tavantzis},
  \bibinfo{person}{Bianca Trinkenreich}, \bibinfo{person}{Michaela Greiler},
  \bibinfo{person}{J{\'u}lia~Cond{\'e} Ara{\'u}jo},
  \bibinfo{person}{Marina~Cond{\'e} Ara{\'u}jo}, \bibinfo{person}{Italo
  Santos}, \bibinfo{person}{Alexander Serebrenik},
  \bibinfo{person}{Margaret-Anne Storey}, {and} \bibinfo{person}{Maria~Teresa
  Baldassarre}.} \bibinfo{year}{2026}\natexlab{}.
\newblock \bibinfo{title}{Cognitive Debt in the GenAI Era - Listening to
  Practitioners' Voices on the Loss of Understanding}.
\newblock
\showeprint[arxiv]{2610.37888}~[cs.SE]
\href{https://doi.org/10.48550/arXiv.2610.37888}{doi:\nolinkurl{10.48550/arXiv.2610.37888}}


\bibitem[Vangala et~al\mbox{.}(2026)]%
        {vangalaAIGeneratedCodeNot2026}
\bibfield{author}{\bibinfo{person}{Bhanu~Prakash Vangala}, \bibinfo{person}{Ali
  Adibifar}, \bibinfo{person}{Ashish Gehani}, {and} \bibinfo{person}{Tanu
  Malik}.} \bibinfo{year}{2026}\natexlab{}.
\newblock \bibinfo{title}{AI-Generated Code Is Not Reproducible (Yet): An
  Empirical Study of Dependency Gaps in LLM-Based Coding Agents}.
\newblock
\showeprint[arxiv]{2512.22387}~[cs.SE]
\href{https://doi.org/10.48550/arXiv.2512.22387}{doi:\nolinkurl{10.48550/arXiv.2512.22387}}


\bibitem[Vasconcelos et~al\mbox{.}(2023)]%
        {vasconcelosExplanationsCanReduce2023a}
\bibfield{author}{\bibinfo{person}{Helena Vasconcelos},
  \bibinfo{person}{Matthew J{\"o}rke}, \bibinfo{person}{Madeleine
  {Grunde-McLaughlin}}, \bibinfo{person}{Tobias Gerstenberg},
  \bibinfo{person}{Michael~S. Bernstein}, {and} \bibinfo{person}{Ranjay
  Krishna}.} \bibinfo{year}{2023}\natexlab{}.
\newblock \showarticletitle{Explanations Can Reduce Overreliance on AI Systems
  During Decision-Making}.
\newblock \bibinfo{journal}{\emph{Proc. ACM Hum.-Comput. Interact.}}
  \bibinfo{volume}{7}, \bibinfo{number}{CSCW1} (\bibinfo{date}{April}
  \bibinfo{year}{2023}), \bibinfo{pages}{129:1--129:38}.
\newblock
\href{https://doi.org/10.1145/3579605}{doi:\nolinkurl{10.1145/3579605}}


\bibitem[Wang and Yin(2021)]%
        {wangAreExplanationsHelpful2021}
\bibfield{author}{\bibinfo{person}{Xinru Wang} {and} \bibinfo{person}{Ming
  Yin}.} \bibinfo{year}{2021}\natexlab{}.
\newblock \showarticletitle{Are Explanations Helpful? A Comparative Study of
  the Effects of Explanations in AI-Assisted Decision-Making}. In
  \bibinfo{booktitle}{\emph{26th International Conference on Intelligent User
  Interfaces}}. \bibinfo{publisher}{ACM}, \bibinfo{address}{College Station TX
  USA}, \bibinfo{pages}{318--328}.
\newblock
\showISBNx{978-1-4503-8017-1}
\href{https://doi.org/10.1145/3397481.3450650}{doi:\nolinkurl{10.1145/3397481.3450650}}


\bibitem[Wang et~al\mbox{.}(2025)]%
        {wangUnderstandingCharacteristicsCode2025}
\bibfield{author}{\bibinfo{person}{Zhijie Wang}, \bibinfo{person}{Zijie Zhou},
  \bibinfo{person}{Da Song}, \bibinfo{person}{Yuheng Huang},
  \bibinfo{person}{Shengmai Chen}, \bibinfo{person}{Lei Ma}, {and}
  \bibinfo{person}{Tianyi Zhang}.} \bibinfo{year}{2025}\natexlab{}.
\newblock \showarticletitle{Towards Understanding the Characteristics of Code
  Generation Errors Made by Large Language Models}. In
  \bibinfo{booktitle}{\emph{Proceedings of the IEEE/ACM 47th International
  Conference on Software Engineering}} \emph{(\bibinfo{series}{ICSE '25})}.
  \bibinfo{publisher}{IEEE Press}, \bibinfo{address}{Ottawa, Ontario, Canada},
  \bibinfo{pages}{2587--2599}.
\newblock
\showISBNx{979-8-3315-0569-1}
\href{https://doi.org/10.1109/ICSE55347.2025.00180}{doi:\nolinkurl{10.1109/ICSE55347.2025.00180}}


\bibitem[Weber et~al\mbox{.}(2024)]%
        {weberSignificantProductivityGains2024}
\bibfield{author}{\bibinfo{person}{Thomas Weber}, \bibinfo{person}{Maximilian
  Brandmaier}, \bibinfo{person}{Albrecht Schmidt}, {and} \bibinfo{person}{Sven
  Mayer}.} \bibinfo{year}{2024}\natexlab{}.
\newblock \showarticletitle{Significant Productivity Gains through Programming
  with Large Language Models}.
\newblock \bibinfo{journal}{\emph{Proc. ACM Hum.-Comput. Interact.}}
  \bibinfo{volume}{8}, \bibinfo{number}{EICS} (\bibinfo{date}{June}
  \bibinfo{year}{2024}), \bibinfo{pages}{256:1--256:29}.
\newblock
\href{https://doi.org/10.1145/3661145}{doi:\nolinkurl{10.1145/3661145}}


\bibitem[Wu et~al\mbox{.}(2022a)]%
        {wuPromptChainerChainingLarge2022}
\bibfield{author}{\bibinfo{person}{Tongshuang Wu}, \bibinfo{person}{Ellen
  Jiang}, \bibinfo{person}{Aaron Donsbach}, \bibinfo{person}{Jeff Gray},
  \bibinfo{person}{Alejandra Molina}, \bibinfo{person}{Michael Terry}, {and}
  \bibinfo{person}{Carrie~J Cai}.} \bibinfo{year}{2022}\natexlab{a}.
\newblock \showarticletitle{PromptChainer: Chaining Large Language Model
  Prompts through Visual Programming}. In \bibinfo{booktitle}{\emph{CHI
  Conference on Human Factors in Computing Systems Extended Abstracts}}.
  \bibinfo{publisher}{ACM}, \bibinfo{address}{New Orleans LA USA},
  \bibinfo{pages}{1--10}.
\newblock
\showISBNx{978-1-4503-9156-6}
\href{https://doi.org/10.1145/3491101.3519729}{doi:\nolinkurl{10.1145/3491101.3519729}}


\bibitem[Wu et~al\mbox{.}(2022b)]%
        {wuAIChainsTransparent2022}
\bibfield{author}{\bibinfo{person}{Tongshuang Wu}, \bibinfo{person}{Michael
  Terry}, {and} \bibinfo{person}{Carrie~Jun Cai}.}
  \bibinfo{year}{2022}\natexlab{b}.
\newblock \showarticletitle{AI Chains: Transparent and Controllable Human-AI
  Interaction by Chaining Large Language Model Prompts}. In
  \bibinfo{booktitle}{\emph{CHI Conference on Human Factors in Computing
  Systems}}. \bibinfo{publisher}{ACM}, \bibinfo{address}{New Orleans LA USA},
  \bibinfo{pages}{1--22}.
\newblock
\showISBNx{978-1-4503-9157-3}
\href{https://doi.org/10.1145/3491102.3517582}{doi:\nolinkurl{10.1145/3491102.3517582}}


\bibitem[Yilmaz and Karaoglan~Yilmaz(2023)]%
        {yilmazAugmentedIntelligenceProgramming2023}
\bibfield{author}{\bibinfo{person}{Ramazan Yilmaz} {and}
  \bibinfo{person}{Fatma~Gizem Karaoglan~Yilmaz}.}
  \bibinfo{year}{2023}\natexlab{}.
\newblock \showarticletitle{Augmented Intelligence in Programming Learning:
  Examining Student Views on the Use of ChatGPT for Programming Learning}.
\newblock \bibinfo{journal}{\emph{Computers in Human Behavior: Artificial
  Humans}} \bibinfo{volume}{1}, \bibinfo{number}{2} (\bibinfo{date}{Aug.}
  \bibinfo{year}{2023}), \bibinfo{pages}{100005}.
\newblock
\showISSN{2949-8821}
\href{https://doi.org/10.1016/j.chbah.2023.100005}{doi:\nolinkurl{10.1016/j.chbah.2023.100005}}


\bibitem[Yu et~al\mbox{.}(2026)]%
        {yuHabituationGateRising2026}
\bibfield{author}{\bibinfo{person}{Haoran Yu}, \bibinfo{person}{Lifei Liu},
  \bibinfo{person}{Xiaochong Jiang}, \bibinfo{person}{Yuwen Jia},
  \bibinfo{person}{Su Wang}, \bibinfo{person}{Pin Qian}, {and}
  \bibinfo{person}{Yihang Chen}.} \bibinfo{year}{2026}\natexlab{}.
\newblock \bibinfo{title}{Habituation at the Gate: Rising Approval and
  Declining Scrutiny in Human Review of AI Agent Code}.
\newblock
\showeprint[arxiv]{2606.22721}~[cs.SE]
\href{https://doi.org/10.48550/arXiv.2606.22721}{doi:\nolinkurl{10.48550/arXiv.2606.22721}}


\bibitem[Zhang and Davis(2026)]%
        {zhangInteractiveExplainableRanking2026}
\bibfield{author}{\bibinfo{person}{Chao Zhang} {and} \bibinfo{person}{Abe
  Davis}.} \bibinfo{year}{2026}\natexlab{}.
\newblock \showarticletitle{Interactive Explainable Ranking}. In
  \bibinfo{booktitle}{\emph{Proceedings of the 2026 CHI Conference on Human
  Factors in Computing Systems}}. \bibinfo{publisher}{ACM},
  \bibinfo{address}{Barcelona Spain}, \bibinfo{pages}{1--17}.
\newblock
\showISBNx{979-8-4007-2278-3}
\href{https://doi.org/10.1145/3772318.3790810}{doi:\nolinkurl{10.1145/3772318.3790810}}


\bibitem[Zhang et~al\mbox{.}(2026)]%
        {zhangClassAidRealtimeInstructorAIStudent2026}
\bibfield{author}{\bibinfo{person}{Gefei Zhang}, \bibinfo{person}{Guodao Sun},
  \bibinfo{person}{Meng Xia}, {and} \bibinfo{person}{Ronghua Liang}.}
  \bibinfo{year}{2026}\natexlab{}.
\newblock \showarticletitle{ClassAid: A Real-Time Instructor-AI-Student
  Orchestration System for Classroom Programming Activities}. In
  \bibinfo{booktitle}{\emph{Proceedings of the 2026 CHI Conference on Human
  Factors in Computing Systems}} \emph{(\bibinfo{series}{CHI '26})}.
  \bibinfo{publisher}{Association for Computing Machinery},
  \bibinfo{address}{New York, NY, USA}, \bibinfo{pages}{1--27}.
\newblock
\showISBNx{979-8-4007-2278-3}
\href{https://doi.org/10.1145/3772318.3790824}{doi:\nolinkurl{10.1145/3772318.3790824}}


\bibitem[Zheng et~al\mbox{.}(2024)]%
        {zhengUnderstandingLargeLanguage2024}
\bibfield{author}{\bibinfo{person}{Zibin Zheng}, \bibinfo{person}{Kaiwen Ning},
  \bibinfo{person}{Qingyuan Zhong}, \bibinfo{person}{Jiachi Chen},
  \bibinfo{person}{Wenqing Chen}, \bibinfo{person}{Lianghong Guo},
  \bibinfo{person}{Weicheng Wang}, {and} \bibinfo{person}{Yanlin Wang}.}
  \bibinfo{year}{2024}\natexlab{}.
\newblock \showarticletitle{Towards an Understanding of Large Language Models
  in Software Engineering Tasks}.
\newblock \bibinfo{journal}{\emph{Empir Software Eng}} \bibinfo{volume}{30},
  \bibinfo{number}{2} (\bibinfo{date}{Dec.} \bibinfo{year}{2024}),
  \bibinfo{pages}{50}.
\newblock
\showISSN{1573-7616}
\href{https://doi.org/10.1007/s10664-024-10602-0}{doi:\nolinkurl{10.1007/s10664-024-10602-0}}


\end{thebibliography}
